\documentclass[12pt,dvipsnames]{article}
\usepackage[top=80pt,bottom=85pt,left=2.5cm,right=2.5cm]{geometry}

\pdfoutput=1
\usepackage[utf8]{inputenc}
\usepackage[T1]{fontenc} 
\usepackage[english]{babel} 
\usepackage{braket}
\usepackage[dvipsnames]{xcolor} 
\usepackage{physics}
\usepackage{tabularx} 
\usepackage{ragged2e}
\usepackage{booktabs} 
\usepackage{rotating}
\usepackage{makecell,booktabs}
\usepackage{multirow} 
\usepackage{diagbox}
\usepackage{comment}
\usepackage{mathtools}
\usepackage{amsmath}
\usepackage{cite}
\usepackage{pifont}
\usepackage{bbding}
\usepackage{amssymb}
\usepackage[all]{xy}

\usepackage{tabularray}

\usepackage{tikz}
\usetikzlibrary{arrows.meta}
\tikzset{
  gauge/.style  = {circle, draw, thick, minimum size=9mm, inner sep=0pt},
  flavor/.style = {rectangle, draw, thick, minimum size=8mm, inner sep=0pt},
  field/.style  = {-{Stealth[length=2.5mm]}, thick},
  doublefield/.style = {thick, postaction={decorate}, decoration={markings,
      mark=at position 0.47 with {\arrow{Stealth[length=2.5mm]}},
      mark=at position 0.55 with {\arrow{Stealth[length=2.5mm]}}}},
}
\usetikzlibrary{math} 
\usetikzlibrary{3d} 
\usepackage{tikz-3dplot}
\usepackage{tikz-cd} 
\usetikzlibrary{decorations.pathreplacing}
\usepackage{microtype}
\usepackage{amsthm}
\usepackage{mathrsfs} 
\usepackage[strict]{changepage}

\tikzcdset{
  cells={font=\everymath\expandafter{\the\everymath\displaystyle}},
}

\newcommand{\xdownarrow}[1]{%
  {\left\downarrow\vbox to #1{}\right.\kern-\nulldelimiterspace}
}

\usepackage{amssymb} 
\usepackage{subcaption} 
\DeclareCaptionFormat{custom}

\usepackage[pdftex,colorlinks=true]{hyperref} 
\hypersetup{urlcolor=MidnightBlue, citecolor=burntorange, linkcolor=BrickRed}

\usepackage{pgfplots}
\pgfplotsset{compat=1.17}
\usepackage{float} 
\usepackage{todonotes}

\usepackage[capitalise]{cleveref}

\newcolumntype{E}{>{\hfil$}p{1.65cm}<{$\hfil}}

\newcolumntype{L}{>{\hfil$}p{16cm}<{$\hfil}}

\newcolumntype{D}{>{\hfil$}p{7.4cm}<{$\hfil}}
\newcolumntype{C}{>{\hfil$}p{3cm}<{$\hfil}}
\newcolumntype{P}{>{\hfil$}p{7.7cm}<{$\hfil}}
\newcolumntype{F}{>{\hfil$}p{5.7cm}<{$\hfil}}
\newcolumntype{S}{>{\hfil$}p{1.8cm}<{$\hfil}}
\newcolumntype{R}{>{\hfil$}p{5.2cm}<{$\hfil}}
\newcolumntype{U}{>{\hfil$}p{4.2cm}<{$\hfil}}
\newcolumntype{Q}{>{\hfil$}p{6.4cm}<{$\hfil}}
\newcolumntype{T}{>{\hfil$}p{1.9cm}<{$\hfil}}
\newcolumntype{V}{>{\hfil$}p{5.8cm}<{$\hfil}}
\newcolumntype{H}{>{\hfil$}p{1.8cm}<{$\hfil}}
\newcolumntype{A}{>{\hfil$}p{6cm}<{$\hfil}}
\newcolumntype{B}{>{\hfil$}p{2cm}<{$\hfil}}

\DeclareMathOperator{\Disc}{Disc}

\numberwithin{equation}{section}

\definecolor{byzantine}{rgb}{0.74, 0.2, 0.64}
\definecolor{burntorange}{rgb}{0.8, 0.39, 0.0}
\definecolor{cambridgeblue}{rgb}{0.64, 0.76, 0.68}
\definecolor{caribbeangreen}{rgb}{0.0, 0.8, 0.6}
\definecolor{celadon}{rgb}{0.67, 0.88, 0.69}
\definecolor{champagne}{rgb}{0.97, 0.91, 0.81}
\definecolor{cream}{rgb}{1.0, 0.99, 0.82}
\definecolor{cyan(process)}{rgb}{0.0, 0.72, 0.92}
\definecolor{brilliantlavender}{rgb}{0.96, 0.73, 1.0}
\definecolor{candypink}{rgb}{0.89, 0.44, 0.48}
\definecolor{darkmagenta}{rgb}{0.55, 0.0, 0.55}

\title{Integrable Systems, the Geometry of Bethe Equations, and the Superconformal Index}

\author{
  Mario De Marco\thanks{Physique Théorique et Mathématique and International Solvay Institutes, \\
Université Libre de Bruxelles, C.P.~231, 1050 Brussels, Belgium Email: \texttt{mario.de.marco@ulb.be}}
  \and
  Michele Graffeo\thanks{Politecnico di Milano, Piazza Leonardo da Vinci 32, 20133 Milan, Italy \& INFN, Sez. di Milano, Via Giovanni Celoria 16, 20133, Milano, Italy; Email: \texttt{michele.graffeo@polimi.it}}
  \and
  Andrea Zanetti\thanks{Physique Théorique et Mathématique and International Solvay Institutes Université Libre
de Bruxelles, C.P. 231, 1050 Brussels, Belgium. Email: \texttt{andrezane97@gmail.com}}
}
\date{}

\begin{document}

\maketitle

\begin{abstract}
We develop a general approach to recast the Bethe equations (BAEs) as polynomial equations, which provides a novel efficient way of solving them. We first apply such framework to $\mathrm{SU}(N)$ $\mathcal{N} = 4$ SYM clarifying the correspondence between solutions of the BAEs and vacua of Calogero–Moser integrable systems. We also explicitly solve the BAEs of $\mathrm{SU} (4)$ $ \mathcal{N} = 4$, showing, under mild assumptions, the existence of three irreducible branches of solutions, and comment on the case $N$=5. As a byproduct, we geometrically interpret the BAEs as configurations of lines intersecting an elliptic curve. At last, we investigate more generally the connection between Bethe equations and integrable systems arising from the Seiberg--Witten description of $\mathcal{N} =2$ theories. We find all the BAE solutions of the necklace $\mathbb{C}^2/\mathbb {Z}_2\times\mathbb {C}$ theory, relating a new continuous branch to the massless vacua of spin Calogero–Moser systems. Similarly, for $\mathcal{N}=2$ $\mathrm{SU}(2)$ SQCD with four flavors, we find six Bethe vacua and show that the Bethe equation is a finite-difference deformation of the critical point equation of the $BC_1$ Inozemtsev potential, establishing an explicit dictionary with the parameters of the equivalent description in terms of the Gaudin model.
\end{abstract}

\newpage
\tableofcontents

\section{Introduction}
The interplay between integrability and supersymmetric field theories has long been a fertile ground for new insights into the non-perturbative dynamics of quantum field theories.

One of the most prominent examples of such an interplay is the Seiberg--Witten (SW) solution of 4d $\mathcal N = 2$ theories \cite{Seiberg:1994rs, Seiberg:1994aj}. In this context, one captures the infrared dynamics on the Coulomb Branch (CB) of such theories leveraging algebraic geometry. Indeed, the full IR theory, as well as the BPS spectrum, can be reconstructed by fibering an auxiliary algebraic curve, whose expression can be compactly captured by a polynomial equation, over the 4d CB. This establishes a direct connection with to complex algebraic integrable systems \cite{Gorsky:1995zq, Donagi:1995cf} which arise as the CB of the circle reduction of the aforementioned theories. The spectral data of the integrable system is encoded in the SW curve of the theory. 	This example illustrates successfully how algebraic geometry can be used to connect 4d SQFTs (and SCFTs) with integrable systems.

The relevance of Seiberg--Witten geometry extends even beyond the description of the low-energy dynamics of supersymmetric gauge theories, extending to the study of the partition functions of the theory. In his seminal work \cite{Nekrasov:2002qd}, Nekrasov showed that the Seiberg--Witten prepotential governs the asymptotic behaviour of the partition function of the 4d theory in the $\Omega$-background as the two deformation parameters $\epsilon_1,\epsilon_2$ are sent to zero. These parameters provide an equivariant regularization of the integration over the instanton moduli space, allowing for a microscopic derivation of the exact prepotential.

In \cite{Nekrasov:2009ui, Nekrasov:2009uh, Nekrasov:2009rc,
Nekrasov:2014xaa}, the so-called \emph{Bethe/gauge}
correspondence was formulated. In the Nekrasov--Shatashvili
limit of the $\Omega$-background, in which $\epsilon_2\to 0$
while $\epsilon_1$ is kept finite, the low-energy dynamics
of the 4d $\mathcal{N}=2$ gauge theory is effectively
described by a two-dimensional $\mathcal{N}=(2,2)$ theory
living on the undeformed plane. The correspondence identifies
the supersymmetric vacua of the $\Omega$-deformed
four-dimensional theory, controlled by the vacuum equations
of the effective two-dimensional theory, with the solutions to the  Bethe Ansatz equations of the corresponding quantization of the SW integrable system. This identification is established through the effective twisted superpotential, which generalizes the role played by the SW prepotential beyond the $\epsilon_1,\epsilon_2\to 0$ limit, governing both the low-energy dynamics of the effective two-dimensional theory and the asymptotic behavior of the Nekrasov partition function in the Nekrasov--Shatashvili limit.

A more recent manifestation of the interplay between integrability and supersymmetric partition functions, suggestive of a novel Bethe/gauge correspondence, arises in the study of the Superconformal Index (SCI) of $4d$ $\mathcal N =1$ theories \cite{Kinney:2005ej, Romelsberger:2005eg}. The SCI counts with signs the $\tfrac{1}{4}$-BPS states of the superconformal field theory. Being an exact quantity, protected under quantum deformations, it is a powerful tool to extract non-perturbative information of the strong-coupling regimes of four-dimensional supersymmetric theories. For theories admitting a holographic description via the $\mathrm{AdS}/\mathrm{CFT}$ correspondence \cite{Maldacena:1997re}, the SCI encodes the microscopic degrees of freedom responsible for the entropy of five-dimensional supersymmetric black holes, which can be extracted from its large-$N$ behaviour \cite{Choi:2018hmj,Cabo-Bizet:2018ehj, Benini:2018ywd}. Further generalizations in this direction have been obtained in \cite{
Honda:2019cio,ArabiArdehali:2019tdm,Kim:2019yrz,Cabo-Bizet:2019osg,Amariti:2019mgp,GonzalezLezcano:2019nca,Lanir:2019abx,Cabo-Bizet:2019eaf,ArabiArdehali:2019orz,Murthy:2020rbd,Goldstein:2020yvj,Cabo-Bizet:2020nkr,Agarwal:2020zwm,Benini:2020gjh,Cabo-Bizet:2020ewf,GonzalezLezcano:2020yeb,Amariti:2020jyx,Amariti:2021ubd,Amariti:2023rci,Aharony:2021zkr,Colombo:2021kbb,Choi:2021rxi,Cabo-Bizet:2021plf,Jejjala:2021hlt,Murthy:2022ien,Boruch:2022tno,Mamroud:2022msu,Jejjala:2022lrm, Choi:2023tiq,Aharony:2024ntg} including the investigations of the insertion of defects in the holographic setup \cite{Chen:2023lzq, Cabo-Bizet:2023ejm, Amariti:2024bsr}.

In \cite{Closset:2017bse, Benini:2018mlo}, a reformulation of the superconformal index in terms of a Bethe Ansatz expansion was developed. In this approach, the index is expressed as a sum over the solutions of a set of transcendental equations, dubbed Bethe Ansatz equations (BAEs). These equations characterize the supersymmetric vacua of the effective two-dimensional theory, the topological $A$-model, obtained upon compactification of the original 4d theory on a torus, and are derived from its effective twisted superpotential. Focusing on $\mathcal{N} = 4$ SYM, it has been shown that a class of Bethe vacua can be related to the entropy of gravitational solutions in the dual theory \cite{Aharony:2021zkr}.

Finding the full set of solutions to the BAEs is a difficult. For the case of $\mathcal{N} = 4$ only a subset of the solutions is known. Additionally, the authors of \cite{ArabiArdehali:2019orz, Benini:2021ano} first showed how such equations can admit continuous branches of solutions beyond isolated ones. A natural question in this context regards the possible interpretation of new solutions of the Bethe equations from a gravitational perspective. 

For this reason, developing systematic methods for the exact determination and classification of the solutions to the BAEs is, in general, a hard task. A natural first step involves the analysis of the BAEs at low rank. By now, various works have been conducted in this direction \cite{Lezcano:2021qbj, Benini:2021ano, MARIOFazzi:2026fao}. Nonetheless, it is desirable to go beyond low rank and develop a strategy to uncover the general structure of the solution space of the BAEs. In \cite{ArabiArdehali:2019orz, Benini:2021ano}, an intriguing correspondence between known solutions to the BAEs of 4d $\mathcal{N}= 4$ $\mathrm{SU}(N)$ SYM and vacua of $\mathcal{N} =1^*$ SYM was observed and led the authors to formulate a conjecture: 
    \emph{solutions to the Bethe Ansatz Equations of $\mathrm{SU}(N)$ $\mathcal{N} = 4$ SYM which provide non-vanishing contributions to the superconformal index are in one-to-one correspondence with the vacua of the $\mathcal{N}=1^*$ massive deformation of the theory on $\mathbb{R}^{1,3}$:}
    \begin{equation*}
	\begin{aligned}
		\text{discrete solutions} \quad
		& \longleftrightarrow \quad
		\text{massive vacua}\,, \\
		\text{complex $\ell$-dim components of BAE solutions} \quad
		& \longleftrightarrow \quad
		\text{Coulomb vacua with $\ell$ photons}\,.
	\end{aligned}
\end{equation*}
This correspondence is particularly intriguing in light of the fact that the vacuum structure of the $\mathcal{N}=1^*$ theory is encoded in the Seiberg--Witten description of the underlying $\mathcal{N}=2^*$ theory and is thus governed by a classical integrable system, namely the Calogero--Moser system \cite{Dorey:1999sj}. In the integrable system framework, massive vacua are mapped into isolated extrema of the potential, while Coulomb vacua are mapped into irreducible higher-dimensional manifolds of solutions. From the perspective of the Nekrasov--Shatashvili Bethe/gauge correspondence, this observation is especially compelling, as it suggests that the Bethe Ansatz problem arising in the computation of the SCI may provide a novel realization of the very same interplay between supersymmetric vacua and integrability. This conjectural correspondence between Bethe equations and classical integrable systems has been recently observed in more general scenarios \cite{Amariti:2026pen, Fazzi:2026wkb}, hinting at a more universal underlying principle behind such phenomenon. 

Assessing the validity of the conjecture of \cite{Benini:2021ano} would allow to compute the number of continuous solutions, as well as their dimensions from simple combinatorial data (such as the integer partitions of $N$, which classify the vacua of $\mathcal{N} =1^*$ SYM for the case of $\mathcal N = 4$ $\mathrm{SU}(N)$ theories), thus providing new predictions for gravitational contributions to the SCI at large $N$.

Summing up, we have presented two closely intertwined problems: 1) finding and classify the continuous solutions of the BAE, 2) understanding the connection between BAE (and the related superconformal indices) and the classical vacua of specific integrable systems. 

\paragraph{Continuous solutions: state of the art}

Currently, the state of the art is the following: 
\begin{itemize}
    \item for $\mathrm{SU}(N)$ $\mathcal N =4$, a class of isolated solutions, called Hong--Liu (HL) \cite{Hosseini:2016cyf, Hong:2018viz} solutions was found both as Bethe and CM vacua, providing evidence for the conjectured correspondence
    at  least in the discrete sector of solutions. Continuous solutions are instead almost completely unexplored. An exact computation of the continuous branch of the Bethe Vacua is available only for $N =3$ \cite{Benini:2021ano}. 
    Recently, the authors of \cite{Fazzi:2026wkb} identify a limit in the space of fugacities for which the solutions of the BAE of $\mathcal{N} = 4$ $\mathfrak{g}$ SYM for any simple algebra $\mathfrak{g}$, which we call \textit{Bethe vacua}, tend to the classical vacua (and poles) of the (untwisted) elliptic Calogero--Moser (which we call \textit{CM vacua}) integrable system. However, it is not known if \textit{all} the CM vacua can be recovered in this way, although the authors of \cite{Fazzi:2026wkb} propose an interesting conjecture in this regard, nor is known whether distinct Bethe vacua can collide to the same CM vacuum, which still prevents an identification between the two spaces beyond the isolated solutions.
     \item for $\mathbb C^2/\mathbb Z_{k}$ a new class of isolated Bethe vacua was recently found \cite{Amariti:2026pen} and identified with all the massive vacua of the \textit{spin Calogero--Moser} integrable system \cite{GibbonsHermsen1984}. Such models describe the vacua structure of the $\mathcal{N} = 2$ theory mass-deformed to $\mathcal{N} =1^*$ \cite{Dorey:2001qj}. It is currently still unknown if the correspondence between Bethe vacua and massive vacua of the spin-CM systems can be extended further to the massless sector of vacua of the theory. Indeed, it is known that such integrable systems describe continuous branches of solutions, as explicitly shown for instance in the case of $\mathbb C^2/\mathbb Z_{k}$ in \cite{Hollowood:2002zk}, associated to the massless Coulomb vacua of the $\mathcal{N} =1^*$ theory. Additionally, it might happen that the correspondence is only partial and restrict to a subset of solutions of the Bethe equation, namely there can also be new isolated or continuous solutions, unrelated to any CM vacuum.
     \item It is interesting to observe that at least when restricting to simply-laced gauge algebras, the index appears to be directly connected with the integrable system associated to the theory via the SW curve, with the Bethe vacua being related to the vacua of the mass-deformed $\mathcal{N} =1^*$ theory. Leveraging SW constructions, one might then expect analogous results also for other 4d $\mathcal N = 2$ theories. The cases of $B_n, C_n$ remain puzzling from this perspective as the $\mathcal{N} =1^*$ theory for the case of $\mathcal{N} = 4$ SYM is described by a twisted Calogero--Moser system.
\end{itemize}

In this work, we introduce an algebro-geometric rewriting of the BAE, providing a new framework to successfully test the BAE-CM conjecture. Indeed, the equations determining the CM vacua equations are naturally written in terms of polynomials. Hence, expressing the BAEs in the same polynomial language will prove instrumental in clarifying the connection with integrable systems.
Interestingly, the polynomial reformulation also reveals a geometric description of the Bethe equations of $\mathcal{N}=4$, in terms of (complex) lines intersecting an elliptic curve $\mathbb E$. We mainly focus on the $\mathcal N = 4$ $\mathrm{SU}(N)$ case, but we show how our method can also be applied to other 4d $\mathcal N = 1$ SCFTs.  Along the way, we unveil geometric properties of such continuous solutions, such as counting the number of their irreducible components, the genus of the components, and their relations with the symmetries of the SCFTs. We then further investigate in more generality the possible connection between the Bethe Ansatz equations and the equations governing the vacua of the classical integrable systems arising from the SW description of the theories under consideration. In particular, we investigate the BAEs of the $\mathbb{C}^2/\mathbb{Z}_2$ necklace theory and of $\mathcal{N}=2$ $\mathrm{SU}(2)$ SQCD with four flavors, finding evidence for a correspondence with the spin
Calogero--Moser and $\mathrm{BC}_1$ Inozemtsev integrable
systems, respectively.

\paragraph{Outline}
The paper is organized as follows. In \Cref{sec:2}, we review the relevant notions on the superconformal index, the Bethe Approach to its computation, and the state of the art concerning its connections with integrable systems. In \Cref{sec:section3}, we present our new algebro-geometric method, listing general features of the Bethe and CM vacua that become evident in our language. We focus on three aspects: the explicit CM limit for the $\mathcal N = 4$ case, the geometric interpretation of BAE in terms of lines intersecting the elliptic curve, and the relation between symmetries of the BAE, the monodromies of the continuous component (seen as covers of irreducible varieties) and the symmetries of the SCFT. In \Cref{sec:N=4examples}, we analyse the $\mathcal N = 4$ case. In \Cref{sec:su2} and \Cref{sec:su3},  we  recover, with our methods, the known solutions for $\mathrm{SU}(2), \, \mathrm{SU}(3)$. Then, in \Cref{sec:su4} we analytically show (under mild assumptions) that the Bethe vacua of $\mathrm{SU}(4)$ display three irreducible one-dimensional components. We then show analytically that $\mathrm{SU}(5)$ has, as expected by the CM vacua, a one-dimensional, possibly reducible, branch of solutions. Finally, in \Cref{sec:usp4} we apply our technique to a non-simply laced gauge algebra, $\mathfrak{usp}(4)$, recovering the result of \cite{Fazzi:2026wkb}.  
In \Cref{sec:othermodels}, we apply our method to other 4d $\mathcal N = 1$ SCFTs to analytically compute their Bethe Vacua. In \Cref{sec:C2/Z2}, we analyse the Bethe vacua of the $\mathcal N  =2$ $\mathbb C^2/\mathbb Z_2$ necklace quiver with  $\mathrm{SU}(2)$ gauge nodes, recovering the two expected continuous solutions in the spin CM limit, and showing that they recombine into a single solution in the Bethe case. We then, in \Cref{sec:conifold}, study a mass deformation of this model, recovering the Bethe vacua of the conifold theory. 
Finally, in \Cref{sec:sqcd}, we apply our techniques to
$\mathcal{N}=2$ $\mathrm{SU}(2)$ SQCD with four flavors,
analytically determining its six Bethe vacua, in agreement
with the number of massive vacua predicted by the associated
integrable system. Going beyond this matching,
we show that the Bethe equation can be interpreted as a
finite-difference deformation of the equation determining
the critical points of the $\mathrm{BC}_1$ Inozemtsev
potential. Exploiting the equivalent description in terms
of the rational Gaudin model, we further establish an
explicit dictionary between the chemical potentials
entering the BAEs and the parameters of the corresponding
SW integrable system.
We then draw our final conclusions in \Cref{sec:conclusions}.

\section{The Superconformal Index in the Bethe Ansatz approach}
\label{sec:2}
Let us consider a 4d $\mathcal N = 1$ Superconformal Field Theory (SCFT). 
We can pick a $\mathfrak{su}(1|1)$ subalgebra of its superconformal algebra, with generators $ Q,  S=Q^{\dagger}$.
Denoting by $R$ the generator of the superconformal $\mathrm{U}(1)_r$ R-symmetry,
we can define the \textit{superconformal index}, counting the short representations of the superconformal algebra $\mathfrak{su}(2,2|1)$, i.e., counting states in the cohomology of the chosen $Q$ as 
\begin{equation}
\label{eq:indexdefgeneral}
    \mathcal I = \text{Tr}(-1)^Fp^{J_1 + \frac{R}{2}}q^{J_2 + \frac{R}{2}}\prod_f v_{\mu}^{Q_{\mu}},
\end{equation}
with $F$ the fermion number, $J_1, J_2$ the Cartan generators of  $\mathrm \mathfrak{su}(2)\times \mathrm \mathfrak{su}(2) \cong \mathrm \mathfrak{so}(4)$, and $Q_{\mu}$ the generators of the possible extra flavor symmetries. We denote by $\sigma, \tau$ and $\Delta_\mu$ the chemical potentials associated with $p,q$ and $v_{\mu}$: 
\begin{equation}
    p = e^{2 \pi i \sigma}, \qquad q = e^{2 \pi i \tau}, \qquad v_{\mu} = e^{2 \pi i \Delta_{\mu}}
\end{equation}

For a SCFT admitting a Lagrangian description, the superconformal index can be defined as the Euclidean supersymmetric partition function of the theory on $\mathbb S^1 \times \mathbb S^3$ \footnote{The index can be extended in this way, with this interpretation, to any 4d $\mathcal{N} = 1$ supersymmetric field theory with a $\mathrm{U}(1)_r$ symmetry \cite{Festuccia:2011ws}.}, with periodic boundary conditions for the fermions along the thermal circle $S^1$. In the presence of fugacities for the global symmetries, such boundary conditions can be twisted while preserving supersymmetry by analytic continuation of the chemical potentials to the complex plane. In this situation, the index can become a multiple cover over the space of chemical potentials \cite{Cassani:2021fyv}. For instance, the index of $\mathcal{N} = 4$ SYM has two inequivalent sheets, one in which the fermions have periodic boundary conditions and the the other in which the fermions have antiperiodic boundary conditions, and the index can be related to the thermal partition function of the theory, as discussed for instance in \cite{Cabo-Bizet:2018ehj, Aharony:2021zkr} and the index correctly captures the $N^2$ entropy of dual black holes. In the following, we will always work with the index analytically continued to the complex plane. Let us first associate a chemical potential
\begin{equation}
\label{eq:chemicalpot}
    \Delta_a \equiv  w_a(\xi) + r_a\,\frac{\sigma+\tau}{2},
\end{equation}
with $w_a$ the weight of the $a$-th chiral under the flavor symmetry, $\xi$ an element of the Cartan of the flavor group, and $r_a$ the R-symmetry charge to each chiral $a = 1, \dots, n_{\text{chirals}}$. 
\eqref{eq:chemicalpot} implies that for each monomial entering in the superpotential we have: 
 \begin{equation}
 \label{eq:chemicalpotmatching}
     \sum_{a=1}^{n_{\text{chirals}}} n_a\Delta_a = \tau + \sigma, 
 \end{equation}
 with $n_a$ the exponent of the $a$-th chiral in the considered monomial. In what follows, we will keep \eqref{eq:chemicalpot} implicit, and exploit the constraints \eqref{eq:chemicalpotmatching}.

Supersymmetric localization reduces the aforementioned $\mathbb S^1 \times \mathbb S^3$ path integral to a finite-dimensional integral over the Cartan torus $\mathbb T_{G}$ of the gauge group $G$
\begin{equation}
    \label{eq:indexPIgeneral}
    \mathcal I =  \kappa_{G}\int_{\mathbb T_{G}} \prod_{a = 1}^{\text{rank}(G)} \frac{d\mathrm{z}_a}{2 \pi i\mathrm{z}_a} \mathcal Z(\mathrm{z}_a),
    \qquad \kappa_G \equiv \frac{(p;p)_\infty^{\operatorname{rk}G}\,(q;q)_\infty^{\operatorname{rk}G}}{|\mathcal{W}_G|} \,,
    \end{equation}
    
with $\mathrm{z}_a$ the coordinates on the Cartan torus, $(x;q)_{\infty} = \prod_{j=0}^{\infty}(1-x q^{j})$ the $q$-Pochhammer symbol and $\mathcal W_{G}$ being the Weyl group. The integrand $\mathcal Z$ can be constructed from the field content of the theory as follows: 

\begin{equation}
\label{eq:integrand}
\mathcal{Z}(u;\Delta,\sigma, \tau) =
\frac{\displaystyle\prod_{a=1}^{n_{\text{chirals}}}\prod_{\rho_a}
\widetilde\Gamma\!\left(\rho_a(u)+\Delta_a;\sigma,\tau\right)}
{\displaystyle\prod_{\alpha\in\Phi}\widetilde\Gamma\!\left(\alpha(u);\sigma,\tau\right)}\,,
\qquad
\end{equation}
with $a =1, \dots, n_{\text{chirals}}$ labelling the chiral multiplets, and $\rho_a$ running, at fixed $a$, over all the gauge weights of the considered chiral.
\eqref{eq:integrand} contains the (modified) elliptic Gamma function $\widetilde{\Gamma}$ (expressed in terms of the holonomies) defined as follows: 
\begin{equation}
    \widetilde{\Gamma}(u;\sigma,\tau) \equiv \prod_{m,n \geq 0}\frac{(1-z^{-1} p^{m+1} q^{n+1})}{1-z p^m q^n}\Big \rvert_{z = e^{2 \pi i u},
    p = e^{2 \pi i \sigma},
    q = e^{2 \pi i \tau}}
\end{equation}

\paragraph{The Bethe Ansatz approach}
The integral \eqref{eq:indexPIgeneral} is generally difficult to compute, and to \textit{exactly} evaluate it, as a function of the fugacities of the global symmetries, one can leverage the Bethe Ansatz approach \cite{Closset:2017bse, Benini:2018mlo}. Restricting for simplicity to $\sigma = \tau$, the index can be recast as a sum over Bethe vacua $\mathcal M_{\text{BAE}}$,
\begin{equation}
\label{eq:BAformula}
    \mathcal{I} = \kappa_G \sum_{u \in \mathcal{M}_{\text{BAE}}} \mathcal{Z}(u, \Delta; \tau)\, H(u, \Delta; \tau)^{-1} \,, 
\end{equation}
where $\mathcal{Z}$ is the integrand of \eqref{eq:indexPIgeneral} and $\Delta$ collectively denotes the chemical potentials. The sum runs over the solutions $\mathcal M_{\text{BAE}}$ of the Bethe Ansatz Equations (BAEs)
\begin{equation}
\label{eq:BAEs}
    Q_i(u, \Delta; \tau) = 1 \,, \qquad \forall\, i = 1,\dots,\text{rk}(G) \,.
\end{equation}
In \eqref{eq:BAEs}, $i = 1,..., \text{rk}(G)$  and $Q_i$ are the Bethe Ansatz Operators (BAOs)
\begin{equation}
\label{eq:BAOs}
    Q_i(u, \Delta; \tau) \equiv  \prod_{a=1}^{n_{\text{chirals}}} \prod_{\rho_a} P\big(\rho_a(u) + \Delta_a; \tau\big)^{\rho_a^i} \,,
    \qquad
    P(u;\tau) \equiv \frac{e^{\pi i \left(u - \frac{u^2}{\tau}\right)}}{\theta_0(u;\tau)} \,,
\end{equation}
with $a = 1,..., n_{\text{chirals}}$ labelling the chirals of the theory, $\theta_0(u;\tau) = (z;q)_\infty\,(q/z;q)_\infty$, $z = e^{2\pi i u}$, $\Delta_a$ being the chemical potential of the $U(1)$ global symmetry associated with the chiral, and $\rho_{a}(u) = \sum_{i} \rho_a^i u_i$ being the $G$ weights associated to the $a$-th chiral. The BAOs are doubly periodic in $u$, namely, the BAEs are defined on the torus $u_i \sim u_i + 1 \sim u_i + \tau$ and hence are elliptic functions. We will then consider $u_i, \Delta \in \mathbb C$. They are also $\mathrm{SL}(2,\mathbb Z)$ modular invariant. Additionally, the full set of BAOs is invariant under the action of $\mathcal{W}_\mathfrak{g} \rtimes \mathrm{Out}(\mathfrak{g})$. Then, solutions to the BAEs organize into orbits under such symmetry groups. In particular, it turns out that only solutions with trivial stabilizers under the action of the Weyl group on the torus contribute to \eqref{eq:BAformula} \footnote{Some subtleties can arise \cite{Fazzi:2026wkb} in this argument for gauge algebras beyond type $A$. Furthermore, also the relation with the Calogero-Moser integrable system requires care due to subtleties arising from the choice of global variant of the gauge group \cite{Damia:2025bla}.}. 

Both the BAEs and the index are invariant under $\mathcal{W}_{\mathfrak{g}}$. As a consequence, solutions lying in orbits under $\mathcal{W}_{\mathfrak{g}}$ contribute equally to the index, with a degeneracy factor equal to the length of the orbit.  Then \emph{physical} solutions, namely those that provide distinct contributions to the index, are obtained by quotienting orbits of solutions under the Weyl group (and other symmetries of the index if present).

Finally, $H$ is the Jacobian
\begin{equation}
\label{eq:BAjacobian}
    H(u, \Delta; \tau) = \det_{i_1,i_2} \left[ \frac{1}{2\pi i}\, \frac{\partial Q_{i_1}(u, \Delta; \tau)}{\partial_{i_2} u} \right],
\end{equation}
with $u$ a variable that compactly denotes the various holonomies and $i_1, i_2 = 1,..., \text{rk}(G)$. 

A comment is in order. The expression \eqref{eq:BAformula} is directly applicable to isolated, non-degenerate Bethe vacua. In the presence of continuous families of solutions, the Jacobian $H$ vanishes and their contribution to the index requires a separate treatment \cite{Cabo-Bizet:2024kfe}.
Throughout this work, we focus primarily on the geometry
of the solution space of the BAEs rather than on the
explicit evaluation of such contributions.

\subsection{\texorpdfstring{The Bethe Ansatz Approach for $\mathcal N = 4$}{} $\mathrm{SU}(N)$ SYM}
$\mathcal{N}= 4$ $\mathrm{SU}(N)$ SYM is the maximally supersymmetric theory in four dimensions. In $\mathcal{N} = 1$ language it is defined by a single gauge group $G=\mathrm{SU}(N)$ and three adjoint matter fields interacting through a superpotential
\begin{equation}
    W = \mathrm{Tr}\Phi_1[\Phi_2,\Phi_3].
\end{equation}
The theory possess a $\mathrm{SU}(4)_R$ global symmetry group. Only a $\mathrm{SU}(3) \times U(1)_r$ subgroup is manifest in $\mathcal{N} =1$ language, with the $\mathrm{SU}(3)$ rotating the three adjoints and $\mathrm{U}(1)_r$ the $R$-symmery of the theory. Holographically the theory describes type IIB string theory in $\mathrm{AdS}_5 \times S^5$ and can be realized as the worldvolume theory of a single stack of $N$ D3 branes. 

Let us first define the following fugacities and chemical potentials: 
\begin{equation}
\label{eq:fugn=4}
    p = e^{2 \pi i \sigma},\qquad  q = e^{2 \pi i \tau}, \qquad  y_a = e^{2 \pi i \Delta_a} 
\end{equation}
with $y_1, y_2, y_3,$, with  being the fugacities of the global symmetry $\mathrm{SU}(3)$, that comes from the commutant of  the $\mathcal N = 1$ superconformal R-symmetry inside the $\mathfrak{so}(6) \cong \mathfrak{su}(4)$ of $\mathcal N = 4$. 
Then, we parameterize the global symmetries of the theory via $\Delta_a$ subject to 
\begin{equation}
    \Delta_1 + \Delta_2+\Delta_3 = 2\tau,
\end{equation}
enforced by the superpotential.

\eqref{eq:chemicalpotmatching} becomes $y_1 y_2 y_3 = pq$ in terms of the fugacities in \eqref{eq:fugn=4}. 

 From the field content of the theory, we get the following integrand for \eqref{eq:indexPIgeneral}
\begin{equation}
\mathcal Z = \prod_{a=1}^3 \tilde \Gamma(\Delta_a;\sigma,\tau)^{N-1} \prod_{i\neq j}^N \prod_{a=1}^3\frac{\widetilde{\Gamma}(u_{ij} + \Delta_a;\sigma, \tau)}{\widetilde{\Gamma}(u_{ij};\sigma,\tau)}
\end{equation}
with $\widetilde{\Gamma}$ the elliptic gamma function and $\Delta_a$ with $a = 1,2,3$ the chemical potentials associated with the three adjoint chirals. In the Bethe Ansatz approach we consider $\mathcal{Z}$ analytically continued to the complex plane. We parametrize, in \eqref{eq:indexPIgeneral}, the  fugacities of $\mathrm{SU}(N)$ as
\begin{equation}
\label{eq:holonomiessun}
    \mathrm{z}_i \in \mathbb T, \quad  \prod_i \mathrm{z}_i = 1, \quad i = 1,...,N.
\end{equation}
We can equivalently consider the (complexified) holonomies $u_i$, in terms of which \eqref{eq:holonomiessun} becomes 
\begin{equation}
    \sum_i u_i  = 0,
\end{equation}
with $u_i \in \mathbb E$, the elliptic curve of modular parameter $\tau$. 

Furthermore, for $\tau = \sigma$
we have the following quasi-periodicity conditions
\begin{equation}
\label{eq:quasiperiodicity}
    \mathcal Z(u- \delta_i\tau;\tau) = \frac{Q_i(u;\tau)}{Q_N(u;\tau)} \mathcal Z(u;\tau), \qquad  \mathcal Z(u- \delta_i;\tau) = \mathcal Z(u;\tau) 
\end{equation}
with $\delta_i$ sending $u_{j} \to u_j$ for $i \neq j$, and translating the $u_i$. The BAO $Q_i$ in this case can be rewritten as
\begin{equation}
    Q_i(u) \equiv \prod_{\Delta} \prod_{j\neq i}^N \frac{\theta(-u_{ij} + \Delta)}{\theta(u_{ij}+\Delta)},
\end{equation}
with $\Delta \in\{\Delta_1,\Delta_2,-\Delta_1-\Delta_2\}$, $\theta(x;\tau) \equiv i e^{\pi i(\tau/4-x)}(q;q)_\infty\theta_0(x;\tau)$ is the Jacobi $\theta_1$ function, where we redefined $\Delta_3\equiv=-\Delta_1-\Delta_2$ absorbing the $2\tau$ factor using the quasi-double periodicity properties of the Jacobi-theta functions. This will be a general fact, throughout the paper we will always be able to reabsorb such $2\tau$ factor in this way, then these parameters are well defined on a torus of lattice $\langle 1,\tau \rangle$. Additionally,
\begin{equation}
    \label{eq:uijdef}
    u_{ij} \equiv u_ i - u_j.
\end{equation}

\section{The geometry of \texorpdfstring{$\mathcal N = 4$}{} BAE}
\label{sec:section3}
In this section, we will present the main results that we obtained in this work about BAE. We will start, in \Cref{sec:generalrewriting}, by presenting the general rewriting of BAE equations in terms of rational functions, which was not applied so far to the computation of the superconformal index of elliptic models.\footnote{Computational algebraic geometry has been applied to Bethe ansatz equations of
integrable lattice models, using Gröbner bases and companion matrices
\cite{Jiang:2017phk}, primary decomposition \cite{LykkeJacobsen:2018nhn}, and trigonometric
extensions \cite{Bohm:2022ata}, as well as rational $Q$-systems for 3d
$\mathcal{N}=4$ twisted indices \cite{Gu:2022dac}. These are all models whose BAE are defined on a rational curve; the extension presented in this paper is to the elliptic case.} Our approach, in principle, applies to \text{any} 4d $\mathcal N = 1$ theory, and has the advantage of removing the complicated definitions of the $\theta, \wp, \wp'$, usually presented in terms of infinite sums over the lattice, at the relatively cheap price of introducing the Weierstrass equations. We will then specialise our approach to the $\mathcal N = 4$ case, with generic algebra $\mathfrak g$ in \Cref{sec:N=4rewriting}. The advantages of our approach, in the $\mathcal N = 4$ case, are multiples, connecting directly with algebraic geometry and with the Calogero--Moser equations, naturally formulated in terms of rational functions. Furthermore, our approach reduces the number of identities between special functions that we need to take into account to only two identities which we review in \Cref{sec:additionformula}. We will concretely leverage the rational functions rewriting to obtain the following results: 
\begin{enumerate}
\item In \Cref{sec:CMlimit}, we show explicitly how the BAEs reduce to the CM equations in the limit $\Delta_1\to 0$,
$\Delta_2\to 0$ considered in \cite{Fazzi:2026wkb}.
Our polynomial reformulation provides a natural perspective
on this limit: the BAEs can be regarded as a two-parameter
nonlinear deformation of the CM equations, with the latter
emerging at a distinguished locus in the parameter space
of the former. In this sense, the BAEs appear as the more
general structure, encompassing the CM equations as a
particular limiting case.

In \cite{Fazzi:2026wkb}, it was shown that solutions of the BAE tend to vacua (and poles) of CM in the aforementioned limit, and conjectured that \textit{all} the isolated CM solutions could be recovered from solutions of the BAEs. In this respect, our results give further evidence that reinforces and extends the conjecture. Indeed, in the following sections we show that the CM equations are a special point in the general space of parameter of the BAEs, namely, not only the third derivatives (as shown in \cite{Fazzi:2026wkb}), but the BAE themselves tend to the CM equations. Thus, it is natural to expect that every CM solution can be continuously deformed into a Bethe vacuum away from this limiting locus. Although our argument does not constitute a general rigorous mathematical proof of this statement,\footnote{A rigorous proof would pass through assessing the so-called algebraic flatness of the limit.} we provide non-trivial evidence for it in the case of $\mathrm{SU}(4)$ matching exactly the number of continuous solutions on both sides of the correspondence. Additionally, we will show in the subsequent \cref{sec:othermodels} that this seems to be a general fact. 

Notice further that it can well happen that along the flow from general BAEs in polynomial form to CM equations, some solutions may flow to poles of the CM equations. Another possible situation a priori is that some solutions may collide along the flow, so the analysis of the fate of the solutions in this CM limit is in general delicate.

\item In \Cref{sec:additionformula}, we will introduce the only two mathematical identities needed to solve the BAE equations in the rational formulation. These identities are the addition formula and duplication formula for the $\wp, \wp'$, and can be, by standard arguments, interpreted in terms of lines of $\mathbb P^2$ intersecting the elliptic curve $\mathbb E$. We will dub these lines as \textit{half-addition lines} in the rest of our work. 
\item In \Cref{sec:geometricintEuclidean} we will see that, surprisingly, also the BAE can be interpreted in terms of lines intersecting $\mathbb E$, which we will call \textit{Bethe lines}. We will comment how this break the resolution of the BAE into two steps. First, we can study the configuration of Bethe and half-addition lines, which can be interpreted as a classical \textit{Euclidean} geometry problem, which already permit to reduce the number of independent variables. Then, we can impose the Weierstrass equation, further reducing the number of variables to obtain $\mathcal M$. We will conclude by pointing out how the Bethe lines introduce a natural set of "angular" variables in terms of which the BAE read particularly easy. 
\item In \Cref{sec:symBAE}, we will study how the Weyl and $\text{Out}(\mathfrak g)$ symmetries of the problem strongly constrain the deformation family connecting the BAE with the CM equations. In particular, we give an argument (which we will test for the $\mathfrak g = \mathfrak{su}(4)$ case) which suggests that the number of irreducible component of the solution space is protected, in the case of $\mathcal N= 4$, with respect to this deformation, and hence coincides in the BAE and in the CM cases.)
\item In \Cref{sec:semiclassicallimit}, we will consider the rational limit of the BAE, which we can leverage to drastically simplifies the analysis.
\end{enumerate}

\subsection{General rewriting}
\label{sec:generalrewriting}
In this section, we will rewrite the BAE, typically written in terms of meromorphic functions on the elliptic curve,  in terms of rational functions of coordinates on 
\begin{equation}
 \left(\mathbb P^2\right)^L \quad \ni \quad ([X_{i}:Y_{i}:Z_{i}]), 
\end{equation}
with $L$ determined by the gauge group and the representations of the matter fields of the 4d $\mathcal N = 1$ theory we are starting with and $\left(\mathbb P^2\right)^L $ the ambient space cut by  the Weierstrass  equations, which reads, in the in the open patch $Z_i \neq 0$, 
\begin{equation}
\label{eq:wei}
    Y_{i}^2 = 4 X_{i}^3 - g_2(\tau) X_{i} - g_3(\tau).
 \end{equation}
Let $u \in \mathbb C/\Lambda$ be a point on the elliptic curve,  with $\Lambda \equiv \langle1, \tau \rangle_{\mathbb Z}$ and $\tau$ the modular parameter of the elliptic curve. An elliptic function is a doubly periodic meromorphic function $f(u)$ of $u$:
\begin{equation}
    f(u+1) = f(u+\tau) = f(u),
\end{equation}
and is typically written in terms of infinite sums over the lattice points.

 All the elliptic functions can be expressed as \textit{rational} functions of $x \equiv \wp(u), y \equiv \wp'(u)$: 
 \begin{equation} \label{eq:ellfunctiontorationalsec3}
    f = \frac{N_f(x(u),y(u))}{D_f(x(u),y(u))},
 \end{equation}
 with $N_f,D_f$ polynomials in $x,y$.
 Such a rational expression can be constructed from the divisor
of $f$, namely from the knowledge of its zeros and poles,
together with their multiplicities. Indeed, denoting by $O$
the origin of the elliptic curve, the divisors of the
Weierstrass functions are given by
\begin{equation}
\label{eq:divisorsWeierstrass}
\begin{aligned}
    \operatorname{div}(\wp)
    &= [a]+[-a]-2[O],\\
    \operatorname{div}(\wp')
    &= \left[\frac{1}{2}\right]
    +\left[\frac{\tau}{2}\right]
    +\left[\frac{1+\tau}{2}\right]-3[O],
\end{aligned}
\end{equation}
with $\tfrac{1}{2},\tfrac{\tau}{2},\tfrac{1+\tau}{2}$ half-periods on the torus, known also as 2-torsion points, and
where $\wp(a)=0$. In particular, $\wp$ and $\wp'$ have poles
of order two and three at the origin, respectively, and
generically all their zeros are simple.\footnote{For special
values of $\tau$, the two zeros of $\wp$ can coincide, giving
rise to a double zero.}

Then, we can construct the rational expression in the following way.
Indeed, let
\begin{equation}
    D=\sum_{i=1}^{k}m_i[p_i]
\end{equation}
be the effective divisor encoding the poles $p_i$ of $f$
and their respective multiplicities $m_i$.
By the Riemann--Roch theorem, the space $\mathcal L(D)$
of meromorphic functions whose poles are bounded by $D$
has dimension
\begin{equation}
    \dim_{\mathbb C}\mathcal L(D)=\deg D=\sum_{i=1}^{k}m_i,
\end{equation}
provided that $\deg D>0$.

The space $\mathcal L(D)$ admits a basis consisting of rational
functions $R_i(x,y)$ of the elliptic coordinates $x$ and $y$.
The function $f$ can therefore be expressed as a linear
combination of these basis elements,
\begin{equation}
    f(u)=\sum_{i=1}^{\deg D} c_i R_i(x(u),y(u)).
\end{equation}
While the poles of $f$ and their multiplicities are already
encoded in the choice of $D$, its zeros provide linear
constraints on the coefficients $c_i$. In particular, denoting
by $q_s$ the zeros of $f$ and by $n_s$ their multiplicities,
one has
\begin{equation}
    \left.
    \sum_{i=1}^{\deg D} c_i
    \frac{d^k}{du^k}R_i(x(u),y(u))
    \right|_{u=q_s}=0,
    \qquad k=0,\ldots,n_s-1.
\end{equation}
Hence, given the zeros and poles of an elliptic function,
together with their multiplicities, its rational expression
can be obtained by solving a linear system for the
coefficients $c_i$. This determines $f$ up to an overall
non-zero multiplicative constant, which can be fixed by
evaluating the function at a generic point.

This procedure is particularly convenient for elliptic
functions expressed as ratios of Jacobi theta functions.
Indeed, $\theta_1(u-\hat u;\tau)$ has simple zeros at
\begin{equation}
\label{eq:thetazeros}
    u=\hat u+m+n\tau,\qquad m,n\in\mathbb Z,
\end{equation}
and no poles in $\mathbb C$. Hence, whenever a ratio of
theta functions defines an elliptic function, its divisor
can be directly read off from the arguments of the theta
functions, providing a starting point for its rational
reformulation.

 We can then completely forget about the infinite sum over lattice points defining $f$, and work just with rational functions, by writing each $f$ as in \eqref{eq:ellfunctiontorationalsec3}, forgetting about the $u$-dependence in $(x(u),y(u))$,  and  adding the Weierstrass equation: 
 \begin{equation}
\label{eq:weierstrasssec3}
     y^2 = 4 x ^3 -g_2 x -g_3.
 \end{equation}
 In \eqref{eq:weierstrasssec3}, we are just looking at an affine patch on $\mathbb E$, and the complete expression of \eqref{eq:ellfunctiontorationalsec3} and \eqref{eq:weierstrasssec3} is obtained by homogenizing 
 \begin{equation}
     (x,y) \quad \to \quad [X:Y:Z] \in \mathbb P^2, \qquad  y^2 = 4 x ^3 -g_2 x -g_3 \quad \to \quad  ZY^2 = 4 X ^3 -g_2 X Z^2 -g_3 Z^3,
 \end{equation}
Let us consider the case in which we want, as in the BAE, study the zero locus of $f$. The previous procedure tells us that $f = 0 \subset \mathbb E$ can be also described as  
\begin{equation}
\label{eq:singlevar}
    \begin{cases}
        \frac{N_f}{D_f} = 0, \\
        Z Y^2 = 4 X^3 -g_2 X Z^2 - g_3 Z^3
    \end{cases}
    \qquad \subset \mathbb P^2 \ni [X:Y:Z]. 
\end{equation}
The multivariable case $f(u_I): \mathbb E^{I} \to \mathbb C$ can be studied analogously, and (a corollary of) the Chow Theorem  ensures that the zero locus of a set of meromorphic functions $f_J(u_I) = \frac{N_J}{D_J}$ in $\mathbb E^I$ is isomorphic to the set of solutions of
    \begin{equation}
\label{eq:algebrizationexistence}
    \begin{cases}
        \frac{N_{J}}{D_{J}} = 0, \\
        Z_I Y_I^2 = 4 X_I^3 -g_2 X_I Z_I^2 - g_3 Z_I^3
    \end{cases}
    \qquad \subset \mathbb P^2 \ni [X_I:Y_I:Z_I] 
\end{equation}
for all $J$. This guarantees that a rewriting of the BAE in terms of rational functions for \textit{any} 4d $\mathcal N = 1$ SCFT exists. In what follows, we will specialize to the case of $\mathcal N = 4$ with gauge algebra $\mathfrak g$, and we will obtain the general rewriting of the BAEs in terms of rational functions for any $\mathrm{rk}(\mathfrak{g})$ for \eqref{eq:algebrizationexistence}. We will then explore the consequences of such formulation of the BAEs. We will then explore other cases, such as the affine $A_1$ quiver, the $\mathcal N = 2$ conformal $\mathrm{SU}(2)$ SQCD, and the conifold theory with gauge groups $\mathrm{SU}(2)$ in \cref{sec:othermodels}.

\subsection{4d \texorpdfstring{$\mathcal N = 4$}{} SYM}
\label{sec:N=4rewriting}
In this section, we will explicitly rewrite the BAE of $\mathcal N = 4$ SYM in terms of rational functions of 
\begin{equation}
x_{\alpha} = \wp(u_{\alpha}), \qquad y_{\alpha} \equiv \wp'(u_{\alpha}),
\end{equation}
with $\alpha$ running on the \textit{positive} roots $\Phi_{+}$ of the gauge algebra $\mathfrak{g}$.
Following \cite{Benini:2021ano}, the general form of the reduced BAE is 
\begin{equation}
\label{eq:BAEmainn=4}
 \qquad Q_i = (-1)^{N-1},
\end{equation}
with $Q_i$ the Bethe Ansatz Operator (BAO).  
In the remaining part of this section, we will use the following relation: 
\begin{equation}
\label{eq:impeqN=4}
   \prod_{a=1}^3 \frac{\theta_1(\Delta_a-\alpha(u) )}{\theta_1(\Delta_a+\alpha(u))} = \frac{y_{\alpha} - (mx_{\alpha}+q)}{y_{\alpha}+(mx_{\alpha}+q)}, 
\end{equation}
with $m,q$ determined in terms of the $\Delta_{a}$ (the R-charges under the $\mathfrak{su}_R(3) \subset \mathfrak{su}(4)_R$) by requiring that the line  $L(y_{\alpha},x_{\alpha}) =0 $ passes through the three points $u_{\alpha}= \Delta_a \in \mathbb E$:  
\begin{equation}
\label{eq:linerelation}
    L(y,x) \equiv y-(mx+q), \qquad  L(y(\Delta_a),x(\Delta_a)) = 0 \qquad \forall a,
\end{equation}
namely 
\begin{equation}
    \label{eq:mptoRsymchemicals}
     m = \frac{\wp'(\Delta_2)- \wp'(\Delta_1)}{\wp(\Delta_2)-\wp(\Delta_1)}, \quad q = \wp'(\Delta_1) -m \wp(\Delta_1). 
\end{equation}
We note that the locus $L= 0$ \eqref{eq:linerelation} passes also through the point $(\wp(\Delta_3),\wp'(\Delta_3))$, as three points on $\mathbb E_{\tau}$ are on a line of $\mathbb P^2$ if and only if 
\begin{equation}
\label{eq:alignabel}
    \Delta_1 +\Delta_2 +\Delta_3 = 0. 
\end{equation}
It is convenient to define also the following combination: 
\begin{equation}
\label{eq:chidef}
    \chi_{\alpha} = m x_{\alpha} + q.
\end{equation}
\eqref{eq:impeqN=4} follows from the Bezout and Abel theorems. The Bezout theorem states that two curves of degrees $d_1,d_2$ in $\mathbb P^2$ intersects in $d_1  d_2$ points. In particular, an elliptic curve (which is $\mathbb P^2$ cubic, $d_1 = 3$) and a line (which is defined as the zero locus  degree $d_2 = 1$ curve) intersect in three points. Secondly, the Abel theorem says that if a meromorphic function on $\mathbb E$ has zeros in $q_1, ..., q_l$, and poles in $p_1,...,p_l$, then 
\begin{equation}
\label{eq:abel}
    \sum_{s=1}^{l} q_s = \sum_{s=1}^l p_s
\end{equation} on the elliptic curve. Furthermore, if a set of $2l$ points satisfies   \eqref{eq:abel}, then there exists a meromorphic function, determined up to a non-zero multiplicative constant, such that the $q_s$ and $p_s$ are, respectively, its zeros and poles. 
Let us apply this to \eqref{eq:impeqN=4}.  $\theta_1(u-\hat{u})$ has a zero in $\hat{u}$, and no poles. Hence, the left hand side of \eqref{eq:impeqN=4} has zeros in $\Delta_a$, and poles in $-\Delta_a$, with $a = 1,2,3$.  The zero locus of the numerator of the right-hand side of \eqref{eq:impeqN=4} intersects, by Bezout theorem, the elliptic curve in three points, $\Delta_1, \Delta_2, \Delta_3$. Then, Abel theorem ensures the existence of an elliptic function with a pole of order three at the lattice point, and zeros at $\Delta_a$. Such a function, up to a multiplicative constant, is $y_{\alpha} - (mx_{\alpha}+q)$, with the pole of order three being the one of $y_{\alpha}$. 
Running the same analysis for the denominator, the poles at the lattice point cancel, showing that \eqref{eq:impeqN=4} has poles at $-\Delta_a$ and zeros at $\Delta_a$, as expected by the expression in terms of $\theta_1$. This determines the expression on the right-hand side of \eqref{eq:impeqN=4} up to a multiplicative constant, which can be fixed by evaluating the expression at any given point.
Let us consider first the $\mathfrak g = \mathfrak{su}(N)$ case. The positive roots can be taken to be 
\begin{equation}
\label{eq:roots}
    \alpha_{ij}(u) = u_{ij} =u_i - u_j, \qquad i < j,
\end{equation}
with $u$ in the Cartan algebra $\mathfrak h$ of $\mathfrak{su}(N)$. In this work, we will mainly analyse the simply-laced case $\mathfrak g = \mathfrak{su}(N)$, which requires
\begin{equation}
    \label{eq:tosu}
    \sum_{i=1}^N u_i = 0. 
\end{equation}
Using \eqref{eq:BAEmainn=4}, the reduced BAE becomes 
\begin{equation}
\label{eq:reducedBAn=4final}
    Q_{i} = \prod_{i\neq j}\prod_{\Delta} \frac{\theta_1(\Delta-u_{ij} )}{\theta_1(\Delta+u_{ij})} = \prod_{i \neq j}^N(-)\frac{L(y_{ij},x_{ij})}{L(-y_{ij},x_{ij})} = (-1)^{N-1}.
\end{equation}
It is suggestive to notice how the $(-1)^{N-1}$ sign of the reduced BAEs cancel with a corresponding $(-1)^{N-1}$ appearing naturally in this rational reformulation of the equations.
We can clear the denominators, to have an expression valid on the Zariski open set $y_{ij} \neq \chi_{ij}$. Defining
\begin{equation}
    P_i(x_{ij},y_{ij}) \equiv \prod_{\substack{j\neq i}}^{N} L(y_{ij},x_{ij}),
\end{equation}
we get
\begin{align}
\label{eq:BAEn=4polyform}
 P_i(x_{ij},y_{ij}) =  P_i(x_{ij},-y_{ij})\,,
  \qquad i = 1,\dots,N\,.
\end{align}
Splitting $P_i$ into an even $P_i^{ev}$ and a odd part $P_i^{odd}$ under the involution $ y_{ij}\to -y_{ij}$ we obtain 
\begin{equation}
    Q_i = (-1)^{N-1} \iff P_i^{odd}(x_{ij},y_{ij}) = 0,
\end{equation}
in the open set where $y_{ij}\neq \pm \chi_{ij}$.\footnote{Therefore, one need to verify that the solution found in the polynomial analysis satisfies $y_{ij} \neq \chi_{ij}$. This is a general comment for each polynomial equation that we will derive from a rational equation.} Notice that both $y_{ij}=\chi_{ij}$ and $y_{ij}=-\chi_{ij}$ enter in the denominators of \eqref{eq:reducedBAn=4final} as each $u_{ij}$ enters both at the numerator of $Q_j$ and at the denominator of $Q_i$ respectively.

\eqref{eq:reducedBAn=4final} and \eqref{eq:BAEn=4polyform} are our general polynomial rewriting of the $\mathcal N = 4$ $\mathfrak{su}(N)$ BAEs. Notice such equations are equivalent to a simple polynomial obtained by taking the product of $N-1$ complex lines, hence it is linear in each variable. The oddness condition of such polynomial arising specifically from the $(-1)^{N-1}$ factor on the right hand side of the reduced equations \eqref{eq:reducedBAn=4final}, implies we only need to consider monomials of odd degrees in the $y$ variables.
The generic form of such equations is then a sum of total degree $N-1$ monomials, odd under $y\to-y$:
\begin{equation}
    P_i^{odd}= \sum_{j=0}^{\lfloor (N-2)/2 \rfloor} Y^{2j+1} \Xi ^{N-2j-2},
\end{equation}
with $Y^{2j+1}$ schematically indicating the total degree in y of the product of $2j+1$ distinct $y_{ij}\cdot \cdot \cdot y_{mn}$ and similarly for $\Xi$ we indicate the monomial of degree $N-2j-2$ in $\chi_{ij}\cdot \cdot \cdot \chi_{mn}$.

\subsubsection{General \texorpdfstring{$\mathfrak g$}{} SYM}

Let us consider the general case of $\mathcal{N}=4$ SYM with a simple gauge algebra $\mathfrak g$.
Since every positive root is paired with a negative root, the rational formulation of the BAEs can be straightforwardly extended to any simple Lie algebra $\mathfrak g$:
\begin{equation}
\label{eq:BAEtheta}
    Q_i = \prod_{\alpha\in\Phi^+}\left(\prod_{\Delta}
    \frac{\theta(-\alpha(u)+\Delta)}{\theta(\alpha(u)+\Delta)}\right)^{\alpha_i}
    = \prod_{\alpha\in\Phi^+}\left(-\frac{L(y_\alpha,x_\alpha)}{L(-y_\alpha,x_\alpha)}\right)^{\alpha_i},
\end{equation}
where $\Phi$ is the root system of $\mathfrak g$, $\Phi^+$ is the corresponding set of positive roots, and $\alpha_i=\alpha(v_i)$ is the pairing of the root $\alpha$ with the $i$-th vector $v_i$ of a chosen basis of the cocharacter lattice. As discussed in \cite{MARIOFazzi:2026fao}, different choices of the cocharacter lattice and of its basis lead to different formulations of the BAEs for the same gauge algebra, with the possible lattices being classified by the global forms of the gauge group. For instance, for $\mathfrak{su}(N)$, the original BAEs are associated with the simply connected form $\mathrm{SU}(N)$, whereas the reduced BAEs correspond to the $\mathrm{PSU}(N)=\mathrm{SU}(N)/\mathbb Z_N$. Furthermore, we have defined $x_\alpha=\wp(\alpha(u))$ and $y_\alpha=\wp'(\alpha(u))$.
In our conventions, the BAEs are given by
\begin{equation}
    Q_i=(-1)^{2\rho(v_i)}, \qquad \rho=\frac{1}{2}\sum_{\alpha\in\Phi^+}\alpha,
\end{equation}
where $\rho$ is the Weyl vector. Consequently, the BAEs take the rational form
\begin{equation}
    \prod_{\alpha\in\Phi^+}\left(\frac{L(y_\alpha,x_\alpha)}{L(-y_\alpha,x_\alpha)}\right)^{\alpha_i}=1.
\end{equation}

Let us spell out the various cases explicitly, working in the standard orthogonal basis for the classical root systems.

\paragraph{\boldmath $D_N$ case}
The positive roots of $D_N$ are $e_i-e_j$ and $e_i+e_j$, with $1\leq i<j\leq N$. We introduce the variables
\begin{equation}
\label{eq:DNroots}
    u_{ij}=u_i-u_j=-u_{ji}, \qquad v_{ij}=u_i+u_j=v_{ji},
\end{equation}
defined for all $i\neq j$. The Bethe operators \eqref{eq:BAEtheta} then read
\begin{align}
\label{eq:BAEtorationalBnerer}
    Q_i &= \prod_{\Delta}\prod_{j\neq i}^{N}
    \frac{\theta(\Delta-v_{ij})\theta(\Delta-u_{ij})}{\theta(\Delta+v_{ij})\theta(\Delta+u_{ij})} \nonumber\\
    &= \prod_{j\neq i}^{N}
    \frac{L(\hat{y}_{ij},\hat{x}_{ij})}{L(-\hat{y}_{ij},\hat{x}_{ij})}
    \frac{L(y_{ij},x_{ij})}{L(-y_{ij},x_{ij})},
\end{align}
with
\begin{equation}
\label{eq:Dnxydef}
    (\hat{x}_{ij},\hat{y}_{ij})\equiv(\wp(v_{ij}),\wp'(v_{ij})), \qquad
    (x_{ij},y_{ij})\equiv(\wp(u_{ij}),\wp'(u_{ij})).
\end{equation}
Since $2\rho(e_i)=2(N-i)$ is even for every $i$, the BAEs are
\begin{equation}
\label{eq:BAEexplicitDN}
    Q_i=1 \quad\Longleftrightarrow\quad
    \prod_{j\neq i}^{N}\frac{L(\hat{y}_{ij},\hat{x}_{ij})}{L(-\hat{y}_{ij},\hat{x}_{ij})}
    \frac{L(y_{ij},x_{ij})}{L(-y_{ij},x_{ij})}=1.
\end{equation}

\paragraph{\boldmath $B_N$ case}
The positive roots of $B_N$ consist of the long roots $e_i-e_j$ and $e_i+e_j$, with $i<j$, and the short roots $e_i$, with $i=1,\ldots,N$. In addition to the variables introduced in \eqref{eq:DNroots}, we define
\begin{equation}
\label{eq:rootsBN}
    z_i=u_i.
\end{equation}
The Bethe operators \eqref{eq:BAEtheta} read
\begin{align}
\label{eq:BAEtorationalBn}
    Q_i &= \prod_{\Delta}\left[\frac{\theta(\Delta-z_i)}{\theta(\Delta+z_i)}
    \prod_{j\neq i}^{N}\frac{\theta(\Delta-v_{ij})\theta(\Delta-u_{ij})}{\theta(\Delta+v_{ij})\theta(\Delta+u_{ij})}\right] \nonumber\\
    &= -\frac{L(y_i,x_i)}{L(-y_i,x_i)}\prod_{j\neq i}^{N}
    \frac{L(\hat{y}_{ij},\hat{x}_{ij})}{L(-\hat{y}_{ij},\hat{x}_{ij})}
    \frac{L(y_{ij},x_{ij})}{L(-y_{ij},x_{ij})},
\end{align}
with
\begin{equation}
\label{eq:BNxydef}
    (x_i,y_i)\equiv(\wp(z_i),\wp'(z_i)),
\end{equation}
and the other elliptic coordinates defined as in \eqref{eq:Dnxydef}.
Since $2\rho(e_i)=2(N-i)+1$ is odd for every $i$, the BAEs are
\begin{equation}
\label{eq:BAEexplicitBN}
    Q_i=-1 \quad\Longleftrightarrow\quad
    \frac{L(y_i,x_i)}{L(-y_i,x_i)}\prod_{j\neq i}^{N}
    \frac{L(\hat{y}_{ij},\hat{x}_{ij})}{L(-\hat{y}_{ij},\hat{x}_{ij})}
    \frac{L(y_{ij},x_{ij})}{L(-y_{ij},x_{ij})}=1.
\end{equation}
In particular, for $N=1$ the equation reduces to \eqref{eq:reducedBAn=4final}, upon identifying $x_1$ and $y_1$ with $x_{12}$ and $y_{12}$, respectively.

\paragraph{\boldmath $C_N\cong\mathfrak{usp}(2N)$ case}
The positive roots of $C_N$ consist of the short roots $e_i-e_j$ and $e_i+e_j$, with $i<j$, and the long roots $2e_i$, with $i=1,\ldots,N$. In addition to the variables introduced in \eqref{eq:DNroots}, we define
\begin{equation}
\label{eq:rootsCN}
    z_i=2u_i.
\end{equation}
The Bethe operators \eqref{eq:BAEtheta} read
\begin{align}
\label{eq:BAEtorationalCn}
    Q_i &= \prod_{\Delta}\left[\left(\frac{\theta(\Delta-z_i)}{\theta(\Delta+z_i)}\right)^2
    \prod_{j\neq i}^{N}\frac{\theta(\Delta-v_{ij})\theta(\Delta-u_{ij})}{\theta(\Delta+v_{ij})\theta(\Delta+u_{ij})}\right] \nonumber\\
    &= \left(\frac{L(y_i,x_i)}{L(-y_i,x_i)}\right)^2\prod_{j\neq i}^{N}
    \frac{L(\hat{y}_{ij},\hat{x}_{ij})}{L(-\hat{y}_{ij},\hat{x}_{ij})}
    \frac{L(y_{ij},x_{ij})}{L(-y_{ij},x_{ij})},
\end{align}
with the elliptic coordinates defined as in \eqref{eq:Dnxydef} and \eqref{eq:BNxydef}, now with $z_i=2u_i$.
Since $2\rho(e_i)=2(N-i+1)$ is even for every $i$, the BAEs are
\begin{equation}
\label{eq:BAEexplicitCN}
    Q_i=1 \quad\Longleftrightarrow\quad
    \left(\frac{L(y_i,x_i)}{L(-y_i,x_i)}\right)^2\prod_{j\neq i}^{N}
    \frac{L(\hat{y}_{ij},\hat{x}_{ij})}{L(-\hat{y}_{ij},\hat{x}_{ij})}
    \frac{L(y_{ij},x_{ij})}{L(-y_{ij},x_{ij})}=1.
\end{equation}

\paragraph{Exceptional algebras}
The same procedure can be applied to the exceptional Lie algebras $\mathfrak{g}_2$, $\mathfrak f_4$, $\mathfrak e_6$, $\mathfrak e_7$ and $\mathfrak e_8$, allowing their BAEs to be straightforwardly recast in terms of rational functions of the elliptic coordinates $(x_\alpha,y_\alpha)$ associated with their respective root systems.

\subsection{The Calogero--Moser limit}
\label{sec:CMlimit}

We can now use the rewriting \eqref{eq:BAEtheta} to immediately prove that the BAE reduce to the Calogero--Moser equations in the specific limit
\begin{equation}
\label{eq:paramlimitCM}
 q \to \infty, \qquad \frac{m}{q} \to 0. 
\end{equation}
Plugging the $y = m x + q$ in the Weierstrass equation, we can write $q^2$ and $m/q$ as functions of $\wp(\Delta_a)$:
\begin{equation}
  q^2 =  4 \wp(\Delta_1)\wp(\Delta_2)\wp(\Delta_3) -g_3, \qquad \frac{m}{q} = -\,\frac{g_2 + 4\left[\wp(\Delta_1)\wp(\Delta_2) + \wp(\Delta_1)\wp(\Delta_3) + \wp(\Delta_2)\wp(\Delta_3)\right]}{2\left[4\,\wp(\Delta_1)\wp(\Delta_2)\wp(\Delta_3) - g_3\right]}.
\end{equation}
To make $q$ diverge we need to send at least one of the $\Delta_a$ to zero. Without generality loss, let us send $\Delta_1 \to 0$, then we have $\Delta_2 \to - \Delta_3$, and hence 
\begin{equation}
    q^2 \sim 4\wp(\Delta_1) \wp(\Delta_2)^2, \qquad \frac{m}{q} \sim -\frac{1}{\wp(\Delta_2)}
\end{equation}
which goes to zero only if $\Delta_2$ also goes to zero. 
We note that any directional limit $\Delta_a \sim \epsilon^{2n_a}$, with $\epsilon \to 0$ and $n_a > 0$, always satisfies \eqref{eq:paramlimitCM}: the direction that we use to approach the CM point always give the same result, consistently with the result of \cite{Fazzi:2026wkb}.\footnote{Indeed, the Taylor expansions of the $\wp(\Delta)$ around zero is $\wp \sim \frac{1}{\Delta^2} + \dots$, and hence $\wp(\epsilon^{n}) \sim \frac{1}{\epsilon^{2n}}$. Plugging such expansion in the expression of $m, q$, we get \eqref{eq:paramlimitCM} for each $n_a$.} 

Let us prove that \eqref{eq:paramlimitCM} gives the CM equations. Indeed, we have that 
\begin{equation}
\chi_{\alpha} = m x_{\alpha} + q \qquad \to \qquad q,
\end{equation}
and the  BAE become, written in terms of $P_i^{odd}$ 
\begin{equation}
P_i^{odd} \to q^{N-2} \left(\sum_{\alpha>0}\alpha_i\, y_{\alpha}\right) + O(q^{N-3}) = 0, 
\end{equation}
with the leading order exactly reproducing the equations of the untwisted Calogero--Moser extrema
\begin{equation}
    \sum_{\alpha>0}\alpha_i \wp'(\alpha(u)) = 0.
\end{equation}
Thanks to the rational rewriting of the equation, we can see that the BAEs of $\mathcal{N} = 4$ SYM can be regarded as a
two-parameter nonlinear deformation of the Calogero--Moser
equations, with the latter emerging at a particular locus
in the parameter space of the former. Rather than viewing
the BAEs as equations associated with a specific integrable
system, this observation suggests a reversal of perspective:
the BAEs constitute a more general family of equations,
within which the Calogero--Moser equations arise as a
particular limit point in their parameter space.

\subsection{Independent variables and addition formulas}
\label{sec:additionformula}
All the positive roots of $\mathfrak g$ can be expressed as positive integer linear combinations, with coefficients $n_{r}(\alpha)$ of the simple roots $\alpha_r$, with $r = 1,.., \text{rank}(\mathfrak g)$. This, in turns, tells us that the $u_{\alpha}$ are not all independent:
\begin{equation}
\label{eq:rootsdependency}
    u_{\alpha} = n_{r}(\alpha) u_{\alpha_r}, 
\end{equation}
In view of solving the BAE, it will be more convenient not to restrict ourselves to expanding the roots in terms of the simple ones, but to also allow for sometimes using minus a simple root $u_{\alpha}$ as an independent variable.  

In the remaining part of this section, we will rephrase the relation \eqref{eq:rootsdependency} in terms of the $x_{\alpha},y_{\alpha}$. As we will see, this will again turn out to be equivalent to studying the intersection of lines with the elliptic curve. 

\begin{figure}[t]
  \centering
  \begin{tikzpicture}
    \begin{axis}[
        width=6.5cm, height=6.5cm,
        axis lines=middle,
        xmin=-1.8, xmax=2.4,
        ymin=-6.3, ymax=6.3,
        xtick=\empty, ytick=\empty,
        xlabel={$x$}, ylabel={$y$},
        xlabel style={anchor=west},
        ylabel style={anchor=south},
        clip=false,
      ]
      \addplot[thick, black, domain=-1.89:1.89, samples=200, variable=\t]
        ({-1.324717957 + \t^2},
         {\t*sqrt(4*\t^4 - 15.89661549*\t^2 + 17.05853199)});

      \addplot[thick, red, domain=-1.45:2.25, samples=2]
        {2.38742589*(x + 1) - 2};

      \fill (axis cs:-1,-2)                  circle (1.6pt)
        node[left=2pt]  {$u_{1j}$};
      \fill (axis cs:0.5,1.58113883)         circle (1.6pt)
        node[below right=1pt] {$-u_{1i}$};
      \fill (axis cs:1.92495059,4.98310276)  circle (1.6pt)
        node[right=2pt] {$-u_{ij}$};

      \draw[densely dashed, gray] (axis cs:1.92495059,4.98310276)
        -- (axis cs:1.92495059,-4.98310276);
      \fill[gray] (axis cs:1.92495059,-4.98310276) circle (1.6pt)
        node[right=2pt, black] {$u_{ij}$};
    \end{axis}
  \end{tikzpicture}
  \caption{The elliptic curve $y^2 = 4x^3 - g_2 x - g_3$, with points
    $(x,y) = (\wp(u),\wp'(u))$.  Since $u_{1j} - u_{1i} - u_{ij} = 0$, the points $u_{1j}$, $-u_{1i}$ and $-u_{ij}$ lie on the 
    red line. Reflecting $-u_{ij}$ along the
    $x$ axis gives $u_{ij} = u_{1j} - u_{1i}$.}
  \label{fig:ellipticcurveaddition}
\end{figure}
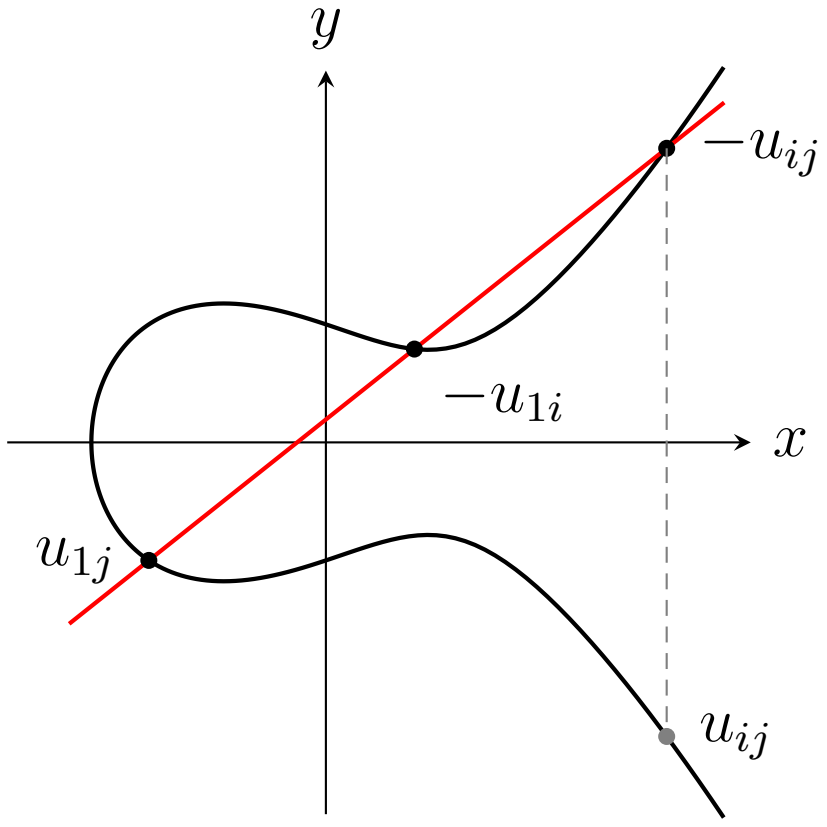

For ease of exposition, let us consider the case $\mathfrak g = \mathfrak{su}(N)$. In this case we take, as independent variables,
\begin{equation}
    u_{1j}, \qquad j = 2,...,N. 
\end{equation}
It then follows that, for each other $u_{ij}$, we have
\begin{equation}
\label{eq:additionu}
    u_{ij} = u_{1j}  - u_{1i}.
\end{equation}
We can then use the addition properties of $\wp(w+z), \wp'(w+z)$ to express $(x_{ij},y_{ij})$ in terms of $(x_{1j},y_{1j})$ and $(x_{1i},y_{1i})$: 
\begin{equation}
\label{eq:xadditionformula}
  x_{ij} = \frac{M^2}{4} - x_{1i} - x_{1j}\,,
\end{equation}
and
\begin{equation}
\label{eq:yadditionformula}
    y_{ij} = M\,(x_{1j} - x_{ij}) -y_{1j}\,,
\end{equation}
with 
\begin{equation}
M = \frac{y_{1j}+y_{1i}}{x_{1j}-x_{1i}}.
\end{equation}
The formula \eqref{eq:yadditionformula} has a geometric origin. Indeed, as we mentioned in the previous sections, if three points sum to zero on $\mathbb E$, then they are the intersection of a line with the elliptic curve. In this case, the line is, as depicted in \cref{fig:ellipticcurveaddition}, the one passing through $(x_{1j},y_{1j})$ and $(x_{1i},-y_{1i})$, compatibly with \eqref{eq:yadditionformula}, and has not to be confused with the line we studied in \cref{sec:N=4rewriting}.\footnote{To obtain \eqref{eq:xadditionformula}, we plug in \eqref{eq:yadditionformula} in the Weierstrass equation. This produces a term $M^2 x^2$, which equals the sum of the roots of the polynomials in $x$, divided by the coefficient of $x^3$:
\begin{equation*}
x_{ij}+x_{1i} + x_{1j} = \frac{M^2}{4}
\end{equation*}.}
We call \eqref{eq:yadditionformula} the \textit{addition line} associated with $u_{ij}$. 
This geometric interpretation also reminds us that the formula has to be modified when $x_{1j} \to x_{1i}$ and $y_{1j} \to -y_{1i}$, namely when 
\begin{equation}
    u_{1j} \to -u_{1i} \quad \Leftrightarrow \quad u_{ij} = 2 u_{1j}
\end{equation}
Indeed, in this case the line becomes ill-defined, as the two points that define it become coincident. Geometrically, this means that such a line intersects the elliptic curve with order two, and then it becomes the line \textit{tangent} at such a point. Then, \eqref{eq:xadditionformula} and \eqref{eq:yadditionformula} have to be modified as 
\begin{align}
\label{eq:duplication}
  x_{ij} = -2\,x_{1j} + \frac{M^2}{4}\,, \qquad 
  y_{ij} = M\,\big(x_{1j} - x_{ij}\big) - y_{1j}\,,
\end{align}
with
\begin{equation}
  M \equiv \frac{\wp''(u_{1j})}{\wp'(u_{1j})} = \frac{6\,x_{1j}^2 - \frac{g_2}{2}}{y_{1j}}.
\end{equation}
We remark that \eqref{eq:xadditionformula}, \eqref{eq:yadditionformula} and \eqref{eq:duplication} are the \textit{only} identities needed to solve the BAE in our approach. In particular, 
we can proceed systematically by first solving the case in which only the addition formulas \eqref{eq:xadditionformula}, \eqref{eq:yadditionformula} apply, and then by solving one by one all the 
other collision cases. 
Finally, the points for which $u_{1j} \to u_{1k}$ are already captured by \eqref{eq:xadditionformula}, \eqref{eq:yadditionformula}, and only require to homogenize, via standard methods, the polynomial equations in each pair $\mathbb P^2 \ni (x_{\alpha},y_{\alpha})$. 

The procedure we just discussed  is algorithmic and mechanical, and  in principle to systematically list \textit{all}
 the solutions of the BAE.

\subsection{Bethe Equations as lines and Euclidean geometry interpretation}
\label{sec:geometricintEuclidean}
As we have just reviewed, in the $\mathcal N = 4$ case standard arguments permit us to write the  BAE using only the variables associated with (plus or minus) the simple roots of $\mathfrak g$ by leveraging \eqref{eq:xadditionformula}, \eqref{eq:yadditionformula}. The variables associated with the other roots are written in terms of these independent variables imposing equations of lines of $\mathbb P^2$ intersecting the elliptic curve, which we called the \textit{addition lines}. In this section, we will prove one of our main results, showing that \textit{the BAE themselves can be interpreted as defining lines passing through the elliptic curve.}

Indeed, the statement follows immediately after we notice that, even if the BAE equations are polynomials of degree $N-1$ (if we consider all the variables on the same footing), they are polynomials of degree one if we focus on a single variable. 

To show how this works, let us start with an example, considering the BAE equation $P_1^{odd} = 0$, as defined in \eqref{eq:BAEn=4polyform}. For $\mathfrak{su}(N)$, $P_1^{odd}$ is a polynomial of degree $N-1$. However, it is a polynomial of \textit{degree one}, if we regard, say, $(\chi_{12},y_{12})$ as the unknown variable, and the other $\chi_{ij},y_{ij}$ as fixed parameters. Indeed, we have
\begin{equation}
    \label{eq:BAEaslines}
    P_1^{odd} = \chi_{12} \mathcal{R}_{1,y} + y_{12} \mathcal{R}_{1,x} = 0,
\end{equation}
with $(\mathcal{R}_{1,x},\mathcal{R}_{1,y})$ a point on the $(\chi,y)$-plane determined by the $(\chi_{ij},y_{ij}) \neq (x_{12},y_{12})$ which appear in the first BAE. All such $\mathcal L_i$ passes, by construction, through the point
\begin{equation}
\label{eq:pbasedef}
    p_{\text{base}} = (0,0) \quad  \in  \mathbb C^2 \ni (\chi,y);
\end{equation}
we note that $p_{\text{base}}$ does not belong to the $\mathbb E$, for each $\tau$.\footnote{We recall that the cusp $y^2 = x^3$ does not correspond to any point to the Teichmuller space.} 

To further refine our result, let us now define 
\begin{equation}
    z_{\alpha} = \chi_{\alpha} + j y_{\alpha},
\end{equation}
with $j$ another imaginary unit (on top of the usual imaginary unit $i$, in terms of which $\chi = \text{Re}(\chi) + i \text{Im}(\chi)$, etc.), such that 
\begin{equation}
    ij = ji, \qquad j^2 = 1.
\end{equation}
Such a definition endows the space of $z$ with the algebraic structure of bicomplex numbers (see \cite{LunaElizarraras:2015} for a review). 
We can further understand the geometric meaning of the BAE by proceeding inductively and noticing that, for $N = 3$, the equation $P_1 = 0$ reads
\begin{equation}
    \chi_{12} y_{13} + y_{12} \chi_{13} = 0, 
\end{equation}
and hence $\mathcal R_1 = z_{13}$, while for $N = 4$ the corresponding equation reads
\begin{equation}
\label{eq:productstructureBAE}
    y_{12} ( \chi_{13}\chi_{14} + y_{13} y_{14}) + \chi_{12}(y_{13}\chi_{14} +y_{14}\chi_{13}) = 0.
\end{equation}
Looking at \eqref{eq:productstructureBAE}, one then notice that
\begin{equation}
    \mathcal{R}_{1} = z_{13} * z_{14}, 
\end{equation}
where $*$ denotes the product among bicomplex numbers.\footnote{In a nutshell, the bicomplex numbers are what we get starting by $\mathbb C^2 \ni (\chi,y)$ endowed with the usual complex product,  and defining a new product that in components looks like: 
\begin{equation}
    (\chi_1,y_) * (\chi_2,y_2) \equiv (\chi_1 \chi_2 + y_1 y_2, \chi_1 y_2 + \chi_2 y_1). 
\end{equation}
We can formally define a new place-holder $j$, so that $[i,j] = 0$ (with $i$ the usual imaginary unit) and $j^2 = 1$. The bicomplex numbers are not a field, and hence they are very different from the quaternionic algebraic structure on $\mathbb C^2$, which is obtained instead by requiring $ij = k$, $ij = -ji$, with $k^2 = -1$.   
} 
Proceeding inductively, one can then show that 
\begin{equation}
\label{eq:inductiononbicomplex}
    \mathcal{R}_{1,N} = \mathcal{R}_{1,N-1} * z_{1,N} = \prod_{j= 3}^N z_{1,j}
\end{equation}
where $\prod$ in \eqref{eq:inductiononbicomplex} has to be thought of as the bicomplex number product. 
We can then associate the Bethe equation $P_1 = 0$ with a line $\mathcal L_1$ passing through the origin of the $(\chi,y)$-plane, and passing through the point $\mathcal R_{1,N}$. Then, the point $p_{12}$ will solve the BAE if and only if is one of the three intersections between the elliptic curve and $\mathcal L_1$. One can proceed in an analogous way with the other equations. To avoid privileging $z_{12}$, we can give the following (more democratic) way to solve the BAE $P_k = 0$ (associated with the $k$-th fundamental weight) in terms of a given $z_{\alpha}$ appearing in it: 
\begin{enumerate}
    \item define an auxiliary variable $(\chi,y)$. This will be the \textit{same} auxiliary variable for all the BAE equations. 
    \item  draw the elliptic curve corresponding to $y^2 = 4 x^3 - g_2 x - g_3 \rvert_{x = \frac{\chi-q}{m}}$  We note that the change of variables $x = \frac{\chi - q}{m}$ is a biholomorphism in the space of $(y,x)$, and hence does not change the structure of the solutions.  
    \item For each BAE, chose a $z_{k}$ among the $z_{\alpha}$ appearing in the equation, and draw the lines
\begin{equation}
\label{eq:linesingeneralform}
    \chi \mathcal R_{k,y} + y \mathcal R_{k,\chi} = 0, \qquad k = 1,..., N
\end{equation}
on the $(\chi,y)$-plane. These are the lines passing through the origin $\chi = y = 0$ and through the points $\mathcal {\bar R}_{k}$, with $\mathcal {\bar R}_{k}=(\mathcal { R}_{k,\chi},-\mathcal R_{k,y})$

\begin{equation}
\label{eq:Vkdef}
        \mathcal R_{k} =  \prod_{I_k} z_{I_k}^{\epsilon(I_k)},
\end{equation}
where $I_k$ is an index running over all the roots $\alpha$ appearing in the $Q_k$ BAE equation which are different from the chosen $z_k$, and  $z^{\epsilon(I_{\alpha})}_{\alpha}$ is defined as\footnote{Since we are defining \eqref{eq:Vkdef} as a product over the variables appearing in $P_k$, we never encounter the case $\alpha_k = 0$. Once can however equivalently define $\mathcal R_k$ as a product over all the variable different from $z_k$, also those not appearing in $P_k$, and define $z^{\epsilon(I_{\alpha})} = 1$ if $\alpha_{k} = 0$.} 
\begin{equation}
  z^{\epsilon(I_{\alpha})}\equiv  \begin{cases}
       z_{\alpha}, \quad  \alpha_k > 0, \\
     \bar z_{\alpha} \equiv   z_{\alpha}\rvert_{y_{\alpha} \to -y_{\alpha}} \quad \alpha_k < 0.
    \end{cases}
\end{equation}

\item solving the corresponding BAE equations geometrically is equivalent to declaring that $z_{k}$ is one of the three intersection point between the line and the elliptic curve.
\end{enumerate} 
We note that for each equation we have various options, labelled by the choice of $z_{\alpha}$ for a given $P_k$, which are all equivalent. We depicted the $N = 3$ case in \cref{fig:ellipticcurve2}. 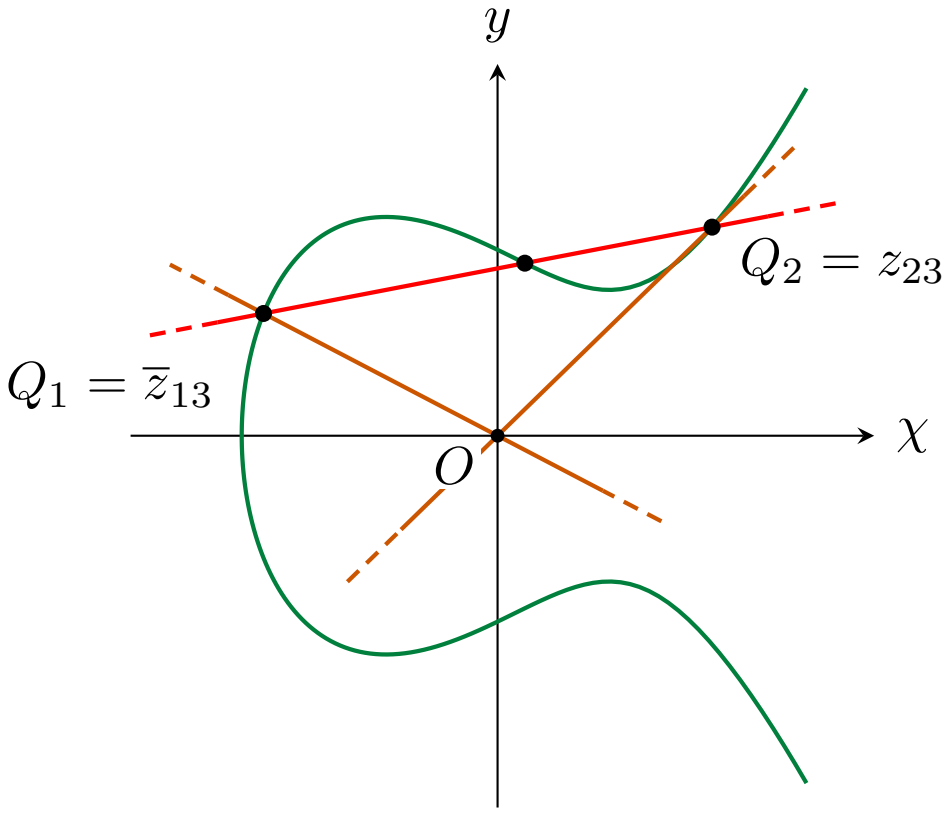
\begin{figure}[t]
  \centering
  \definecolor{burntorange}{RGB}{204,85,0}
  \definecolor{curvegreen}{RGB}{0,128,60}
  \begin{tikzpicture}[
      lab/.style={font=\footnotesize, fill=white, inner sep=1pt},
    ]
    \begin{axis}[
        width=6.5cm, height=6.5cm,
        axis lines=middle,
        xmin=-1.9, xmax=1.95,
        ymin=-4.0, ymax=4.0,
        xtick=\empty, ytick=\empty,
        xlabel={$\chi$}, ylabel={$y$},
        xlabel style={anchor=west, font=\footnotesize},
        ylabel style={anchor=south, font=\footnotesize},
        clip=false,
      ]
      \addplot[thick, curvegreen, domain=-1.71:1.71, samples=200, variable=\t]
        ({-1.324717957 + \t^2},
         {\t*sqrt(4*\t^4 - 15.89661549*\t^2 + 17.05853199)});

      \addplot[thick, burntorange, domain=-0.45:1.15, samples=2, variable=\s]
        ({-1.21174613*\s}, {1.31530155*\s});
      \addplot[thick, burntorange, densely dashed, domain=1.15:1.40, samples=2, variable=\s]
        ({-1.21174613*\s}, {1.31530155*\s});
      \addplot[thick, burntorange, densely dashed, domain=-0.70:-0.45, samples=2, variable=\s]
        ({-1.21174613*\s}, {1.31530155*\s});

      \addplot[thick, burntorange, domain=-0.45:1.15, samples=2, variable=\s]
        ({1.11055705*\s}, {2.24422282*\s});
      \addplot[thick, burntorange, densely dashed, domain=1.15:1.40, samples=2, variable=\s]
        ({1.11055705*\s}, {2.24422282*\s});
      \addplot[thick, burntorange, densely dashed, domain=-0.70:-0.45, samples=2, variable=\s]
        ({1.11055705*\s}, {2.24422282*\s});

      \addplot[thick, red, domain=-1.45:1.40, samples=2] {0.4*x + 1.8};
      \addplot[thick, red, densely dashed, domain=1.40:1.75, samples=2] {0.4*x + 1.8};
      \addplot[thick, red, densely dashed, domain=-1.80:-1.45, samples=2] {0.4*x + 1.8};

      \fill (axis cs:0,0) circle (1.3pt)
        node[lab, anchor=north east, xshift=-3pt, yshift=-1pt] {$O$};

      \fill (axis cs:-1.21174613,1.31530155) circle (1.6pt)
        node[lab, anchor=north east, xshift=-8pt, yshift=-8pt] {$Q_1 = \overline{z}_{13}$};
      \fill (axis cs:1.11055705,2.24422282)  circle (1.6pt)
        node[lab, anchor=north west, xshift=4pt, yshift=-1pt] {$Q_2 = z_{23}$};
      \fill (axis cs:0.14118907,1.85647563)  circle (1.6pt)
        node[lab, anchor=south west, xshift=1pt, yshift=3pt] {};
    \end{axis}
  \end{tikzpicture}
  \caption{The elliptic curve $y^2 = 4x^3 - g_2 x - g_3$ (green). The red line meets the curve at $Q_1 = z_{13}$,
    $Q_2 = z_{23}$ and $Q_3 = -(Q_1+Q_2)$ and represent the alignment equation $u_{13} - u_{12} = u_{23}$ as in \cref{fig:ellipticcurveaddition}.  The orange lines join the origin $O$ to
    $Q_1$ and $Q_2$ and represent the two independent BAE of $\mathfrak{su}(3)$.}
  \label{fig:ellipticcurve2}
\end{figure}

We conclude this section with two remarks. First, written in terms of $( \chi,y)$ the BAE equations do not depend on the chemical potentials $\Delta_i$ of the R-symmetry, with this dependence being fully contained in the Weierstrass equation. In particular, we can "remove" the elliptic curve from the game, and first solve a purely Euclidean geometry problem, not involving the elliptic curve, taking into account just the (red) addition lines (associated with  \eqref{eq:yadditionformula}), and the orange lines (associated with the BAE, see again \cref{fig:ellipticcurve2} for the $N = 3$ example).  This approach breaks the resolution of the BAE into two steps: \begin{enumerate}
    \item First, solve an \textit{ "Euclidean" geometry problem}, where we think to the BAE and the addition equations as  (complex) lines in $\mathbb P^2$. \footnote{This is standard to have a "graphical presentation" of curves and lines, or equivalently Riemann surfaces, in complex algebraic geometry. Of course,  by reducing to real slices (e.g., taking $\text{Re}(y_{\alpha}) = \text{Re}(x_{\alpha})= 0$ the analogy with standard Euclidean geometry is exact.} This first step does not depend, for finite $m, q$, on the specific value of the $\Delta_a$, and hence "decouples" the fugacities independent part of the problem. 
    \item Then, intersect the solution of such Euclidean geometry problem with the elliptic curve.
\end{enumerate}

Secondly, we notice that \eqref{eq:Vkdef} shows a nice "duality" at play. Indeed, the "addition" equations \eqref{eq:yadditionformula}, which are represented by the addition lines, assume a particularly simple form once we write them in terms of the original variables $u_{\alpha}$ (see \eqref{eq:additionu}). This is not surprising, and directly follows from standard theory of elliptic functions and its interplay with the root system of $\mathfrak g$. Indeed, on an elliptic curve there is a nice group law which allows to simply sum points together; in the $u$ language it is precisely the standard sum of these variables among themselves. When passing to $\mathbb C^2$ This group law is reflected in the addition formulas for the Weierstrass $\wp$ and $\wp'$ functions.

Interestingly, there exists another set of variables in terms of which the BAEs, rather than the addition law on the elliptic curve, take a particularly simple form. We introduce the ``angular'' variables
\begin{equation}
    \theta(\chi,y) \equiv \operatorname{artanh}\left(\frac{y}{\chi}\right).
\end{equation}
In terms of these variables, the $k$-th BAE becomes linear and can be written as
\begin{equation}
    \alpha_{k,k}\theta_k =-
    \sum_{I_k}\alpha_{I_k,k}\theta_{I_k}
    \qquad \mod i\pi,
\end{equation}
where $\theta_\alpha\equiv\theta(\chi_\alpha,y_\alpha)$ is the angular variable associated with the root $\alpha$, and $\alpha_{I,k}\equiv\alpha_I(v_k)$ denotes the $k$-th component of the root $\alpha_I$.
In a more invariant way, without binding ourselves to the choice of the variable $z_k$, we have that each $\mathcal N = 4$ BAE is equivalent to

\begin{equation}
\label{eq:BAEfinalangular}
    \sum_{\alpha \in \Phi^{+}} \alpha_{k} \theta_{\alpha} = 0 \qquad \mathrm{mod}  \;i \pi,
\end{equation}
with $\theta_\alpha = \mathrm{arctanh}\left(\frac{y_{\alpha}}{\chi_{\alpha}}\right)$, and $\alpha_k$ the $k$-th Dynkin label of the root $\alpha$. 
\subsection{Symmetry of the BAE and counting of irreducible components}
\label{sec:symBAE}
In this Section we will comment on the interplay between the symmetries of the BAE and the geometry of the Bethe vacua $\mathcal M_{BAE}$. We will first discuss the symmetries, and then we will exploit the description of $\mathcal M_{BAE}$ in terms of a cover map to discuss relations between the monodromy group of such cover and the aforementioned symmetries. This, in turns, will allow us to organise the irreducible components of $\mathcal M_{BAE}$ in terms of the symmetries. 
\paragraph{Symmetries of BAE and CM equations}
The BAE approach rephrases the matrix model integral \eqref{eq:indexPIgeneral} in terms of a sum over loci in the space of the complexified holonomies $u_{\alpha}$ defined by BAE. The integrand of the matrix model, as well as the BAE equations transforms under\footnote{This can be easily generalised to other 4d $\mathcal N = 1$ gauge theory, with $\mathcal S$ being the symmetries spontaneously broken on the Cartan algebra of the gauge algebra.} the symmetries of the theory, either global or gauge, which are spontaneously broken on the Cartan torus of the gauge group. Such a group, in all the cases that we analyse, always contains
\begin{equation}
    \mathcal S_{min} \equiv \text{Weyl}(\mathfrak g) \rtimes \text{Out}(\mathfrak g). 
\end{equation}
This statement in particular applies also when $\mathfrak g$ is semisimple but not simple, being the product of many simple factors. In this latter case, we denote by $\text{Out}$ the product of the outer automorphisms of each simple factor. 

We note that, in general, the symmetry group $\mathcal S$ spontaneously broken on the Cartan torus is bigger, and $\mathcal S_{min}$ will only be a proper subgroup. As an example, for the $\mathbb C^2/\mathbb Z_2$ and conifold quiver that we will discuss in the next sections, $S_{min}$ will get enhanced by the symmetries of the quiver diagram of the theory.
Then, in both cases, $S$ is at least $S_{min}$. 

Furthermore, there is also a $\text{SL}(2,\mathbb Z)$ action\cite{Hong:2018viz}, acting on the various chemical potentials and we can induce automorphisms of the Bethe vacua $\mathcal M_{\text{BAE}}$ by moving continuously along a loop in the parameter space. Summing up, we can organise as follows the symmetries of $\mathcal M_{\text{BAE}}$: 
\begin{equation}
    \text{Sym}(\mathcal M_{\text{BAE}}) \supseteq \text{Weyl}(\mathfrak g) \rtimes \text{Out}(\mathfrak g) \times S_{dual}, 
\end{equation}
with $S_{dual}$ always containing the symmetries associated with $\text{SL}(2,\mathbb Z)$. Such symmetries are also realised in the Calogero--Moser integrable system.\footnote{For the BAE, $\text{SL}(2,\mathbb Z)$ is the duality relating different chemical potentials of the global symmetries. It is important to mention \cite{Fazzi:2026wkb} that, in the Calogero--Moser case, the $\text{SL}(2,\mathbb Z)$ comes from the UV Montonen-Olive dualities of the $\mathcal N = 4$ theory, and hence acts on the complexified gauge coupling of the theory. This is not the case for the index, and hence for the BAE, which are by construction independent from such a coupling.} 

Let us discuss the case, as it will always be for the systems considered in this work, in which the $d$-dimensional component $\mathcal M_{d}$ of either $\mathcal M_{BAE}$ or of $\mathcal M_{CM}$ can be described by expressing the  $u_{\alpha}$ in terms of $d$ variables $u_{s}$, with $s = 1,..., d$. This endows $\mathcal M_{d}$ with the structure of a degree $f$ cover of $\mathbb E^{d} \ni u_{s}$:\footnote{In some cases, we will also fiber the Bethe vacua over other curves, e.g. over $\mathbb P^1$.} 
\begin{equation}
\label{eq:coveringgeneral}
  \begin{tikzcd}[row sep=0em, column sep=2.5em, cells={nodes={anchor=center}}]
    \pi \colon &[-2em] \mathcal{M}_{d} \arrow[r] & \mathbb{E}^{d} \\
               &[-2em] u_{\alpha} \arrow[r, mapsto]           & u_{s}
  \end{tikzcd},
\end{equation}
with $\mathcal{M}_{d}$ denoting a $d$-dimensional, possibly reducible, component in the solution space $\mathcal M_{BAE}$ of the BAE. 
Let us now consider the $\mathcal N = 4$ theories. 
In the case of $\mathfrak{g} = \mathfrak{su}(N)$, $\mathcal S_{min}$ takes the form 
\begin{equation}
    \mathcal S_{min} = S_N \rtimes \mathbb Z_2.
\end{equation}

The choice \eqref{eq:coveringgeneral} "spontaneously" breaks the full symmetry group to
\begin{equation}
    \mathcal S' \equiv \text{Stab}_{\mathcal S}\left(\left\{u_{s}\right\}_{s=1}^d\right).
\end{equation}
More in general, defining $\mathcal S$ as the automorphism group   $\text{Aut}(\mathcal M)$ of $\mathcal M$, then $\mathcal S'$ coinced with the group of deck transformations of the cover. 

Then, we have that \textit{the points over $\left\{u_{s}\right\}_{s=1}^d$, which define the degree $f$ of the cover have to organise in orbits of $\mathcal S'$}.\footnote{We note that there might be specific choices of $\left\{u_{s}\right\}_{s=1}^d$ with enhanced stabilizers. Even if it would be tempting to associate them with special points (e.g. branching points) of the covering map \eqref{eq:coveringgeneral}, we devote the analysis of such points to future work.} 
We check this statement in all the cases displaying a one-dimensional branch of solutions analysed in this work. Let us now comment on how such symmetries connect to the counting of irreducible components of $\mathcal M_{BAE}, \mathcal M_{CM}$. 
\paragraph{Monodromy and counting of irreducible components}
Consider a degree $f$ cover of $\pi: \mathcal M \to \mathcal B$, with $\mathcal B$ irreducible and denote by $\mathcal B_{br} \subset \mathcal B$ its branching locus. 

Let us review the standard definition of the monodromy group of the cover. Fix a base point $b_0 \in \mathcal B \setminus \mathcal B_{br}$,  and then follow the monodromies of the $f$ solutions along $\pi_{1}(\mathcal B \setminus \mathcal B_{br})$ using $b_0$ as a basepoint. Such closed loops map the fiber of $b_0$ to itself, and organise it into orbits of the monodromy group, defined as the image of the following morphism of groups: 
\begin{equation}
   M: \pi_1(\mathcal B \setminus \mathcal B_{br}) \quad \to \quad  S_{f},
\end{equation}
with $S_f$ the permutation group. We denote by $\text{Mon}(\pi)$ the monodromy group of the cover $\pi: \mathcal M \to \mathcal B$. 

By standard arguments\footnote{See e.g. \cite{miranda1995algebraic} for a nice introduction in the one-dimensional case, and \cite{Harris:1979galois} for the higher-dimensional case.}, if $\mathcal B$ is irreducible,\footnote{This will always be the case for the spaces considered in this work. Indeed, $\mathcal M$ will often be reducible, but $\mathcal B$ will typically be the product of elliptic or genus-zero curves, and hence it will always be irreducible.} \textit{the monodromy orbits on the fiber $\pi^{-1}(b_0)$ of any chosen base-point $b_0$ are in one-to-one correspondence with the irreducible components of $\mathcal M$:}
\begin{equation}
\label{eq:orbits=irred}
    n_{orbits} = n_{irred}.
\end{equation}
Hence, monodromies permit us to count the irreducible components of $\mathcal M_{BAE}, \mathcal M_{CM}$, and when the monodromy orbits split due to a reduction of the monodromy group, some irreducible components split into multiple irreducible components. Let us now comment on the relations that we observe between the monodromy group and the symmetries of the BAE.
\paragraph{Monodromies and symmetries}
Let us conclude by anticipating the relations that we observe in this work in the various studied cases: 
\begin{itemize}
    \item For the $\mathcal N = 4$ $\mathrm{SU}(3)$ case, $\mathcal M_{BAE}$ displays a one-dimensional irreducible \cite{Benini:2021ano} component. We will see that the monodromy group has indeed a single orbit, which coincides with the orbit of $\mathcal S_{min}' = \mathbb Z_2$.
    \item  For the $\mathcal N = 4$ $\mathrm{SU}(4)$ case, we will check that $\mathcal M_{BAE}$ display three irreducible components which matches the three irreducible branches computed \cite{Bourget:2015upj} for the corresponding $\mathcal M_{CM}$. Let us start by $\mathcal M_{CM}$. The 4d vacua of the $\mathcal N = 1^*$ theory are invariants under $\mathcal S_{min}$. Indeed, the vacua are gauge invariant, and hence Weyl invariant. Furthermore, it is easy to show that they are invariant under $\text{Out}(\mathfrak g)$.\footnote{For the gauge algebra $\mathfrak{su}(N)$, the 4d $\mathcal N = 1^*$ vacua are parametrized by conjugacy classes of standard triples of $\mathfrak{su}(N)$. These  are counted by the partitions of $N$ indicating the sizes of the Jordan blocks of the three 4d adjoint scalars. Since $\text{Out}(\mathfrak{g})$ can be realised as $\phi \to - \phi^{T}$, it does not change the Jordan block size, and hence the conjugacy class of the partition. Furthermore, also the value the gaugino condensate is invariant under $\lambda \to - \lambda^{T}$. It then follows that the same holds true for the 4d vacua of $\mathcal N = 1^*$.} This implies that the monodromy group of $\mathcal M_{CM,d=1}$ might contain $\mathcal S'$.   We will compute that the monodromy group contains $\mathcal S'$ for the associated BAE, and no other symmetries of the BAE enhance the monodromy group recombining the three components of $\mathcal M_{CM}$. We note that this is indeed surprising, as  $\text{SL}(2,\mathbb Z)$, which acts by exchanging the three branches of the CM vacua, might in principle enhance the monodromy group. 
    \item $\mathbb C^2/\mathbb Z_2$ quiver with gauge group $\mathrm{SU}(2) \times \mathrm{SU}(2)$. We observe that there is a special locus in the space of parameters on which the monodromy group is realised only by the diagonal combination $\mathbb Z_{2,Weyl}$ of the two $\mathbb Z_2$ factors of the Weyl symmetry. The $\mathbb Z_{2,swap}\cong \mathbb Z_2$ symmetry, which exchanges the Cartan of the two nodes of the quiver, is not part of the monodromy group of either component. It instead acts by permuting the two irreducible components of $\mathcal M_{limit}$. Indeed, we will compute that the one-dimensional locus of $\mathcal M_{limit}$ is a degree four cover of $\mathbb P^1$, and its fiber splits into two orbits of $\mathbb Z_{2,Weyl} = \text{Mon}(\pi_{limit})$. Turning on the BAE deformation of the equations, for generic deformation parameters, we see that $\mathbb Z_{2,swap}$ becomes part of the monodromy group, $\text{Mon}(\pi_{BAE}) = \mathbb Z_{2,Weyl}\times \mathbb Z_{2,swap}$. Then, the four points of the fiber re-organise into a single orbit of $\text{Mon}(\pi_{BAE})$, signalling the recombination of the two components of $\mathcal M_{limit}$ into a single irreducible component. The fact that we see two irreducible components arising on a special locus of parameters suggests that the spin Calogero–Moser point, where the BAE become the equations for the critical points of the spin Calogero–Moser potential, lies on this locus in the space of parameters.  
\end{itemize}
We do not understand the general rationale behind such an interesting interplay, whether it is a low rank sporadic phenomenon, or a general feature of BAE. We postpone this investigation to future work. \footnote{This might be related with the fact that, typically, deck transformations commute with the monodromy action. Hence, 1) if a Deck transformation belongs to the monodromy group, it has to belong to its center, and 2) consequently, only abelian finite subgroups of $\text{SL}(2,\mathbb Z)$ can enhance the monodromy group.} Finally, we observe that for generic parameters it is not the number of irreducible components that is preserved, but only of orbits of Weyl (extended possibily by other symmetry which leave the index invariant), between the BAEs and the CM equations. Namely, for $\mathbb C^2/\mathbb Z_2$ we see that we have 2 Weyl orbits, which characterize the potentially irreducible components, but at a generic point in the parameter space such components recombine into a single curve. At special points they factorize into two distinct components consistently with the results on the SW integrable system. We expect this to be a general feature of such correspondence.

\section{Solutions to the BAEs of \texorpdfstring{$\mathcal {N} = 4$}{} SYM}
\label{sec:N=4examples}
\subsection{\texorpdfstring{$\mathrm{SU}(2)$}{}}
\label{sec:su2}
We begin our analysis of the Bethe equations with the simple case of $\mathfrak{g}=\mathfrak{su}(2)$. We have two gauge holonomies $u_1,u_2$ satisfying the $\mathrm{SU}(2)$ constraint $u_1+u_2 =0$. The only independent BAE  \eqref{eq:BAEtheta} reads 
\begin{equation} Q=\prod_{\Delta}\frac{\theta(-u_{12}+\Delta;\tau)}{\theta(u_{12}+\Delta;\tau)}  = \frac{y_{12}-\chi_{12}}{y_{12}+\chi_{12}} =-1 \iff 2y_{12}=0,
\end{equation}
which corresponds to the equation for the second division polynomial $\psi_2 = 2y$. This equation is immediately solved in terms of the three roots of the Weierstrass equation at $y_{12}=0$, which define the non-trivial 2-torsion points on the torus:
\begin{equation}
    y_{12} = 0, \qquad 4x_{12}^3-g_2 x_{12}-g_3 = 0.
\end{equation}
In terms of the holonomy $u_{12}$, we get the familiar HL solutions of $\mathrm{SU}(2)$, associated to the zeros of $y_{12}=\wp'(u_{12})$, which occur at the half-periods:
\begin{equation}
     u_{12} \in\left\{\frac{1}{2},\frac{\tau}{2},\frac{1+\tau}{2}\right\}.
\end{equation}
The geometry of the solutions in this case is trivial: it is simply described by the line $y=0$ in $\mathbb{C}^2$ intersecting the  elliptic curve $y^2 = 4x^3 - g_2 x-g_3$.

\subsection{\texorpdfstring{$\mathrm{SU}(3)$}{}}\label{sec:su3}
In this section we study the geometry of the continuous solution found in \cite{Benini:2021ano} for $\mathfrak{su}(3)$. Despite being already known, analysing this solution with our approach will permit us to introduce and highlight many significant and general properties of the $\mathcal N = 4$ Bethe vacua. We will quantitatively characterise the solution, computing its genus and reproducing the smoothness result of \cite{Benini:2021ano}. We will solve the problem in two ways. First, we will compute the results algebraically, using the \textit{addition line} to make the two BAEs degenerate into a single one. We will then interpret such a degeneration by exploiting the analysis of \Cref{sec:geometricintEuclidean}, and use the geometric interpretation to straightforwardly compute the genus of the component. We will provide an independent algebro-geometric computation confirming this result for the genus in Appendix \ref{subapp:A}. 

For $\mathfrak{g} = \mathfrak{su}(3)$, we have three complexified holonomies $u_{12}, u_{13},u_{23}$, satisfying 
\begin{equation}
\label{eq:sumsu3}
    u_{23} = u_{13} - u_{12},
\end{equation}
and the Weyl group acts by permuting the $i,j$ labels. 
The BAEs read 
\begin{align}
\label{eq:BAEsu3}
Q_1
&=
\prod_{\Delta}
\frac{
\theta(-u_{12}+\Delta,\tau)\,\theta(-u_{13}+\Delta,\tau)
}{
\theta(u_{12}+\Delta,\tau)\,\theta(u_{13}+\Delta,\tau)
}
=
\frac{y_{12}-m x_{12}-q}{y_{12}+m x_{12}+q} \cdot
\frac{y_{13}-m x_{13}-q}{y_{13}+m x_{13}+q}
=1, \nonumber \\
Q_2
&=
\prod_{\Delta}
\frac{
\theta(u_{12}+\Delta,\tau)\,\theta(-u_{23}+\Delta,\tau)
}{
\theta(-u_{12}+\Delta,\tau)\,\theta(u_{23}+\Delta,\tau)
}
=
\frac{y_{12}+m x_{12}+q}{y_{12}-m x_{12}-q}\cdot 
\frac{y_{23}-m x_{23}-q}{y_{23}+m x_{23}+q}
=1,\nonumber \\
Q_3
&=
\prod_{\Delta}
\frac{
\theta(u_{13}+\Delta,\tau)\,\theta(u_{23}+\Delta,\tau)
}{
\theta(-u_{13}+\Delta,\tau)\,\theta(-u_{23}+\Delta,\tau)
}
=
\frac{y_{13}+m x_{13}+q}{y_{13}-m x_{13}-q}\cdot
\frac{y_{23}+m x_{23}+q}{y_{23}-m x_{23}-q}
=1.
\end{align}
Since the product of the three $Q_i$ is identically equal to 1,  we can take as independent just the first two equations. Clearing the denominators, the BAEs become 
\begin{equation}
\label{eq:polybaesu3}
  P_1 =  y_{12}\chi_{13} + y_{13}   \chi_{12} = 0, \qquad P_2 = -y_{12}\chi_{23} + y_{23} \chi_{12}=0
\end{equation}
which are equivalent to the original BAEs \eqref{eq:BAEsu3} for $y_{ij} \neq \pm \chi_{ij}$.
Equations \eqref{eq:polybaesu3} have to be supplemented by the Weierstrass equations for $x_{ij},y_{ij}$: 

In total, we have four independent variables, that we can take to be $x_{12},y_{12},x_{13},y_{13}$, constrained by the two BAEs \eqref{eq:polybaesu3} and by the Weierstrass equations for $u_{12},u_{13}$. Hence, by naive dimension counting, the expected dimension of the set of solutions is zero, with isolated solutions. As we will now compute, however, the BAEs have a 1-dimensional set of solutions, together with the isolated HL solutions, confirming the result of \cite{Benini:2021ano}. 
\subsubsection{Algebraic resolution}
To solve \eqref{eq:polybaesu3}, it is enough to insert \eqref{eq:yadditionformula} into $P_2$, writing $y_{23}$ as a rational function of $(y_{12},\chi_{12})$, $(y_{13},\chi_{13})$ and $\chi_{23}$.\footnote{We can also use \eqref{eq:xadditionformula} to express $\chi_{23}$ in terms of the other variables, but we will keep it to simplify the expressions and mimic the "geometrical" resolution of the next section.} We get
\begin{equation}
\label{eq:factorizationsu3}
    P_2 = P_1 f,
\end{equation}
with
\begin{equation}
    f = -\frac{x_{12}-x_{23}}{x_{12}-x_{13}}
\end{equation}
and hence to solve both \eqref{eq:polybaesu3} it is enough to impose $P_1 = 0,$ which gives a complex one-dimensional branch of the Bethe vacua.\footnote{One might be tempted to consider also the case $f = 0, P_1 = 0$, but this case is a subcase of $P_1 = 0$.}  As we will see in \Cref{sec:rulerandcompasssu3}, this geometrically corresponds to the fact that the two  Bethe lines become coincident. We note that, since $P_1$ is linear in $\chi_{12}, y_{12}$, we can always use the associated BAE to express $y_{12}$ in terms of the other variables. Substituting the result into the Weierstrass equation for $u_{12}$, we get 
\begin{equation}
    4\left(mx_{12}x_{13}+q(x_{12}+x_{13})\right)^2-4q^2x_{12}x_{13}
+g_2\left(m^2x_{12}x_{13}-q^2\right)
+g_3m\left(m(x_{12}+x_{13})+2q\right) = 0,
\end{equation}
to be imposed with the Weierstrass equation for $u_{13}$. 

To conclude the explicit analysis, we need to consider the limiting case in which the addition formulas \eqref{eq:xadditionformula} and \eqref{eq:yadditionformula} do not hold, and we instead have to use \eqref{eq:duplication}. Such a case exhausts all the possibilities, showing how our approach defines a finite algorithm to list \textit{all} the solutions of the BAEs. The addition formulas \eqref{eq:xadditionformula}, \eqref{eq:yadditionformula} are not valid when $x_{12} = x_{13}$. In this case, we have two options: $y_{12} = \pm y_{13}$ (equivalently, $u_{12} = \pm u_{13}$). 
Let us start with
\begin{equation}
\label{eq:tuning}
    x_{12} = x_{13}, \qquad y_{12} = y_{13},
\end{equation}
so that the $P_1 = 0$ equation becomes 
\begin{equation}
\label{eq:1annoying}
   2 y_{12}(m x_{12} +q) = 0. 
\end{equation}
For the second equation we need to take the limit $u_{23} \to 0$, which forces us to change chart in the BAE. This can be achieved by homogenizing in $x_{23},y_{23}, z_{23}$ inside $\mathbb P^2$,  imposing \eqref{eq:tuning}, and sending $z_{23} \to 0, x_{23}\to 0$ and $y_{23} \to 1$; we get
\begin{equation}
\label{eq:2annoying}
    mx_{12} + q = 0.
\end{equation}
The two equations \eqref{eq:1annoying} and \eqref{eq:2annoying} can only be solved by imposing $\chi_{12} = 0$, namely $m x_{12} + q =0$, which gives two points (at the corresponding $y_{12}$ solutions), which belong to the Zariski closure of the continuous Bethe vacuum. 
Let us now consider the case
\begin{equation}
    x_{12} = x_{13}, \qquad y_{12} = -y_{13}, 
\end{equation}
this automatically solves the $P_1 = 0$ equation, and imposes $u_{12} = -u_{13}$, and hence $u_{23}= -2 u_{12}$. Using \eqref{eq:duplication}, we get 
\begin{equation}
\label{eq:secondequationduplication}
    P_2 = \frac{1}{32 y_{12}^3}\Big[\left(q + m\,x_{12}\right)\left(g_2 - 12\,x_{12}^2\right) + 2\,m\,y_{12}^2\Big]\Big[\left(g_2 - 12\,x_{12}^2\right)^2 - 48\,x_{12}\,y_{12}^2\Big].
\end{equation}

The first factor of \eqref{eq:secondequationduplication} depends on $m, q$, and one can check that its solutions precisely complete (formally, belong to the Zariski closure of) the component \eqref{eq:factorizationsu3}. 
The second factor is instead more interesting, and \textit{does not depend on $m,q$}. This is
\begin{equation}
     \left(\left(g_2 - 12\,x_{12}^2\right)^2 - 48\,x_{12}\,y_{12}^2\right) = -16 \psi_3,
\end{equation}
with $\psi_3 = 3x^4 - \tfrac{3}{2}g_2\,x^2 - 3g_3\,x - \tfrac{1}{16}\,g_2^2$ the 3-torsion polynomial, whose solutions are the $\wp$ of the 3-torsion points on $\mathbb E$. This reproduces the expected HL solutions for $\mathrm{SU}(3)$.

 \subsubsection{Ruler and compass approach}
\label{sec:rulerandcompasssu3}
The same problem can also be solved purely from a geometrical perspective, which, in fact, uncovers the geometrical meaning of the Bethe equations.  Solving the Bethe equations is equivalent to finding a configuration of lines in the plane $\mathbb C^2 \subset \mathbb P^2$ intersecting an elliptic curve $\mathbb E_\tau$. The gauge holonomies $u_{ij}$ define a configuration of $N(N-1)/2$ aligned points living on $\mathbb E_\tau$. The problem we have is  to find a triplet of points $u_{ij} \in \mathbb E$, satisfying \eqref{eq:BAEsu3}. Such points, by the kinematics of the $\mathrm{SU}(3)$ problem, have to satisfy the following alignment condition: 
\begin{equation}
   \eqref{eq:sumsu3} \quad \Rightarrow \quad (p_{12},-p_{13},p_{23}) \in \mathcal A_{123}
\end{equation}
with $\mathcal A_{123}$ the corresponding addition line inside the plane $\mathbb C^2 \ni (\chi,y)$.\footnote{We will then need to compactify this plane to $\mathbb P^2$, adding the points at infinity.}

Let us consider the first equation of \eqref{eq:BAEsu3}, which we reproduce here for the reader's convenience: 
\begin{equation}
\label{eq:q1su3readersconv}
    y_{12}\chi_{13} + \chi_{12} y_{13} = 0,  
\end{equation}
As anticipated in the general discussion of \Cref{sec:geometricintEuclidean}, we can think of \eqref{eq:q1su3readersconv} as describing the line $\mathcal L_{1} \subset \mathbb C^2\ni(\chi,y)$ that passes through three  points, $(p_{12},- p_{13},p_{\text{base}})$. 
Similarly, we can associate the second equation of \eqref{eq:BAEsu3} with a  line $\mathcal L_{2}$ passing through $(p_{\text{base}}, p_{12}, p_{23})$.\footnote{Similarly, the third equation of \eqref{eq:BAEsu3} is associated with the line $\mathcal L_{3}$ passing through $(\bar p_{13},p_{23},p_{\text{base}})$.}  

It is a very well-known fact that \cite{euclid} two points uniquely fix the line passing through them. In particular, either the three lines coincide \begin{equation}
\label{eq:euclidefromthegrave}
   \mathcal L_{\mathfrak{su}(3)} \equiv \mathcal L_{1} = \mathcal L_{2} = \mathcal A_{123}
\end{equation}
or the system admits no solutions for $y \neq \pm \chi$. Then, from this geometrical intuition it is immediately clear why we should expect the general solution to this problem to be a continuous branch. Indeed, fixing a base point on the elliptic curve, a solution to the problem is just obtained by the intersections of a straight line passing through the origin of $\mathbb C^2$ and the chosen point on $\mathbb E$ with $\mathbb E$ itself. We have a free parameter in our solution, namely we have the freedom of letting the chosen base point slide along $\mathbb E$, i.e., changing continuously the slope of $\mathcal L_{\mathfrak{su}(3)}$, and this will still be a valid solution to the geometrical formulation of the $\mathfrak{su}(3)$ Bethe problem. 

$\mathcal L_{\mathfrak{su}(3)}$ passes through three points of $\mathbb E$, which need to be $u_{12}, -u_{13}$ and $u_{23}$. The set of solutions can be described by fixing $u_{12}$, and thinking of $u_{23}(u_{12})$ and $-u_{13}(u_{12})$ as depending on it. This describes the solution as a degree two cover of $\mathbb E \ni u_{12}$. The BAEs can then be rephrased as 
\begin{equation}
\label{eq:rephrsu3}
    \begin{cases}
        y^2 = \left(4 x^3 - g_2 x -g_3\right) \rvert_{x = m^{-1}(\chi  - q)}, \nonumber \\
        \frac{y_{12}}{\chi_{12}}\chi -  y = 0,
    \end{cases}
     \qquad (y_{12},\chi_{12}) = (\wp'(u_{12}),m\wp(u_{12})+q)
\end{equation}
By standard methods, this gives a two-to-one cover of $\mathbb E$, with branching points corresponding to those $u_{12}$ for which the second equation of \eqref{eq:rephrsu3} is tangent to the first equation at a point different from $u_{12}$.

The two sheets of the cover are related by 
\begin{equation}
    \label{eq:branchswitch}(u_{12},-u_{13},u_{23}
    ) \quad \to \quad (u_{12},u_{23},-u_{13})
\end{equation}
which is the action, as pointed out in \Cref{sec:symBAE}, of 
\begin{equation}
    (12) \circ C \in \text{Weyl}_{\mathfrak{su}(3)} \rtimes \text{Out}_{\mathfrak{su}(3)}. 
\end{equation}

To compute the genus, we can apply the Riemann-Hurwitz theorem to this double-cover. The ramification points are 
\begin{equation}
    \label{eq:rampointsshape}(p_{12,\ast},\overline{p}_{13},p_{23}) = (p_{12,\ast},p_{23},p_{23})  , 
\end{equation}
To determine them, we first need to find which values of $a_0 = \frac{y_{12}}{\chi_{12}}$ give coinciding solutions for \eqref{eq:rephrsu3}, and then exclude the solutions where $p_{12}$ coincides with the point of tangency (as these are not ramification points of the covering map). To achieve that, we substitute the second equation of \eqref{eq:rephrsu3} into the first equation, and then compute the discriminant with respect to (say) $\chi$. This is an equation of degree six for $a_0$. For each of its six solutions, we have two points on the elliptic curve, obtained by inserting $y = \langle a_0 \rangle \chi$ in the Weierstrass curve.\footnote{We have two points rather than three as one of the two is the tangent point of multiplicity two. } However, just one of these two points (namely, the one where the curve and the line intersect transversely) corresponds to a ramification point of the form \eqref{eq:rampointsshape}. Hence, by a simple algebraic computation we see that the covering map has six ramification points of ramification index $r_{\ell} = 2$, and hence Riemann-Hurwitz gives
\begin{equation}
    (2g -2) = 2(2g(\mathbb E) -2) + \sum_{\ell=1}^6 (r_\ell-1) = \sum_{\ell=1}^6 (r_{\ell}-1)
\end{equation}
which implies $g = 4$. 
Summing up,
\begin{itemize}
    \item leveraging the analysis of \Cref{sec:geometricintEuclidean}, we geometrically interpret the result of \cite{Benini:2021ano}. Each BAE  corresponds to a line $\mathcal L_1, \mathcal L_2$ of $\mathbb C^2 \subset \mathbb P^2$ and solving the BAEs is equivalent to placing the same point $p_{12}$ on $\mathcal L_1, \mathcal L_2$ and on the addition line $\mathcal A_{123}$. Such triple intersection cannot be the double intersection $(y,\chi) = 0$, as this does not satisfy the Weierstrass equation for generic parameters, and hence the only possible solution requires the three lines to be coincident \eqref{eq:euclidefromthegrave}, and implies the existence of a one-dimensional branch of solutions.
    \item This analysis shows that such a component is \textit{isomorphic}, as a complex algebraic variety, to the solution space of \eqref{eq:rephrsu3}. This greatly simplifies the equations, and allows us to easily compute the genus (which is four).  
    \item The solution is a two-to-one cover of $\mathbb E \ni u_{12}$, and the monodromy group of the cover is generated by the action of $\text{Stab}(u_{12}) \in \text{Weyl}_{\mathfrak{su}(3)} \rtimes \text{Out}_{\mathfrak{su}(3)}$. We note that the ramification points are not Weyl-fixed, while they are, by construction, fixed by $\text{Stab}_{S_{min}}(u_{12})$. We also note that the branching points are not Weyl-fixed. 
    \item Finally, notice that the HL solutions must be studied separately, by asking when all the three points involved in the alignments coincide. Indeed, in this situation our alignment equations, as well as the addition formulas do not hold.
\end{itemize}

In \Cref{subapp:A}, as a sanity check, we will reproduce this result by algebraic geometry computations.

\subsection{\texorpdfstring{$\mathrm{SU}(4)$}{}}
\label{sec:su4}
In this section we study in detail the BAEs for $\mathfrak{su}(4)$. We will begin with a direct algebraic resolution, which will be useful to show the existence of a one-dimensional component  of solutions.  Then, in \Cref{subapp:B}, we focus on the $\mathfrak{su}(4)$ case under the specialization $m = 1, \, q  = 0$, using elimination theory to lower the dimension of the problem and reduce it to a divisor in $\mathbb{P}^1 \times \mathbb{P}^1$. An explicit recipe and a list of the algebraic tools needed to solve the system are given in \Cref{subapp:C}. Finally, in \cref{sec:su4generalcase} we allow the parameters $m$ and $q$ to vary and interpret the Calogero--Moser limit geometrically in terms of deformations of the hyperbolic product on $\mathbb{C}^2 \times \mathbb{C}^2$. The main advantage of our geometric rephrasing lies in its flexibility and scope: in principle, it extends  to $\mathfrak{su}(k)$ for $k \ge 5$ thanks to its compatibility with elimination theory, provides access to geometric invariants of the solution space through explicit defining equations, and yields a priori information on possible degenerate limits. 

The BAEs depend on the six combinations $u_{ij}$ of the holonomies $u_1,u_2,u_3,u_4$ subject to $\sum_{i=1}^4 u_i = 0$. We choose as three independent variables $u_{12}, u_{13}, u_{14}$. All the other variables are obtained as usual by the relations
\begin{equation}
     u_{ij} - u_{ik} + u_{jk} = 0, \qquad 1\leq i<j<k\leq N,
\end{equation}
which define a zero-sum condition under the group law of the corresponding triplets of points $\{\,P_{ij},\,\bar P_{ik},\,P_{jk}\}$ on the elliptic curve. Consequently, they determine corresponding alignment conditions on the elliptic curve \eqref{eq:xadditionformula}, \eqref{eq:yadditionformula} defining the addition lines for the triplets on $\mathbb {C}^2$
\begin{equation}
    \label{eq:aligncondsu4}
\{P_{ij},\,\bar P_{ik},\,P_{jk}\} \implies (x_{jk} - x_{ik}) y_{ij} + (x_{jk} - x_{ij}) y_{ik} + (x_{ik} - x_{ij}) y_{jk} = 0.
\end{equation}

The BAEs follow from \eqref{eq:reducedBAn=4final}, with the usual definitions for $\chi_{ij},y_{ij}$. By a slight abuse of notation, we denote the corresponding polynomial expressions by $Q_i$:
\begin{align}
\label{eq:baesu4}
    Q_1 &= \chi_{12}(y_{14}\chi_{13}+y_{13}\chi_{14})
    +y_{12}(y_{13}y_{14}+\chi_{13}\chi_{14})=0,\\
    Q_2 &= \chi_{12}(y_{24}\chi_{23}+y_{23}\chi_{24})
    -y_{12}(y_{23}y_{24}+\chi_{23}\chi_{24})=0,\\
    Q_3 &= y_{34}(y_{13}y_{23}+\chi_{13}\chi_{23})
    -\chi_{34}(y_{23}\chi_{13}+y_{13}\chi_{23})=0.
\end{align}
These equations must be supplemented with the Weierstrass equations enforcing that all the six points lie on the elliptic curve $y^2 =4x^3-g_2 x-g_3$. One can also directly use the addition equations \eqref{eq:xadditionformula} and \eqref{eq:yadditionformula}, which automatically solve \eqref{eq:aligncondsu4} and the Weierstrass equations of the variables that we are expressing in terms of the independent holonomies $u_{12},u_{13},u_{14}$.

We aim to solve this problem in steps. First we solve the Bethe problem on the plane $\mathbb C^2$ without imposing \eqref{eq:wei}, which will describe a configuration of lines with (possibly) free parameters in the presence of continuous solutions. Then we impose the Weierstrass equations to intersect the general solution of the problem with the elliptic curve. Furthermore, the "kinematics" of the problem, i.e. the alignment conditions \eqref{eq:aligncondsu4} which arise uniquely from the choice of gauge algebra, is isolated from the "dynamics", associated with the BAEs \eqref{eq:baesu4}. 

Because of our choice of independent variables, we have a natural ordering for solving the $\eqref{eq:aligncondsu4}$. We begin by solving the first three alignment equations linearly with $i=1$ in terms of $y_{jk}$, with $1<j<k\leq 4$. All BAEs are now functions of the $x_{ij}$ and only of the $y_{1j}$ among the $y$-variables.

Notice that with this choice of independent variables, the first equation is left unaltered. Schematically, from \eqref{eq:baesu4} we obtain
\begin{align}
    &Q_1 = \mathcal{P}_1(\chi_{1j},y_{1j}) + \mathcal{S}_1(\chi_{1j},y_{1j})  =0, \nonumber \\
    &Q_2 = \mathcal{P}_2(\chi_{2j},y_{1j}) + \mathcal{S}_2(\chi_{2j},y_{1j})  =0, \nonumber \\
    &Q_3=\mathcal{P}_3(\chi_{3j},y_{1j}) + \mathcal{S}_3(\chi_{3j},y_{1j})  =0
\end{align}
where the $\mathcal{P}_i$ are cubic polynomials in the $y$-variables, while the $\mathcal{S}_i$ are linear polynomials in the $y$-variables. In particular, all the $\mathcal{P}_i$ contain a term of the form 
\begin{equation}
    y_{12}y_{13}y_{14}.
\end{equation}

Then, we employ the first BAE in \eqref{eq:baesu4} to eliminate the non-linear term $y_{12}y_{13}y_{14}$. The last two equations, together with the dependent equation $Q_4=0$ included for completeness, factorise into the form
\begin{align}
&\frac{(q+mx_{12})^2-y_{12}^2}
{(x_{12}-x_{13})(x_{12}-x_{14})}
\Big[
    (x_{14}-x_{24})
    \left(x_{13}y_{12}+x_{12}y_{13}-x_{23}(y_{12}+y_{13})\right)
\nonumber\\
&\hspace{5cm}
    +(x_{13}-x_{23})(x_{12}-x_{24})y_{14}
\Big],
\\[6pt]
&-\frac{(q+mx_{13})^2-y_{13}^2}
{(x_{12}-x_{13})(x_{13}-x_{14})}
\Big[
    (x_{14}-x_{34})
    \left(x_{13}y_{12}+x_{12}y_{13}-x_{23}(y_{12}+y_{13})\right)
\nonumber\\
&\hspace{5cm}
    +(x_{12}-x_{23})(x_{13}-x_{34})y_{14}
\Big],
\\[6pt]
&-\frac{(q+mx_{14})^2-y_{14}^2}
{(x_{12}-x_{14})(x_{14}-x_{13})}
\Big[
    -x_{14}\left(x_{34}y_{12}+(x_{24}-x_{12})y_{13}\right)
\nonumber\\
&\hspace{3cm}
    +x_{13}\left(x_{14}y_{12}+x_{12}y_{14}-x_{24}(y_{12}+y_{14})\right)
\nonumber\\
&\hspace{3cm}
    +x_{34}\left(-x_{12}(y_{13}+y_{14})
    +x_{24}(y_{12}+y_{13}+y_{14})\right)
\Big].
\end{align}
where $(y_{1i}^2-(q+m x_{1i})^2)$ is a spurious factor on which the denominator of the original rational equations is singular and must then be discarded.

We can now employ alignment equations \eqref{eq:aligncondsu4} with $i = 2$, $2<j<k\leq 4$, to express
\begin{align}
\label{eq:su4aftersecal}
    x_{34}=x_{34}(x_{12},...,x_{24},y_{12},y_{13})
\end{align} 
in terms of the previous variables.

After substituting \eqref{eq:su4aftersecal} into the remaining two BAEs we obtain a large simplification of the resulting expressions, and the last two equations factorise into two components
\begin{equation}
    Q_2 = \mathcal{C}, \qquad Q_3 = f_3 \mathcal{C},
\end{equation}
with $f_3$ 
\begin{equation}
\begin{aligned}
   f_3= &x_{14}x_{23}(y_{12}+y_{13})
    +x_{12}^2(y_{13}+y_{14})\\
    &+x_{13}\left(-2x_{14}y_{12}
    +x_{23}(y_{12}+y_{14})\right)\\
    &+x_{12}\left(x_{14}(y_{12}-y_{13})
    +x_{13}(y_{12}-y_{14})
    -x_{23}(2y_{12}+y_{13}+y_{14})\right).
\end{aligned}
\end{equation}
a polynomial covariant under the exchange $(34)$, $f_3\leftrightarrow f_4$, reflecting the covariance of the BAEs under the action of the Weyl group. In contrast, $\mathcal{C}$ is a common factor of the two equations, which we report here for completeness,
\begin{equation}
    \mathcal{C}=(x_{14}-x_{24})
    \left(x_{13}y_{12}+x_{12}y_{13}-x_{23}(y_{12}+y_{13})\right)
     +(x_{13}-x_{23})(x_{12}-x_{24})y_{14}.
\end{equation}

thus it is a symmetric polynomial under the exchange $(34)$. 

Then, these equations admit generically a one-dimensional branch of solutions in the holonomies $u_{12},u_{13},u_{14}$ defined by the equations
\begin{align}
    &Q_1 = 0 \nonumber \\
    &\mathcal{C}=0.
\end{align}
together with the Weierstrass equations for each variable and the addition formulas for $(x_{23},y_{23}),\, (x_{24},y_{24})$.

Despite being powerful in showing the degeneracy of the equations and the appearance of a one-dimensional family of solutions, it is now difficult to analyse this solution in detail from this perspective. In the next sections we will present a different strategy, based on the underlying geometry of the Bethe equations, together with algebro-geometric tools, to solve explicitly such equations and characterise the geometrical topological data of the solution. We will begin with the case $m=1,\, q=0$ for simplicity.

We remark that in principle we should also study all the possible situations in which \eqref{eq:xadditionformula}, \eqref{eq:yadditionformula} do not hold, and we have instead to use \eqref{eq:duplication}. These are the cases associated with all the possible collisions of points. Due to Weyl symmetry they are all equivalent and so we need just to distinguish between the number of points colliding. Generically, from a preliminary analysis these situations will just give points which lie on the closure of the curve, so they are part of the curve itself. Additionally, there are the HL solutions for $\mathrm{SU}(4)$ as we can easily check. We did not find any other solution, but we leave a complete analysis of these subcases to future work.

\subsubsection{\texorpdfstring{The case $m=1,q=0$}{}}\label{subapp:B}
 
In this section, we give an explicit algebraic description of the locus of solutions to the BAEs for $m = 1$ and $q = 0$. We employ again a "ruler and compass" approach to solve the equations geometrically. The procedure is fully described in Appendix \ref{subapp:C}.

Let us make a generic choice of $g_2, g_3 \in \mathbb{C}$. The solution space of the BAEs is the subset
\[
\mathcal M_{BAE} \subset \mathbb E^{\times 6} \subset (\mathbb{P}^2)^{\times 6}
\]
consisting of six-tuples $(p_{12}, p_{13}, p_{14}, p_{23}, p_{24}, p_{34}) \in \mathbb E^{\times 6}$ for which the following triples of points are collinear:
\begin{equation}\label{eq:conditions}
 \begin{array}{cc}
         \begin{array}{@{} l @{\;} l @{\quad} l @{\;} l @{}}
(\boldsymbol{A}_{123}) & \text{\(p_{12}\), \(p_{31}\), and \(p_{23}\),} &
(\boldsymbol{A}_{124}) & \text{\(p_{12}\), \(p_{41}\), and \(p_{24}\),} \\[6pt]
(\boldsymbol{A}_{134}) & \text{\(p_{13}\), \(p_{41}\), and \(p_{34}\),} &
(\boldsymbol{A}_{234}) & \text{\(p_{23}\), \(p_{42}\), and \(p_{34}\);}
\end{array}         \\[10mm]
\begin{array}{@{} l @{\;} l @{\quad} l @{\;} l @{}}
(\boldsymbol{B}_{1}) & \text{\(p_{13}\ast p_{14}\), \(O\), and \(p_{21}\),} &
(\boldsymbol{B}_{2}) & \text{\(p_{23}\ast p_{24}\), \(O\), and \(p_{12}\),} \\[6pt]
(\boldsymbol{B}_{3}) & \text{\(p_{32}\ast p_{34}\), \(O\), and \(p_{13}\),} &
(\boldsymbol{B}_{4}) & \text{\(p_{24}\ast p_{34}\), \(O\), and \(p_{41}\),}
\end{array}
 \end{array}
\end{equation}
where we set $p_{ij} = (x_{ij}, y_{ij})$ and $p_{ji} = (x_{ji}, y_{ji}) = (x_{ij}, -y_{ij})$ for $i < j$, $O=[0:0:1]$ denotes the origin of the last coordinate chart, and $\ast$ denotes the hyperbolic product discussed in \cref{sec:geometricintEuclidean}
\[
p_{ij}\ast p_{hk} = (x_{ij}x_{hk} + y_{ij}y_{hk},\, x_{ij}y_{hk} + y_{ij}x_{hk}).
\]
Although these collinearity conditions give the BAE system a clear geometric meaning, solving them directly by brute-force computation is infeasible, which motivates a more refined elimination strategy. 
 
 Our strategy to solve the BAE system is to apply elimination theory to lower the dimension of the problem. By following steps \textbf{1-3} we obtain from the original Bethe problem a single symmetric polynomial in $(x_{12},x_{13})$ of bidegree $(12,12)$, shown explicitly in \eqref{eq:polsu4} for the case $g_2=3,\,g_3=2$. The general expression for generic values of $g_2,g_3$ is quite complicated but nonetheless can be worked out following \cref{sec:geometricintEuclidean} in a few minutes with \texttt{Mathematica}. Such expression describes a reducible curve $C \subset \mathbb{P}^1 \times \mathbb{P}^1$, characterised by three distinct irreducible components.
 We can explicitly exhibit the three factors of this polynomial. 
 Let us define the $\mathbb Z_2$ invariants $s=x_{12}+x_{13}$ and $t=x_{12} x_{13}$. 
For the specialization $(m,q)=(1,0)$ and generic $g_2,g_3$, set
\[
 \Delta=g_2^3-27g_3^2,\qquad D=16\Delta-9g_2^2+27g_3.
\]
Let $z_1,z_2,z_3$ be the roots of the cubic
\[
 M(z)=4Dz^3+(16g_2\Delta-g_2^3-108g_3^2)z^2
       +4g_3\Delta z-4g_3^2\Delta.
\]
For brevity, write $A_{jk}^{(i)}=A_{jk}(z_i)$ and $L_i=D\,M'(z_i)$.
The three quartic factors are
\begin{align}
\label{eq:quarticfactors}
Q^{(i)}(s,t) = t^4 + \frac{1}{L_i}\Bigl[&
 A_{40}^{(i)}s^4+A_{31}^{(i)}s^3t+A_{22}^{(i)}s^2t^2+A_{13}^{(i)}st^3+ A_{30}^{(i)}s^3+A_{21}^{(i)}s^2t+A_{12}^{(i)}st^2+\\ \nonumber 
&A_{03}^{(i)}t^3+A_{20}^{(i)}s^2+A_{11}^{(i)}st+A_{02}^{(i)}t^2+A_{10}^{(i)}s+A_{01}^{(i)}t+A_{00}^{(i)}\Bigr],
\end{align}
with the explicit expressions for the $A_{ij}(z)$ collected in Appendix \ref{sec:coeffappend}.
Then, the polynomial defining the curve is
\begin{equation}
    \mathscr{C} =2^{20}D^2\prod_{i=1}^3Q^{(i)}(s,t).
\end{equation}

 Following the steps \textbf{4-7}, we can now characterise the geometric properties of the curve.

 Restricting either of the two canonical projections $\mathbb{P}^1 \times \mathbb{P}^1 \to \mathbb{P}^1$ to $C$ yields a degree-$12$ morphism $\begin{tikzcd}
     C \arrow[r,"\pi"]& \mathbb{P}^1
 \end{tikzcd}$. By construction, the locus $\mathcal M_{BAE}$ parametrising the BAE solutions is then obtained as the base change (fibre product) of this map along the hyperelliptic double cover $\begin{tikzcd}
     \mathbb E \arrow[r,"\varphi"] &\mathbb{P}^1_{[x,z]}
 \end{tikzcd}$:
 \begin{equation}\label{diag:B}
\begin{tikzcd}
   \mathcal M_{BAE} \arrow[d,"12:1"'] \arrow[r,"2:1"] & C \arrow[d,"\pi"]\\
   \mathbb E \arrow[r,"\varphi"'] & \mathbb{P}^1
\end{tikzcd}
\end{equation}

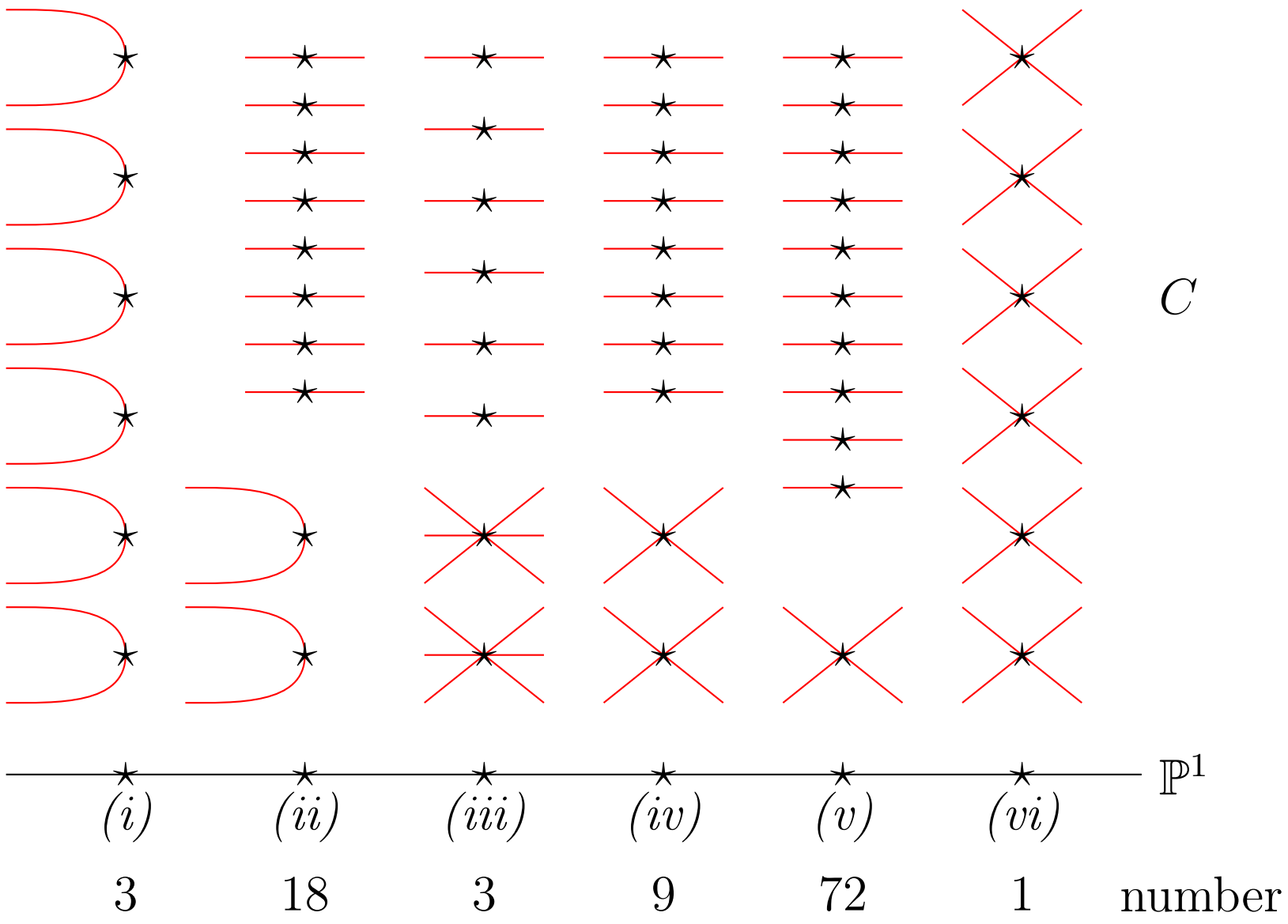
\begin{figure}[H]
    \centering
    \begin{tikzpicture}
        \draw (-5,0)--(4.5,0);
        \node[right] at (4.5,0) {$\mathbb P^1$};
        \node[right] at (4.5,4) {$C$};

        \draw[color=red] (-3.5,0.6) to [out = 0, in = -90] (-2.5,1) to [out = 90, in = 0] (-3.5,1.4);
        \draw[color=red] (-3.5,1.6) to [out = 0, in = -90] (-2.5,2) to [out = 90, in = 0] (-3.5,2.4);

        \draw[color=red] (-3,3.2)--(-2,3.2);
        \draw[color=red] (-3,3.6)--(-2,3.6);
        \draw[color=red] (-3,4)--(-2,4);
        \draw[color=red] (-3,4.4)--(-2,4.4);
        \draw[color=red] (-3,4.8)--(-2,4.8);
        \draw[color=red] (-3,5.2)--(-2,5.2);
        \draw[color=red] (-3,5.6)--(-2,5.6);
        \draw[color=red] (-3,6)--(-2,6);
        
        \draw[color=red] (-5,0.6) to [out = 0, in = -90] (-4,1) to [out = 90, in = 0] (-5,1.4);    
        \draw[color=red] (-5,1.6) to [out = 0, in = -90] (-4,2) to [out = 90, in = 0] (-5,2.4);
        \draw[color=red] (-5,2.6) to [out = 0, in = -90] (-4,3) to [out = 90, in = 0] (-5,3.4);
        \draw[color=red] (-5,3.6) to [out = 0, in = -90] (-4,4) to [out = 90, in = 0] (-5,4.4);
        \draw[color=red] (-5,4.6) to [out = 0, in = -90] (-4,5) to [out = 90, in = 0] (-5,5.4);
        \draw[color=red] (-5,5.6) to [out = 0, in = -90] (-4,6) to [out = 90, in = 0] (-5,6.4);

        \draw[color=red] (-1.5,0.6)--(-0.5,1.4)(-1.5,1.4)--(-0.5,0.6)(-1.5,1)--(-0.5,1);
        \draw[color=red] (-1.5,1.6)--(-0.5,2.4)(-1.5,2.4)--(-0.5,1.6)(-1.5,2)--(-0.5,2);
        \draw[color=red] (-1.5,3)--(-0.5,3);
        \draw[color=red] (-1.5,3.6)--(-0.5,3.6);
        \draw[color=red] (-1.5,4.2)--(-0.5,4.2);
        \draw[color=red] (-1.5,4.8)--(-0.5,4.8);
        \draw[color=red] (-1.5,5.4)--(-0.5,5.4); 
        \draw[color=red] (-1.5,6)--(-0.5,6);

        \draw[color=red] (0,0.6)--(1,1.4)(0,1.4)--(1,0.6);
        \draw[color=red] (0,1.6)--(1,2.4)(0,2.4)--(1,1.6);
        \draw[color=red] (0,3.2)--(1,3.2);
        \draw[color=red] (0,3.6)--(1,3.6);
        \draw[color=red] (0,4)--(1,4);
        \draw[color=red] (0,4.4)--(1,4.4);
        \draw[color=red] (0,4.8)--(1,4.8);
        \draw[color=red] (0,5.2)--(1,5.2);
        \draw[color=red] (0,5.6)--(1,5.6);
        \draw[color=red] (0,6)--(1,6);
        
        \draw[color=red] (1.5,0.6)--(2.5,1.4)(1.5,1.4)--(2.5,0.6);
        \draw[color=red] (1.5,2.4)--(2.5,2.4);
        \draw[color=red] (1.5,2.8)--(2.5,2.8);
        \draw[color=red] (1.5,3.2)--(2.5,3.2);
        \draw[color=red] (1.5,3.6)--(2.5,3.6);
        \draw[color=red] (1.5,4)--(2.5,4);
        \draw[color=red] (1.5,4.4)--(2.5,4.4);
        \draw[color=red] (1.5,4.8)--(2.5,4.8);
        \draw[color=red] (1.5,5.2)--(2.5,5.2);
        \draw[color=red] (1.5,5.6)--(2.5,5.6);
        \draw[color=red] (1.5,6)--(2.5,6);  
        
        \draw[color=red] (3,0.6)--(4,1.4)(3,1.4)--(4,0.6);
        \draw[color=red] (3,1.6)--(4,2.4)(3,2.4)--(4,1.6);
        \draw[color=red] (3,2.6)--(4,3.4)(3,3.4)--(4,2.6);
        \draw[color=red] (3,3.6)--(4,4.4)(3,4.4)--(4,3.6);
        \draw[color=red] (3,4.6)--(4,5.4)(3,5.4)--(4,4.6);
        \draw[color=red] (3,5.6)--(4,6.4)(3,6.4)--(4,5.6);

        \node at (-4,0) {$\star$};
        \node at (-4,1) {$\star$};
        \node at (-4,2) {$\star$};
        \node at (-4,3) {$\star$};
        \node at (-4,4) {$\star$};
        \node at (-4,5) {$\star$};
        \node at (-4,6) {$\star$};
        \node at (-2.5,0) {$\star$};
        \node at (-2.5,1) {$\star$};
        \node at (-2.5,2) {$\star$}; 
        \node at (-2.5,3.2) {$\star$};
        \node at (-2.5,3.6) {$\star$};
        \node at (-2.5,4) {$\star$};
        \node at (-2.5,4.4) {$\star$};
        \node at (-2.5,4.8) {$\star$};
        \node at (-2.5,5.2) {$\star$};
        \node at (-2.5,5.6) {$\star$};
        \node at (-2.5,6) {$\star$};
        \node at (-1,0) {$\star$};
        \node at (-1,1) {$\star$};
        \node at (-1,2) {$\star$}; 
        \node at (-1,3) {$\star$}; 
        \node at (-1,3.6) {$\star$};
        \node at (-1,4.2) {$\star$};
        \node at (-1,4.8) {$\star$};
        \node at (-1,5.4) {$\star$};
        \node at (-1,6) {$\star$}; 
        \node at (0.5,0) {$\star$};
        \node at (0.5,1) {$\star$};
        \node at (0.5,2) {$\star$};
        \node at (0.5,3.2) {$\star$};
        \node at (0.5,3.6) {$\star$};
        \node at (0.5,4) {$\star$};
        \node at (0.5,4.4) {$\star$};
        \node at (0.5,4.8) {$\star$};
        \node at (0.5,5.2) {$\star$};
        \node at (0.5,5.6) {$\star$};
        \node at (0.5,6) {$\star$};
        \node at (2,0) {$\star$};
        \node at (2,1) {$\star$};
        \node at (2,2.4) {$\star$};
        \node at (2,2.8) {$\star$};
        \node at (2,3.2) {$\star$};
        \node at (2,3.6) {$\star$};
        \node at (2,4) {$\star$};
        \node at (2,4.4) {$\star$};
        \node at (2,4.8) {$\star$};
        \node at (2,5.2) {$\star$};
        \node at (2,5.6) {$\star$};
        \node at (2,6) {$\star$};
        \node at (3.5,0) {$\star$};
        \node at (3.5,1) {$\star$};
        \node at (3.5,2) {$\star$};
        \node at (3.5,3) {$\star$};
        \node at (3.5,4) {$\star$};
        \node at (3.5,5) {$\star$};
        \node at (3.5,6) {$\star$};
        
        \node[below] at (-4,0) {\textit{(i)}};
        \node[below] at (-2.5,0) {\textit{(ii)}};
        \node[below] at (-1,0) {\textit{(iii)}};
        \node[below] at (0.5,0) {\textit{(iv)}};
        \node[below] at (2,0) {\textit{(v)}};
        \node[below] at (3.5,0) {\textit{(vi)}};
        
       \node at (-4,-1) {3};
        \node at (-2.5,-1) {18};
        \node at (-1,-1) {3};
        \node at (0.5,-1) {9};
        \node at (2,-1) {72};
        \node at (3.5,-1) {1};
        \node at (5,-1) {number};
    \end{tikzpicture}
    \caption{Fibres over the branching points of $\pi$. A curved red line denotes a smooth recombination of the sheets, while straight lines intersecting transversely are associated with singular points.}
    \label{fig:ramifipoints}
\end{figure}

Because $C \subset \mathbb{P}^1 \times \mathbb{P}^1$ is an effective divisor of bidegree $(12,12)$, by the genus formula \eqref{eq:genus} its arithmetic genus is $g_a(C) = (12 - 1)(12 - 1) = 121$. This presentation gives us direct control over the local nature of the singularities of $\mathcal M_{BAE}$ and its topological invariants. In particular, there are $106$ branch points whose fibres fall into six types, illustrated in \Cref{fig:ramifipoints}. 

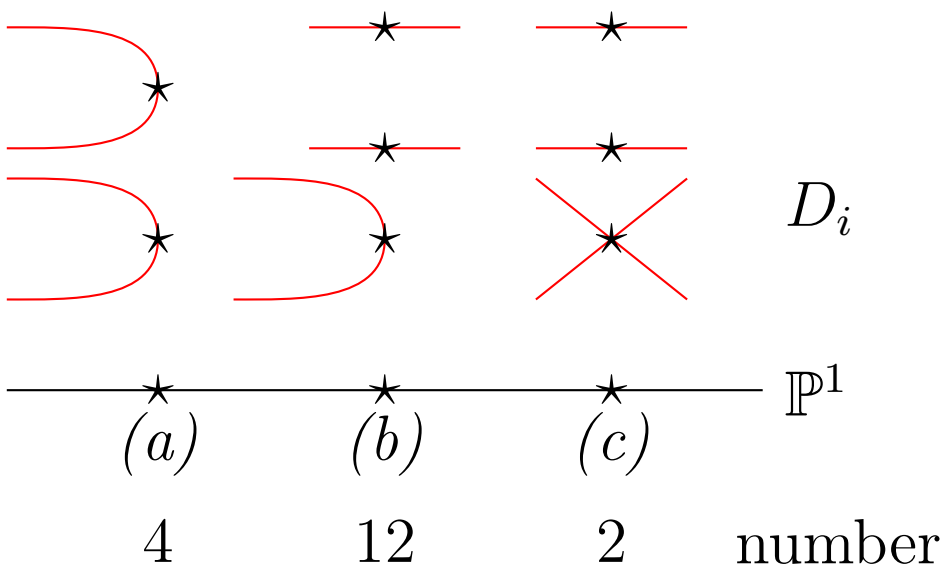
\begin{figure}[H]
    \centering
    \begin{tikzpicture}
        \draw (-5,0)--(0,0);
        \node[right] at (0,0) {$\mathbb P^1$};
        \node[right] at (0,1.2) {$D_i$};

        \draw[color=red] (-5,0.6) to [out = 0, in = -90] (-4,1) to [out = 90, in = 0] (-5,1.4);    
        \draw[color=red] (-5,1.6) to [out = 0, in = -90] (-4,2) to [out = 90, in = 0] (-5,2.4);    
        \draw[color=red] (-3.5,0.6) to [out = 0, in = -90] (-2.5,1) to [out = 90, in = 0] (-3.5,1.4);
        
        \draw[color=red] (-3,2.4) -- (-2,2.4);
        \draw[color=red] (-3,1.6) -- (-2,1.6); 

        \draw[color=red] (-1.5,0.6)--(-0.5,1.4)(-1.5,1.4)--(-0.5,0.6);  
        \draw[color=red] (-1.5,2.4) -- (-0.5,2.4);
        \draw[color=red] (-1.5,1.6) -- (-0.5,1.6); 
        
        \node at (-4,0) {$\star$};
        \node at (-4,1) {$\star$}; 
        \node at (-4,2) {$\star$}; 
        
        \node at (-2.5,0) {$\star$};
        \node at (-2.5,1) {$\star$}; 
        \node at (-2.5,1.6) {$\star$}; 
        \node at (-2.5,2.4) {$\star$};

        \node at (-1,0) {$\star$};
        \node at (-1,1) {$\star$};
        \node at (-1,1.6) {$\star$}; 
        \node at (-1,2.4) {$\star$};

        \node[below] at (-4,0) {\textit{(a)}};
        \node[below] at (-2.5,0) {\textit{(b)}};
        \node[below] at (-1,0) {\textit{(c)}}; 
        
        \node at (-4,-1) {4};
        \node at (-2.5,-1) {12};
        \node at (-1,-1) {2}; 
        \node at (0.5,-1) {number};
    \end{tikzpicture}
    \caption{Fibres over the branch points of $\pi|_{D_{i}}$, for $i=1,2,3$, and their number.}
    \label{fig:restcov}
\end{figure}

Clearly, all singular points arise as ramification points, hence we have a complete list of the singular points of $C$ and a local description of each of them.  The explicit analysis shows that
\begin{equation}
\label{eq:threefactors}
C = D_1 \cup D_2 \cup D_3,
\end{equation}
where each $D_i$ is an irreducible curve of bidegree $(4,4)$ with two nodes. In particular, $D_1 \cap D_2 \cap D_3$ consists of six points, and there are $78$ pairwise intersection points. An immediate consequence of these considerations is that each component $D_i$ has geometric genus
\[
g(D_i) = 3\cdot 3 -2 = 7.
\]
In particular, the cover  $\pi|_{D_i}$, for $i=1,2,3$, has degree four and it has 17 branch points falling in the classification displayed in \Cref{fig:restcov}.

Finally, the curve $\mathcal M_{BAE}$ decomposes into three potentially reducible curves $V_1, V_2, V_3$, each forming a double cover of one of the components of $C$ and a degree-four cover of the elliptic curve $\mathbb E$. Therefore, for $i=1,2,3$, we have a commutative diagram

\begin{equation}\label{diag:Bhat}
\begin{tikzcd}
   V_i \arrow[d,"4:1"'] \arrow[r,"2:1"] & D_i \arrow[d,"\pi|_{D_i}"]\\
   \mathbb E \arrow[r,"\varphi"'] & \mathbb{P}^1.
\end{tikzcd}
\end{equation}
We note that we cannot conclude yet whether the cover \eqref{diag:Bhat} produces reducible components starting from the irreducible curve $D_i$. This means that our argument proves that the Bethe vacua of $\mathrm{SU}(4)$ have \textit{at least} three branches. We can however give the following argument to prove, under mild assumptions, that the Bethe vacua have exactly three branches. Let us assume that 1) the point $m = 1, q = 0$ is a generic point in the space of parameters\footnote{In the next section, we will further comment on this genericity assumption.} and 2) the possible new components appearing in the CM limit are either localised at specific values of $p_{13}$, or arise from the splitting of an irreducible component of the Bethe vacua. Let us now take a path in the parameter space $(m,q)$, starting from $m=1, q= 0$ and ending at the CM limit $q\to \infty, m/q \to 0$. What can happen, at most in this limit is that some branching points $p_{13,a}, p_{13,b}$ collide, reducing the monodromy group by replacing  the corresponding generators $M_a,M_b$ by the product $M_a M_b$. Provided the degree of the covering is preserved and the generic fibre does not undergo further degenerations, this can only split the monodromy orbits into smaller ones, and hence increase the number of monodromy orbits of the generic fibre. Hence, leveraging \eqref{eq:orbits=irred} ,the number of irreducible  components of the CM vacua is greater than or equal to those of the BAEs.\footnote{Indeed, some further "vertical" components, at fixed $p_{13}$, might appear in the limit. However, we should at least retain the three $V_i$, which equal the number of irreducible components of the CM equations. } 

Assuming that the $V_i$ are irreducible, we can  compute the geometric genus of $V_i$, by observing that $V_i$ is the double cover of $D_i$ branched over the ramification points of $\varphi$. Thus, applying the Riemann--Hurwitz formula to the normalisations of $V_i$ and $D_i$ directly, we obtain
\[
g(V_i)= 13,
\]
for $i=1,2,3$.

\subsubsection{The general case}
\label{sec:su4generalcase}
In this subsection, we finally comment on the case of arbitrary parameters $m,q$. In this setting, the six-tuples $(p_{12}, p_{13}, p_{14}, p_{23}, p_{24}, p_{34}) \in E^{\times 6}$ solving the BAEs are those satisfying the conditions
($\boldsymbol{A}_{123}$),
($\boldsymbol{A}_{124}$),
($\boldsymbol{A}_{134}$), and
($\boldsymbol{A}_{234}$)
from \eqref{eq:conditions}, together with the collinearity of the following triples:
\[
\begin{array}{@{} l @{\;} l @{\quad} l @{\;} l @{}}
(\widetilde {\boldsymbol{B}}_{1}) & \text{\(p_{13}\ast_{m,q} p_{14}\), \(O\), and \(p_{21}\),} &
(\widetilde {\boldsymbol{B}}_{2}) & \text{\(p_{23}\ast_{m,q} p_{24}\), \(O\), and \(p_{12}\),} \\[6pt]
(\widetilde {\boldsymbol{B}}_{3}) & \text{\(p_{32}\ast_{m,q} p_{34}\), \(O\), and \(p_{13}\),} &
(\widetilde {\boldsymbol{B}}_{4}) & \text{\(p_{24}\ast_{m,q} p_{34}\), \(O\), and \(p_{41}\),}
\end{array} 
\]
where $\ast_{m,q}$ is the following perturbation of the hyperbolic product:
\[
\begin{tikzcd}[row sep = tiny]
\mathbb C^2\times\mathbb C^2    \arrow[r,"\ast_{m,q}"] &\mathbb C^2\\
((x_1,y_1),(x_2,y_2))\arrow[r,mapsto]& (mx_1+q,y_1)\ast(mx_2+q,y_2) .
\end{tikzcd}
\]
It is clear from its very definition that the product $\ast_{m,q}$ depends only on the line $\ell_{m,q} = V(y - mx - q)$. Therefore, many of the constructions and computations in \Cref{subapp:C} carry over verbatim whenever the relative position of $\mathbb E$ and $\ell_{m,q}$ is equivalent. In contrast, when $\ell_{m,q}$ and $\mathbb E$ are in a special position —for instance, when they are tangent to each other—the geometry of the solutions to the BAEs can degenerate. An example of this is the Calogero--Moser limit investigated in \Cref{sec:CMlimit}. Indeed, the limit equations are obtained when $\ell$ is the line at infinity $z = 0$, which is a triple tangent to the flex at infinity of $\mathbb E$. This limit can be taken inside the space ${\mathbb P^2}^\vee$ parametrising lines of $\mathbb P^2$ with coordinates $m,q,r$ along the following one-dimensional family parametrised by $s \in \mathbb C$:
\[
\left\{([rs^2:m s:q],s)\ \middle|\ s\in \mathbb C\right\}\subset {\mathbb P^2}^\vee\times \mathbb C,
\]
The CM limit is obtained for $s\to 0$, and the limit point is $[0:0:1]\in{\mathbb P^2}^\vee$ corresponding to the line at infinity.

It is worth noting that the product $\ast_{m,q}$ is not associative. Thus, generalising our methods to $\mathfrak{su}(k)$ for $k \ge 5$ is delicate, as it involves products of more than two points.

\subsubsection{Rational limit}
\label{sec:semiclassicallimit}
 We will conclude this section by considering a specific limit in which $\tau$, the modular parameter of $\mathbb E$ is sent to $i \infty$. This is often called the semiclassical or low-temperature limit. It displays two interesting features.  

First, in our approach, typically the most difficult part, which cannot be automatically encoded in the Euclidean geometry analysis of the Bethe lines and of the half-addition lines, is the resolution of the Weierstrass equations. However, in the limit $\tau \to i \infty$, such a problem can be avoided as we can obtain a parametrisation of the Weierstrass equations, solving them automatically. This is due to the fact that $\mathbb E$ develops a nodal singularity, and hence its genus drops. Explicitly, we have, 
\begin{equation}
\label{eq:pesce}
\mathbb E  \qquad \to \qquad y^2 = 4 x^2(x+a) 
\end{equation}
for $\tau \to i \infty$. The point $y = x = 0$ is the singular nodal point, and its presence makes \eqref{eq:pesce} a singular curve of geometric genus zero. Up to rescalings, we can always pick $a = -1$. In particular, this means that the curve is \textit{rational}, and hence there exists a birational map, defined outside $y = x = 0$, which parametrises \eqref{eq:pesce} as follows 
\begin{equation}
\label{eq:rationalparam}
y^2 = 4x^2(x-1), \qquad x(t) = 1+t^2, \qquad y(t) = 2t\,(1+t^2).
\end{equation}
In particular, the parametrisation \eqref{eq:rationalparam} crucially simplifies the explicit computation, automatically solving the Weierstrass equation. 

Secondly, such a limit has physical relevance. The reason is that, by analogy with the CM case, the $\text{SL}(2,\mathbb Z) $ transformations are expected to swap the three irreducible components that we discussed in the previous sections. This implies that for $\tau = i \infty$, which is the fixed point of the $T$ generator, we expect that two of the three previously mentioned irreducible components collide. Indeed, preliminary results confirm this fusion of branches in the limit $\tau \to i \infty$.

\subsection{\texorpdfstring{$\mathrm{SU}(5)$}{}}
In this section we study the BAEs for $\mathfrak{su}(5)$, and prove analytically the emergence of a one-dimensional component of solutions.
The BAEs depend on the ten combinations $u_{ij}$ of the holonomies $u_1,u_2,u_3,u_4,u_5$ subject to $\sum_{i=1}^5 u_i = 0$. We choose as four independent variables $u_{12}, u_{13}, u_{14}, u_{15}$. All the other variables are obtained as usual by the relations
\begin{equation}
     u_{ij} - u_{ik} + u_{jk} = 0, \qquad 1\leq i<j<k\leq N,
\end{equation}
which define a zero-sum condition under the group law of the corresponding triplets of points $\{\,P_{ij},\,\bar P_{ik},\,P_{jk}\}$ on the elliptic curve. In the following, we assume that $u_{ij}\neq\pm u_{kl}\mod\Lambda$ for distinct pairs of positive roots involved in the addition formulas, and work in this open subset, as we expect a continuous solution to be associated with the generic solution of the BAEs, in analogy with the previous cases. Consequently, they determine corresponding alignment conditions on the elliptic curve \eqref{eq:xadditionformula}, \eqref{eq:yadditionformula} defining the lines for the triplets on $\mathbb {C}^2$ defined again by \eqref{eq:aligncondsu4}, with the indices now running up to five.

The BAEs follow from \eqref{eq:reducedBAn=4final}, with the usual definitions for $\chi_{ij},y_{ij}$. By a slight abuse of notation, we denote the corresponding polynomial expressions by $Q_i$:
\begin{align}
\label{eq:baesu5}
Q_1 = &-y_{13}y_{14}y_{15}\chi_{12}
-y_{12}y_{14}y_{15}\chi_{13}
-y_{12}y_{13}y_{15}\chi_{14}
-y_{12}y_{13}y_{14}\chi_{15}
\nonumber\\
&-y_{12}\chi_{13}\chi_{14}\chi_{15}
-y_{13}\chi_{12}\chi_{14}\chi_{15}
-y_{14}\chi_{12}\chi_{13}\chi_{15}
-y_{15}\chi_{12}\chi_{13}\chi_{14} = 0,
\\[6pt]
Q_2=&-y_{23}y_{24}y_{25}\chi_{12}
+y_{12}y_{24}y_{25}\chi_{23}
+y_{12}y_{23}y_{25}\chi_{24}
+y_{12}y_{23}y_{24}\chi_{25}
\nonumber\\
&+y_{12}\chi_{23}\chi_{24}\chi_{25}
-y_{23}\chi_{12}\chi_{24}\chi_{25}
-y_{24}\chi_{12}\chi_{23}\chi_{25}
-y_{25}\chi_{12}\chi_{23}\chi_{24} = 0,
\\[6pt]
Q_3=&+y_{23}y_{34}y_{35}\chi_{13}
+y_{13}y_{34}y_{35}\chi_{23}
-y_{13}y_{23}y_{35}\chi_{34}
-y_{13}y_{23}y_{34}\chi_{35}
\nonumber\\
&+y_{13}\chi_{23}\chi_{34}\chi_{35}
+y_{23}\chi_{13}\chi_{34}\chi_{35}
-y_{34}\chi_{13}\chi_{23}\chi_{35}
-y_{35}\chi_{13}\chi_{23}\chi_{34} = 0,
\\[6pt]
Q_4=&-y_{24}y_{34}y_{45}\chi_{14}
-y_{14}y_{34}y_{45}\chi_{24}
-y_{14}y_{24}y_{45}\chi_{34}
+y_{14}y_{24}y_{34}\chi_{45}
\nonumber\\
&+y_{14}\chi_{24}\chi_{34}\chi_{45}
+y_{24}\chi_{14}\chi_{34}\chi_{45}
+y_{34}\chi_{14}\chi_{24}\chi_{45}
-y_{45}\chi_{14}\chi_{24}\chi_{34} = 0.
\end{align}
Again, these equations must be supplemented with the Weierstrass equations enforcing that all the ten points lie on the elliptic curve $y^2 =4x^3-g_2 x-g_3$ and the addition equations \eqref{eq:xadditionformula} and \eqref{eq:yadditionformula}.

As in the previous sections we aim to solve this problem in steps. First, we solve the equations without imposing \eqref{eq:wei}. Then we impose the Weierstrass equations to intersect the general solution of the problem with the elliptic curve. 

Because of our choice of independent variables, we have a natural ordering for solving the $\eqref{eq:aligncondsu4}$. The procedure is analogous to the one described in \ref{sec:su4}. We begin by solving the first six alignment equations linearly with $i=1$ in terms of $y_{jk}$, with $1<j<k\leq 5$. All the BAEs are now functions of the $x_{ij}$ and only of the $y_{1j}$ among the $y$-variables.

Schematically, from \eqref{eq:baesu5} we obtain
\begin{equation}
    Q_i = \mathcal{P}_i(\chi_{1j},y_{1j}) + \mathcal{S}_i(\chi_{1j},y_{1j})  =0
\end{equation}
where the $\mathcal{P}_i$ are cubic polynomials in the $y$-variables, while the $\mathcal{S}_i$ are linear polynomials in the $y$-variables. In particular, all the $\mathcal{P}_i$ contain a term of the form 
\begin{equation}
    y_{12}y_{13}y_{14} \chi_{15} +y_{12}y_{13}y_{15} \chi_{14} + y_{12}y_{14}y_{15} \chi_{13} +y_{13}y_{14}y_{15} \chi_{12}.
\end{equation}
We employ the first BAE \eqref{eq:baesu5} to simplify these expressions. Again, the last three equations factorise into the form  $(y_{1i}^2-\chi_{1i}^2)p(\chi_{ij},y_{1j})$, with $p_i(x_{12},...,x_{45},y_{12},...,y_{15})$ a complicated linear polynomial in the $y_{1j}$, while $(y_{1i}^2-\chi_{1i}^2)$ is a spurious factor on which the denominator of the original rational equations is singular and must then be discarded.

We can now employ alignment equations \eqref{eq:aligncondsu4} with $i = 2$, $2<j<k\leq 5$, to express
\begin{align}
\label{eq:su5aftersecal}
    x_{34}=x_{34}(x_{12},...,x_{25},y_{12},y_{13},y_{14}) \nonumber \\
    x_{35}=x_{35}(x_{12},...,x_{25},y_{12},y_{13},y_{15}) \nonumber \\
    x_{45}=x_{45}(x_{12},...,x_{25},y_{12},y_{14},y_{15})
\end{align} 
in terms of the previous variables. The expressions at this stage are quite complicated and not particularly illuminating so we omit them from the presentation. Although in principle we could go further and impose the last alignment equation for $i = 3,\,j=4,\,k=5$ to also obtain an expression for $x_{25}$ in terms of the remaining variables, this turns out to be a rather involved computation, difficult to manage with \texttt{Mathematica}, without further optimisation of the code. It turns out that if our aim is simply to prove the degeneration of the equations, this can already be revealed by solving also the second BAE \eqref{eq:baesu5} for $x_{25}$, which is left untouched by \eqref{eq:su5aftersecal} similarly to what happened to the first BAE. We leave a detailed analysis of the equations for $N>4$ to future work. 

Solving $p_2(x_{12},...,x_{45},y_{12},...,y_{15})= 0$, linear in $\chi_{25}$, for this variable, we get 

\begin{equation}
\label{eq:su5x25}
\begin{aligned}
&\chi_{25}\Big(
(y_{12}+y_{15})\big(
\chi_{13}\chi_{14}(\chi_{12}-\chi_{23}-\chi_{24})
+(\chi_{13}+\chi_{14}-\chi_{12})
\chi_{23}\chi_{24}\big)\\
&\quad+y_{14}(\chi_{12}-\chi_{24})
\big(\chi_{13}\chi_{15}
+(\chi_{12}-\chi_{13}-\chi_{15})\chi_{23}\big)\\
&\quad+y_{13}(\chi_{12}-\chi_{23})
\big(\chi_{14}\chi_{15}
+(\chi_{12}-\chi_{14}-\chi_{15})\chi_{24}\big)\\
&\quad+y_{12}(\chi_{15}-\chi_{12})
(\chi_{13}-\chi_{23})(\chi_{14}-\chi_{24})
\Big)\\[4pt]
&=(\chi_{12}y_{15}+\chi_{15}y_{12})\big[
\chi_{13}\chi_{14}(\chi_{12}-\chi_{23}-\chi_{24})
+(\chi_{13}+\chi_{14}-\chi_{12})
\chi_{23}\chi_{24}\big]\\
&\quad+\chi_{15}(y_{14}\chi_{13}+y_{13}\chi_{14})
(\chi_{12}-\chi_{23})(\chi_{12}-\chi_{24}).
\end{aligned}
\end{equation}

After substituting \eqref{eq:su5aftersecal} and \eqref{eq:su5x25} into the remaining two BAEs $p_{3,4}(x_{12},...,x_{45},y_{12},...,y_{15})$ we obtain a large simplification of the resulting expressions, and the two equations factorise into two components
\begin{equation}
    Q_3 = f_3 \mathcal{C}, \qquad Q_4 = f_4 \mathcal{C},
\end{equation}
with $f_3$ 
\begin{align}
f_3={}&
\chi_{14}\chi_{15}
\big[
y_{13}(\chi_{12}-\chi_{23})
+y_{12}(\chi_{13}-\chi_{23})
\big]^2 + y_{14}y_{15}(\chi_{12}-\chi_{13})^2\chi_{23}^2
\nonumber\\
&+(y_{14}\chi_{15}+y_{15}\chi_{14})
\big[
y_{13}\chi_{13}(\chi_{12}-\chi_{23})^2
+y_{12}\chi_{12}(\chi_{13}-\chi_{23})^2
\big]= f_4(4\leftrightarrow3).
\end{align}
a polynomial covariant under the exchange $(34)$, $f_3\leftrightarrow f_4$, reflecting the covariance of the BAEs under the action of the Weyl group, namely $Q_3\to Q_4$ under $(34)$. In contrast, $\mathcal{C}$ is a common factor of the two equations, which we report here for completeness,
\begin{align}
\mathcal{C}=&y_{13}^2(\chi_{12}-\chi_{14})(\chi_{12}-\chi_{23})^2
(\chi_{14}-\chi_{24})(\chi_{15}-\chi_{24})
\nonumber\\
&+y_{13}(\chi_{12}-\chi_{23})\Big[
y_{15}(\chi_{12}-\chi_{14})(\chi_{12}-\chi_{23})
(\chi_{13}-\chi_{24})(\chi_{14}-\chi_{24})
\nonumber\\
&+y_{14}(\chi_{12}-\chi_{24})\Big(
\chi_{14}\chi_{23}(\chi_{15}-\chi_{24})
+\chi_{12}\big[
\chi_{13}\chi_{15}+\chi_{14}\chi_{15}-\chi_{14}\chi_{23}
\nonumber\\
&-\chi_{15}\chi_{23}
-(\chi_{13}+\chi_{15}-2\chi_{23})\chi_{24}\big]
+\chi_{13}\big[\chi_{14}(-2\chi_{15}+\chi_{23})
+(\chi_{14}+\chi_{15}-\chi_{23})\chi_{24}\big]\Big)
\nonumber\\
&+y_{12}(\chi_{14}-\chi_{24})\Big(
2\chi_{14}\chi_{23}(\chi_{15}-\chi_{24})
+\chi_{12}\big[
2\chi_{13}\chi_{15}+\chi_{14}\chi_{15}-\chi_{14}\chi_{23}
\nonumber\\
&-2\chi_{15}\chi_{23}
-(2\chi_{13}+\chi_{15}-3\chi_{23})\chi_{24}\big]
+\chi_{13}\big[\chi_{14}(-3\chi_{15}+\chi_{23})
+(2\chi_{14}+\chi_{15}-\chi_{23})\chi_{24}\big]\Big)\Big]
\nonumber\\
&+(\chi_{13}-\chi_{23})\Big[
y_{14}^2(\chi_{12}-\chi_{13})(\chi_{15}-\chi_{23})
(\chi_{12}-\chi_{24})^2
+y_{12}(\chi_{14}-\chi_{24})\nonumber \\
&\Big(
y_{12}\big[\chi_{14}\chi_{23}(\chi_{15}-\chi_{24})
+\chi_{12}(\chi_{13}\chi_{15}+\chi_{14}\chi_{15}
-\chi_{14}\chi_{23}
\nonumber\\
&-\chi_{15}\chi_{23}
-(\chi_{13}+\chi_{15}-2\chi_{23})\chi_{24})
+\chi_{13}(\chi_{14}(-2\chi_{15}+\chi_{23})
+(\chi_{14}+\chi_{15}-\chi_{23})\chi_{24})\big]
\nonumber\\
&+y_{15}\big[
\chi_{13}\chi_{14}\chi_{23}
+\chi_{12}^2(\chi_{13}+\chi_{14}-\chi_{23}-\chi_{24})
+(\chi_{13}\chi_{14}-(\chi_{13}+\chi_{14})\chi_{23})\chi_{24}
\nonumber\\
&
+2\chi_{12}(\chi_{23}\chi_{24}-\chi_{13}\chi_{14})\big]\Big)
+y_{14}(\chi_{12}-\chi_{24})\Big(
y_{15}(\chi_{12}-\chi_{13})(\chi_{14}-\chi_{23})
(\chi_{12}-\chi_{24})
\nonumber\\
&+y_{12}\big[\chi_{14}\chi_{23}(\chi_{15}-\chi_{24})
+\chi_{12}(\chi_{13}\chi_{15}+2\chi_{14}\chi_{15}
-2\chi_{14}\chi_{23}-\chi_{15}\chi_{23}
\nonumber\\
&-(\chi_{13}+2\chi_{15}-3\chi_{23})\chi_{24})
+\chi_{13}(2(\chi_{15}-\chi_{23})\chi_{24}
+\chi_{14}(-3\chi_{15}+2\chi_{23}+\chi_{24}))\big]\Big)\Big].
\end{align}
thus it is a symmetric polynomial under the exchange $(34)$. 

Then, these equations admit a one-dimensional branch of solutions in the holonomies $u_{12},u_{13},u_{14},u_{15}$ defined by the equations
\begin{align}
    &Q_1 = 0 \nonumber \\
    &\mathcal{C}=0
\end{align}
together with the Weierstrass equations, the addition formulas for $(x_{23},y_{23}),\, (x_{24},y_{24}),\, (x_{25},y_{25})$, the relations \eqref{eq:su5aftersecal} and \eqref{eq:su5x25}, and the last alignment equation \eqref{eq:aligncondsu4}, with $i = 3, j=4, k=5$.

\subsection{\texorpdfstring{$\mathrm{USp}(4)$}{}}
\label{sec:usp4}
In this section we apply our polynomial method to $\mathcal{N} = 4$ SYM with gauge algebra $\mathfrak{usp}(4)\cong \mathfrak{so}(5)$, as a benchmark to test the effectiveness of this approach in finding solutions to the Bethe equations, and compare our results with those of \cite{MARIOFazzi:2026fao}.
There are two independent holonomies $u_1, u_2$. We define $u_{12}\equiv u_1-u_2$, $v_{12}=u_1 + u_2$, $z_1\equiv2u_1$, $z_2\equiv2u_2$.

The Bethe equations are 
\begin{align}
\label{eq:BAECn}
    &Q_1 = \prod_{\Delta}  \left(\frac{\theta(\Delta - z_1)}{\theta(\Delta + z_1)}\right)^{2} \frac{\theta(\Delta-v_{12}) \theta(\Delta - u_{12})}{\theta(\Delta+v_{12}) \theta(\Delta + u_{12})} = 1 \nonumber \\
    &Q_2 = \prod_{\Delta}  \left(\frac{\theta(\Delta - z_2)}{\theta(\Delta + z_2)}\right)^{2} \frac{\theta(\Delta-v_{12}) \theta(\Delta + u_{12})}{\theta(\Delta+v_{12}) \theta(\Delta - u_{12})} = 1,
\end{align}

Following the discussion in \cite{MARIOFazzi:2026fao}, it is possible to construct a reduced or \emph{minimal} set of Bethe equations analogously to the case of $\mathfrak{su}(N)$, which encodes all the vacua contributing to the superconformal index. The minimal Bethe equations for $\mathfrak{usp}(4)$ are
\begin{align}
\label{eq:BAECnred}
    &\mathcal{Q}_1 =\sqrt{Q_1 Q_2} =  \prod_{\Delta}  \frac{\theta(\Delta - z_1)}{\theta(\Delta + z_1)} \frac{\theta(\Delta-v_{12}) \theta(\Delta - z_2)}{\theta(\Delta+v_{12}) \theta(\Delta + z_2)} = -1 \nonumber \\
    &\mathcal Q_2 = \sqrt{\frac{Q_1}{Q_2}} = \prod_{\Delta}  \frac{\theta(\Delta - z_1)}{\theta(\Delta + z_1)}\frac{\theta(\Delta-u_{12}) \theta(\Delta + z_{2})}{\theta(\Delta+u_{12}) \theta(\Delta - z_2)} = -1.
\end{align}
The associated polynomial equations are obtained by employing \eqref{eq:impeqN=4} and clearing the denominators:
\begin{align}
\label{eq:baeusppol}
&y_{11}y_{22}y^+_{12}
+y^+_{12}\chi_{11}\chi_{22}
+y_{22}\chi_{11}\chi^+_{12}
+y_{11}\chi_{22}\chi^+_{12} = 0, \nonumber \\
&y_{11}y^-_{12}y_{22}
+y_{22}\chi_{11}\chi^-_{12}
-y^-_{12}\chi_{11}\chi_{22}
-y_{11}\chi^-_{12}\chi_{22} = 0.
\end{align}
where $(x^-_{12},y^-_{12}) \equiv (\wp(u_{12}),\wp'(u_{12}))$, $(x^+_{12},y^+_{12}) \equiv (\wp(v_{12}),\wp'(v_{12}))$, $(x_{11},y_{11}) \equiv (\wp(z_1),\wp'(z_1))$ and $(x_{22},y_{22}) \equiv (\wp(z_{2}),\wp'(z_{2}))$.

We observe that
\begin{equation}
    u_{12}+v_{12} = z_1, \qquad   v_{12} - u_{12} = z_2.
\end{equation}
Denoting by $\mathcal P_1$ and $\mathcal P_2$ the polynomial expressions on the left-hand sides of \eqref{eq:baeusppol}, we apply \eqref{eq:xadditionformula} and \eqref{eq:yadditionformula} for $x_{ii},\,y_{ii}$, $i=1,2$, and express $y_{ij}^2$ via the Weierstrass equations \eqref{eq:wei}. We obtain
\begin{align}
&\mathcal P_1 = \frac{y_{12}^+\,\mathcal{H}(x_{12}^+,x_{12}^-)}{16(x_{12}^- - x_{12}^+)^3} = 0, \nonumber \\[6pt]
&\mathcal P_2 = \frac{y_{12}^-\,\mathcal{H}(x_{12}^-,x_{12}^+)}{16(x_{12}^- - x_{12}^+)^3} = 0.
\end{align}
with 
\begin{align}
& \mathcal{H}(x_{12}^-,x_{12}^+)= \Big[
g_2^3
-8g_2\Big(
(g_3+q^2)x_{12}^-
\nonumber \\
&+(g_3+3q^2+2mqx_{12}^-+2(x_{12}^-)^3)x_{12}^+
-2(m^2-3x_{12}^-)x_{12}^-(x_{12}^+)^2
+2x_{12}^-(x_{12}^+)^3
\Big)
\nonumber\\
&
+16\Big(
-(g_3+q^2)(2g_3+(x_{12}^-)^3)
+\big[2g_3mq+3g_3m^2x_{12}^-+3(-3g_3+q^2)(x_{12}^-)^2
\nonumber\\
&
-2mq(x_{12}^-)^3\big]x_{12}^+
+\big[g_3(m^2-9x_{12}^-)
+x_{12}^-(3q^2+6mqx_{12}^--m^2(x_{12}^-)^2)\big](x_{12}^+)^2
\nonumber\\
&
+\big[-g_3+3q^2+6mqx_{12}^-+(x_{12}^-)^2(3m^2+4x_{12}^-)\big](x_{12}^+)^3
\Big)
\nonumber\\
&
+g_2^2\Big(
2mq+m^2(x_{12}^-+x_{12}^+)
-4\big[(x_{12}^-)^2+3x_{12}^-x_{12}^++(x_{12}^+)^2\big]
\Big)\Big].
\end{align}
Notice that $x_{12}^+ - x_{12}^-=0$ requires $u_{12} = \pm v_{12}$. This lies outside the domain of validity of our final equations, as we implicitly assumed all the variables to be distinct to apply the addition formulas \eqref{eq:xadditionformula} and \eqref{eq:yadditionformula}. This case then needs to be treated separately. Notice however that $u_{12} = \pm v_{12}$ implies $2u_2 = 0$, $2u_1 = 0$ respectively. Hence, both cases imply
\begin{equation}
    u_i \in \left\{0,\frac{1}{2},\frac{\tau}{2},\frac{1+\tau}{2}\right\}.
\end{equation}
Such solutions are Weyl-fixed under the action of the Weyl group of $\mathfrak{usp}(4)$, $\mathcal{W} = (\mathbb Z_2 \times \mathbb Z_2) \rtimes S_2$, as $u_i\to-u_i$, hence these solutions do not contribute to the index and can be discarded.

Our final polynomial equations, after clearing the non-zero denominators, are then:
\begin{align}
&y_{12}^+\,\mathcal{H}(x_{12}^+,x_{12}^-)=0,
\nonumber \\[6pt]
&y_{12}^-\,\mathcal{H}(x_{12}^-,x_{12}^+) = 0.
\end{align}

\paragraph{Solutions}
There are three distinct branches of solutions:
\begin{enumerate}
    \item $ y_{12}^- = y_{12}^+  = 0$. These conditions require
    \begin{equation}
        u_{12} \in\left\{\frac{1}{2},\frac{\tau}{2},\frac{1+\tau}{2}\right\}, \quad v_{12} \in\left\{\frac{1}{2},\frac{\tau}{2},\frac{1+\tau}{2}\right\},
    \end{equation}
    namely, they define two independent sets of 2-torsion points, the half-periods of the torus.
    Because we work in the open subset $x_{12}^{+}\neq x_{12}^-$, the solutions of this branch are just the six off-diagonal pairs of 2-torsion points. Because under the Weyl group action $u_2\to -u_2$ $u_{12}\leftrightarrow v_{12}$, quotienting by the Weyl group we thus have three orbits of two elements each. These are the only \emph{physical}, distinct vacua in this branch. They correspond to the three \emph{fully-rational} solutions described in \cite{MARIOFazzi:2026fao} for $\mathfrak{usp}(4)$. 
    \item $y_{12}^- = \mathcal{H}(x_{12}^{+},x_{12}^-) =0$ or $y_{12}^+ = \mathcal{H}(x_{12}^{-},x_{12}^+) =0$. These two branches are equivalent upon the action of the Weyl group, so they will produce Weyl-equivalent vacua. Then, we just focus on the first case.

    The condition $y_{12}^{-}=0$ forces again $u_{12} = \omega_i$, with $\omega_{i=1,2,3}$ the three possible half-periods.
    Then, setting $e_i=\wp(\omega_i)$, we are left with the cubic equation $\mathcal{H}(x_{12}^{+},e_i) = 0$, which can be solved exactly, although for generic parameters the expression is not particularly insightful. For generic parameters we thus have three distinct solutions for each $x_{12}^- = e_i$. All in all, we obtain nine distinct \emph{physical} vacua from this branch. These correspond to the nine \emph{half-rational} solutions described in \cite{MARIOFazzi:2026fao}.

    \item $\mathcal{H} (x_{12}^-,x_{12}^+) = \mathcal{H} (x_{12}^+,x_{12}^-) =0.$ These two equations in two variables can be solved analytically by standard methods by computing the resultant of the system in $x_{12}^{-}$
\begin{align}
&\mathrm{Res}_{x_{12}^-}
\left(
\mathcal{H}(x_{12}^-,x_{12}^+),
\mathcal{H}(x_{12}^+,x_{12}^-)
\right)
\nonumber\\
& =
2^{16}(g_3m^3-g_2m^2q+4q^3)\,
P_6(x_{12}^+)\,
\mathcal{H}(x_{12}^+,x_{12}^+)
\nonumber\\
& \phantom{=\,\,\,}\cdot
\big[
4(x_{12}^+)^3-g_2x_{12}^+-g_3
-(mx_{12}^++q)^2
\big]^2,
\end{align} 
with 
\begin{align}
P_6(x_{12}^+)={}&
64(g_3m^3-g_2m^2q+4q^3)(x_{12}^+)^6
\nonumber\\
&+32m(g_2^2m^2-36g_3mq+12g_2q^2)(x_{12}^+)^5
\nonumber\\
&+16(7g_2g_3m^3-9g_2^2m^2q+72g_3mq^2
+4g_2q^3)(x_{12}^+)^4
\nonumber\\
&-16\big[
3g_2^3m^3+4g_2g_3m^2q+4g_2^2mq^2
-8g_3(11g_3m^3+8q^3)
\big](x_{12}^+)^3
\nonumber\\
&-4\big[
g_2^2g_3m^3+(23g_2^3-720g_3^2)m^2q
+96g_2g_3mq^2-28g_2^2q^3
\big](x_{12}^+)^2
\nonumber\\
&+2\big[
g_2(g_2^3-32g_3^2)m^3+12g_2^2g_3m^2q
\nonumber\\
&\qquad
+4(-13g_2^3+288g_3^2)mq^2
+64g_2g_3q^3
\big]x_{12}^+
\nonumber\\
&+g_3(g_2^3-32g_3^2)m^3
+g_2(g_2^3-16g_3^2)m^2q
\nonumber\\
&-8g_2^2g_3mq^2
-4(9g_2^3-256g_3^2)q^3.
\end{align}

The solutions of the system can be obtained by studying the zeros of the three factors individually. However, we can further simplify the analysis. Indeed, notice that the squared cubic factor is precisely $\left((y_{12}^+)^2-(\chi_{12}^+)^2\right)^2$. This equation is simply the condition for the vanishing of the denominator of the original equation. The roots of this factor are therefore excluded, as it is a spurious factor introduced upon removing the denominators. Similarly, notice that the factor $\mathcal{H}(x_{12}^+,x_{12}^{+}) = 0$ implies that its solutions lie on the diagonal $x_{12}^-=x_{12}^{+}$. We already discussed how these solutions are all Weyl-fixed and must be discarded.

We are left with the analysis of $P_6(x_{12}^+)$ which is a sextic. One can solve numerically for the six roots of this polynomial, $\hat x_{12}^+$ and then substitute back into $\mathcal{H}(x_{12}^{-},\hat x_{12}^+) = \mathcal{H}(\hat{x}_{12}^{+}, x_{12}^-)=0$ to find $x_{12}^{-}$. One readily discovers that the six solutions are divided into three orbits, with the two elements related by a Weyl transformation.
Again, they correspond to the three \emph{1-pinned} solutions of \cite{MARIOFazzi:2026fao}.
\end{enumerate}

We report for completeness the results found by solving these equations numerically.

\begin{table}[h]
\centering
\begin{tabular}{|c|c|c|}
\hline
Vacuum & $u_1$ & $u_2$ \\
\hline
1 & $0.375076555+0.785147752\tau$ & $0.875076555+0.785147752\tau$ \\
2 & $0.377803758+0.180138147\tau$ & $0.877803758+0.180138147\tau$ \\
3 & $0.327354503+0.004263011\tau$ & $0.827354503+0.004263011\tau$ \\
4 & $0.002168057+0.174878845\tau$ & $0.002168057+0.674878845\tau$ \\
5 & $0.236471497+0.352767873\tau$ & $0.236471497+0.852767873\tau$ \\
6 & $0.194620089+0.381472119\tau$ & $0.194620089+0.881472119\tau$ \\
7 & $0.497475229+0.389877714\tau$ & $0.997475229+0.889877714\tau$ \\
8 & $0.395443188+0.353034503\tau$ & $0.895443188+0.853034503\tau$ \\
9 & $0.304698491+0.176146834\tau$ & $0.804698491+0.676146834\tau$ \\
\hline
10 & $\frac{1}{4}+\frac{3}{4}\tau$ & $0.057270367+0.869526009\tau$ \\
11 & $\frac{3}{4}\tau$ & $0.223705819+0.859920113\tau$ \\
12 & $\frac{1}{4}$ & $0.134065083+0.802633298\tau$ \\
\hline
\end{tabular}
\caption{Bethe vacua of $\mathfrak{usp}(4)$ theory obtained
from 2. and 3., and the corresponding
values of the holonomies $u_1$ and $u_2$ in the fundamental
cell $1,\tau$, for $\tau=1.82i$, $\Delta_1=0.421+0.411i$,
and $\Delta_2=0.34+0.33i$. The first nine vacua are obtained
from 2., while the last three are obtained from 3.}
\label{tab:usp4-holonomies}
\end{table}

\section{Other models}
In this section, we investigate more generally the connection between Bethe equations and the integrable systems associated with the Seiberg--Witten curve of the theory, by studying further $\mathcal{N} = 2$ examples. 
\label{sec:othermodels}
\subsection{\texorpdfstring{$\mathbb{C}^2/\mathbb{Z}_2$}{}}
\label{sec:C2/Z2}
\begin{figure}[ht]
\centering
\begin{tikzpicture}[thick,>=stealth]
  \node[circle,draw,minimum size=9mm] (n1) at (0,0)   {$2$};
  \node[circle,draw,minimum size=9mm] (n2) at (3.4,0) {$2$};
  \draw[->>] (n1) to[out=35,in=180] (1.9,0.6);
  \draw      (1.7,0.6) to[out=0,in=145] (n2);
  \node[above] at (1.7,0.6) {$A_1, A_2$};
  \draw[->>] (n2) to[out=-145,in=0] (1.5,-0.6);
  \draw      (1.7,-0.6) to[out=180,in=-35] (n1);
  \node[below] at (1.7,-0.6) {$B_1, B_2$};
  \draw[->] (n1) to[out=145,in=215,looseness=7] node[left]  {$\Phi_1$} (n1);
  \draw[->] (n2) to[out=35,in=-35,looseness=7]  node[right] {$\Phi_2$} (n2);
\end{tikzpicture}
\caption{Quiver of the $\mathbb{C}^2/\mathbb{Z}_2$ theory with gauge group $\mathrm{SU}(2)\times \mathrm{SU}(2)$ in $\mathcal{N}=1$ notation.}
\label{fig:quiverC2Z2}
\end{figure}
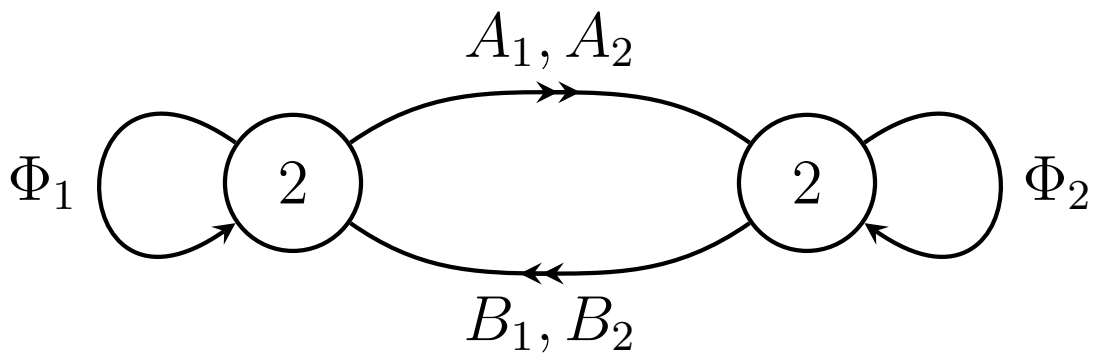
The theory is a representative of an infinite class of $\mathcal{N}=2$ models, labeled by two integers $(N,k)$, known as elliptic or necklace models. They are characterized by a necklace-shaped quiver of $k$ nodes with an $\mathrm{SU}(N)$ gauge group at each node, and hypermultiplets connecting adjacent nodes. The full gauge group is $\mathrm{SU}(N)^k\times \mathrm{U}(1)/\mathbb{Z}_N$. They can be realized in type IIB string theory as the worldvolume theory of a stack of $N$ D3-branes probing an elliptic $\mathbb{C}^2/\mathbb Z_k \times \mathbb{C}$ singularity \cite{Douglas:1996sw}, and holographically describe string theory on an $\mathrm{AdS}_5 \times S^5/\mathbb Z_k$ background \cite{Kachru:1998ys}. Equivalently, they are realized as orbifolds of $\mathrm{SU}(N)$ $\mathcal{N} = 4$ SYM and for this reason share similar properties.

We focus on the case $N=2,\, k=2$, described by the quiver in \cref{fig:quiverC2Z2}. In $\mathcal{N} = 1$ language the matter content is characterized by two $\mathcal{N} = 1$ adjoint fields, and two pairs of bifundamental fields interacting via the superpotential
\begin{equation}
	W = \mathrm{Tr}\left(a_{12}^{(1)} \Phi_{1} b_{21}^{(1)} -
	a_{12}^{(2)} \Phi_{1} b_{21}^{(2)} +
	b_{21}^{(1)}\Phi_{2} a_{12}^{(1)}  -
b_{21}^{(2)}	\Phi_{2}  a_{12}^{(2)} \right)
	\,.
\end{equation}

In what follows, it is convenient to parameterize the global symmetries of the theory by turning on a chemical potential for each field. We denote $\Delta_{12}^{(a)}$ and $\Delta_{21}^{(a)}$, with $a=1,2$, the chemical potentials associated with the bifundamentals, where the subscript denotes the orientation of the arrows from one node to another. Similarly, we denote by $\Delta^{(a)}$ the chemical potentials associated with the adjoint fields. The superpotential enforces the constraints
\begin{align}
&\Delta^{(1)}= \Delta^{(2)}\equiv\Delta, \nonumber \\ &\Delta_{12}^{(1)}+\Delta_{21}^{(1)}+\Delta = \Delta_{12}^{(2)}+\Delta_{21}^{(2)}+\Delta = 0 \,\, \mathrm{mod} \,\, \Lambda_{1,\tau}
\end{align}
Introducing the gauge holonomies $u,\, v$ for the two $\mathrm{SU}(2)$ gauge factors, the corresponding two independent Bethe equations are 
\begin{align}
\label{eq:baeneck}
		{Q}_{1} & = \prod_{a=1}^2  \frac{\theta\left(-u \pm v + \Delta_{12}^{(a)}\right)\theta\left(-u \pm v + \Delta_{21}^{(a)}\right)}{\theta\left(u \pm v + \Delta_{12}^{(a)}\right)\theta\left(u \pm v + \Delta_{21}^{(a)}\right)} \left(\frac{\theta(-2u + \Delta)}{\theta(2u + \Delta)}\right)^2 = 1 \nonumber \\
        {Q}_{2} & = \prod_{a=1}^2  \frac{\theta\left(-v \pm u + \Delta_{12}^{(a)}\right)\theta\left(-v \pm u + \Delta_{21}^{(a)}\right)}{\theta\left(v \pm u + \Delta_{12}^{(a)}\right)\theta\left(v \pm u + \Delta_{21}^{(a)}\right)} \left(\frac{\theta(-2v + \Delta)}{\theta(2v + \Delta)}\right)^2 = 1,
\end{align}
where we introduced the shorthand $\theta(x\pm y)\equiv \theta(x + y)\theta(x - y)$.

After defining 
\begin{equation}
    z\equiv v-u, \quad w \equiv v+u
\end{equation}
we can rewrite \eqref{eq:baeneck} as
\begin{align}
    Q_1 &=  \prod_{\delta} \frac{\theta(z + \delta)\theta(-w + \delta)}{\theta(-z + \delta)\theta(w + \delta)} \left(\frac{\theta(z-w + \Delta)}{\theta(w-z + \Delta)}\right)^2=1 \nonumber \\
    Q_2 &=  \prod_{\delta} \frac{\theta(-z + \delta)\theta(-w + \delta)}{\theta(z + \delta)\theta(w + \delta)} \left(\frac{\theta(-z-w + \Delta)}{\theta(w+z + \Delta)}\right)^2 = 1
\end{align}
with 
\begin{equation}
\delta = \left\{\Delta_{12}^{(a)},\Delta_{21}^{(a)}, a = 1,2\, \big\vert\,\, \Delta_{12}^{(a)}+\Delta_{21}^{(a)}=-\Delta \right\}
\end{equation}
We can manipulate the equations to obtain a more convenient set of independent BAEs, by considering the product and ratio of the original equations so as to obtain perfect squares, and, upon taking the square roots, we obtain
\begin{align}
\label{eq:baeneckfin}
 Q_+ \equiv \sqrt{Q_1 Q_2} =  \prod_{\delta} \frac{\theta(-w + \delta)}{\theta(w + \delta)} \frac{\theta(-w \pm z + \Delta)}{\theta(w \pm z + \Delta)}=\pm 1, \nonumber \\ 
 Q_-\equiv \sqrt{\frac{Q_1}{Q_2}}=  \prod_{\delta} \frac{\theta(z + \delta)}{\theta(-z + \delta)} \frac{\theta(z\pm w + \Delta)}{\theta(-z\pm w + \Delta)}=\pm 1.
\end{align}
Notice that $Q_-(z,w) = Q_+(-w,-z)$.
Of the four branches, only two are compatible with the initial equations, namely $(+,+)$ and $(-,-)$. Additionally, only the branch $(+,+)$ is relevant for the study of the superconformal index, as it is related to the primitive BAEs of the theory, borrowing the terminology of \cite{MARIOFazzi:2026fao}. Let us briefly discuss this fact. Following \cite{MARIOFazzi:2026fao}, the construction of the BAEs requires a choice of cocharacter lattice $L$ and a primitive basis
$\{v_i\}_{i=1}^{\mathrm{rk}(\mathfrak{g})}$ thereof, in terms of
which the gauge holonomies are expanded as
$u=\sum_i u^i v_i$. The Bethe operator associated with a lattice
vector $v\in L$ is given by \cite{MARIOFazzi:2026fao}
\begin{equation}
    Q_v(u)=
    (-1)^{\langle 2\rho_W,v\rangle}
    \prod_I\prod_{\rho\in\mathcal{R}_I}
    P(\langle\rho,u\rangle+\Delta_I)^{
    \langle\rho,v\rangle},
\end{equation}
where $\rho_W=\frac{1}{2}\sum_{\alpha>0}\alpha$ is the Weyl
vector, and $\mathcal{R}_I$ denotes the set of weights of the
representation of the $I$-th chiral multiplet.

The BAEs are then given by $Q_{v_i}(u)=1$.
For the simply connected gauge group, the cocharacter lattice
coincides with the coroot lattice, whose primitive generators
are the simple coroots $\alpha_i^\vee$. The original BAEs
are therefore associated with the operators
$Q_i\equiv Q_{\alpha_i^\vee}$.

For the two-node $\mathrm{SU}(2)\times \mathrm{SU}(2)$ necklace, we can instead
consider the maximal sublattice of the coweight lattice
compatible with the matter content. Denoting by
$\omega_i^\vee$ the fundamental coweights of the two gauge
factors, the integrality of the pairing between the
bifundamental weights $\pm\omega_1\pm\omega_2$ and a generic
coweight $\lambda=a\omega_1^\vee+b\omega_2^\vee$ requires
$a\equiv b\pmod{2}$. The resulting lattice is thus generated by
\begin{equation}
    \lambda_\pm=\omega_1^\vee\pm\omega_2^\vee.
\end{equation}
This lattice corresponds to the global form
$(\mathrm{SU}(2)\times \mathrm{SU}(2))/\mathbb{Z}_2^{\mathrm{diag}}$.
By construction, the Bethe operators satisfy the
multiplicative property
\begin{equation}
    Q_{av+bw}=Q_v^a Q_w^b,
    \qquad a,b\in\mathbb{Z}.
\end{equation}
Since the simple coroots can be expressed as
$\alpha_1^\vee=\lambda_++\lambda_-$ and
$\alpha_2^\vee=\lambda_+-\lambda_-$, it follows that
\begin{equation}
    Q_1=Q_+Q_-,
    \qquad
    Q_2=\frac{Q_+}{Q_-},
\end{equation}
where $Q_\pm\equiv Q_{\lambda_\pm}$. The original BAEs
$Q_1=Q_2=1$ therefore admit two sectors,
$(Q_+,Q_-)=(+1,+1)$ and $(-1,-1)$, reflecting the
$\mathbb{Z}_2$ quotient of the matter-compatible coweight
lattice by the coroot lattice.

Furthermore, since $2\rho_W=\alpha_1+\alpha_2$, we have
\begin{equation}
    \langle 2\rho_W,\lambda_+\rangle=2,
    \qquad
    \langle 2\rho_W,\lambda_-\rangle=0.
\end{equation}
The sign prefactor is thus trivial for both primitive
directions, and the primitive BAEs select the sector
\begin{equation}
    Q_+=1,\qquad Q_-=1.
\end{equation}

This branch of the BAEs contains all the physical information for the evaluation of the superconformal index. Then, we expect that this branch alone is related to a corresponding integrable system, analogously to what happens for $\mathcal{N} = 4$ SYM. 

For this reason, from now on, we will focus on the branch $(+,+)$.

Now, we could apply the methods of Section \ref{sec:generalrewriting} by inspecting the zeros and poles of these elliptic equations to recast the equations \eqref{eq:baeneckfin} in rational form. However, in this case, it is more convenient to massage these equations to obtain an expression that makes the connection of this theory with the original mother theory $\mathcal{N} = 4$ SYM more transparent.

Indeed, let us describe the geometric structure of the parameter space for this model. The two constraints 
\begin{equation}
\Delta_{12}^{(1)}+\Delta_{21}^{(1)}+\Delta^{(1)} = 0, \qquad \Delta_{12}^{(2)}+\Delta_{21}^{(2)}+\Delta^{(2)} = 0
\end{equation}
imply that the six $\Delta$-parameters living on the elliptic curve
\begin{equation}
    y^2 = 4 x^3 - g_2 x - g_3
\end{equation}
satisfy the Abel condition, similarly to \eqref{eq:alignabel}, and therefore lie on two generically distinct straight lines in $\mathbb{P}^2$ each passing through three of these points, described by the equations 
\begin{equation}
    \ell_a:y - m_ax - q_a = 0
\end{equation}
with 
\begin{equation}
    m_{a} = \frac{\wp'(\Delta_{21}^{(a)})- \wp'(\Delta_{12}^{(a)})}{\wp(\Delta_{21}^{(a)})-\wp(\Delta_{12}^{(a)})}, \quad q_{a} = \wp'(\Delta_{12}^{(a)}) -m_{a} \wp(\Delta_{12}^{(a)}).
\end{equation}
This manifestly generalizes the $\mathcal{N} =4$ SYM structure, as a consequence of the fact that this model is obtained as a $\mathbb Z_2$ orbifold of $\mathbb C^3$. Indeed, the fact that the chemical potentials have to lie, in triples, on lines intersecting the elliptic curve comes from the fact that the relations among them arise from \textit{cubic} monomials of the superpotential.  Leveraging the standard argument of \cite{Douglas:1996sw}, for each orbifold of $\mathbb C^3$, the probe theory living on a stack of fractional branes can contain only cubic terms. Indeed, all the superpotential monomials of a $\mathbb C^3$ orbifold theory can be obtained by projecting out appropriate fields of the $\mathcal N = 4$ theory, which has a cubic superpotential.

The further constraint $\Delta^{(1)} = \Delta^{(2)}$ implies that the two lines $\ell_1, \ell_2$ intersect at the common point $(x_\Delta,y_\Delta) = (\wp(\Delta),\wp'(\Delta))$, and thus we can write
\begin{equation}
\label{eq:qparamneck}
    q_1 = y_\Delta - m_1 x_\Delta, \qquad q_2 = y_\Delta - m_2 x_\Delta,
\end{equation}
and we are left with three independent parameters $m_1,\, m_2, \Delta$, compatible with the fact that we have only three independent $\Delta$-parameters in the original theory parameterizing the global symmetries \footnote{Notice that the geometric structure on the $\Delta$-parameters just described can be trivially extended to the general case for the necklace $(N,k)$, where we are left with $k+1$ independent parameters.}.  

In light of this, we would like to manipulate 
\begin{equation}
    \mathcal A \equiv \frac{\theta_1(-w\pm z + \Delta)}{\theta_1(w\pm z+\Delta)}, \qquad \mathcal B \equiv \frac{\theta_1(z\pm w+\Delta)}{\theta_1(-z\pm w+\Delta)} = \mathcal A\rvert_{z\leftrightarrow -w},
\end{equation}
in \eqref{eq:baeneckfin} so as to make this structure manifest.

Notice that the Jacobi $\theta_1$ functions satisfy the following identity \footnote{This is an immediate consequence of the addition formula for the Weierstrass $\sigma$-function 
\begin{equation}
\sigma(z) = \mathrm{e}^{\zeta\left(\frac{1}{2}\right) z^2}\frac{\theta_1(z;\tau)}{\theta_1'(0)}, \quad\zeta\left(\frac{1}{2}\right) = \frac{\pi^2}{6}E_2(\tau),
\end{equation}
where $E_2(\tau)$ is the weight-two Eisenstein series.}

\begin{equation}
\label{eq:thetaidentityaffinea1}
\frac{\theta_1(x+a)\theta_1(x-a)}{\theta_1(x)^2\theta_1(a)^2}=\frac{\wp(a)-\wp(x)}{\theta'_1(0)^2},
\end{equation}

Then, we obtain
\begin{equation}
    \mathcal A = \frac{\wp(z)-\wp(-w + \Delta)}{\wp(z)-\wp(w + \Delta)} \left[\frac{\theta_1(-w+\Delta)}{\theta_1(w+\Delta)}\right]^2, \quad \mathcal B =  \mathcal A\rvert_{z\leftrightarrow -w}.
\end{equation}
We can now rewrite \eqref{eq:baeneckfin} employing \eqref{eq:impeqN=4} and applying the addition formula to $\wp(\pm w+\Delta),\, \wp(\pm z+\Delta)$ we obtain
\begin{equation}
\label{eq:baeneckpol}
      Q_+ =\frac{\ell_{1}(x_1,y_1)\ell_{2}(x_1,y_1)}{\ell_{1}(x_1,-y_1)\ell_{2}(x_1,-y_1)}\frac{x_{\Delta }-\frac{\left(y_1+y_{\Delta}\right){}^2}{4 \left(x_1-x_{\Delta
   }\right){}^2}+x_1+x_2}{x_{\Delta }-\frac{\left(y_1-y_{\Delta }\right){}^2}{4 \left(x_1-x_{\Delta
   }\right){}^2}+x_1+x_2} = 1, \quad Q_- = Q_+\big \vert_{(x_1,y_1)\leftrightarrow (x_2,-y_2)} = 1,
\end{equation}
where \begin{equation}
\label{eq:x1y1x2y2def}
    (x_1,y_1) = (\wp(w),\wp'(w)), \qquad (x_2,y_2) = (\wp(z),\wp'(z))
\end{equation}
and $q_1, q_2$ expressed as in \eqref{eq:qparamneck}. The two-factor structure of this equation is particularly suggestive of the underlying orbifold construction. Indeed, the first factor captures the doubling of the $\mathcal{N}=4$ SYM theory, reproducing the equations of two decoupled copies on the enlarged parameter space described above, while the second factor encodes the coupling between the two sectors induced by the orbifolding procedure, intertwining $Q_+$ and $Q_-$.

The associated polynomial equations are, employing the Weierstrass equation for  $y_i^2,\,y_\Delta^2$, 
\begin{align}
&y_1\, h(x_1,x_2) = 0, \nonumber \\
&y_2\,h(x_1,x_2) = 0,
\end{align}
with
\begin{equation}
h(x_1,x_2)\equiv(m_1+m_2)\bigl(g_2-8x_\Delta^2+4x_1x_2-4x_\Delta(x_1+x_2)\bigr)
  +2\bigl(m_1m_2+4(x_\Delta+x_1+x_2)\bigr)y_\Delta,
\end{equation}
which hold for $x_{i=1,2} \neq x_\Delta$ where the addition formula \eqref{eq:xadditionformula} applies. Similarly, the rational equations were well defined for $w\to0,z\to0$, for which $x_1\to\infty,\,x_2\to\infty$, which means our polynomial equations hold just on an affine chart of $(\mathbb P^2)^2$. All these cases must then be studied separately with the equations in the other charts reconstructed using the transition functions of $(\mathbb P^2)^2$. From now on, we focus on such an affine chart.  
\paragraph{Solutions}
There are two distinct branches of solutions:
\begin{itemize}
    \item $y_1 = y_2 = 0$. This condition describes two sets of independent 2-torsion points. Including the points at infinity $x_1,x_2\to \infty$, the solutions in $z,w$ variables are
    \begin{equation}
        z = \left\{0,\frac{1}{2},\frac{\tau}{2},\frac{1+\tau}{2}\right\},\quad w = \left\{0,\frac{1}{2},\frac{\tau}{2},\frac{1+\tau}{2}\right\}.
    \end{equation}
    Then, there are in principle 16 distinct solutions for the holonomies $(z,w)$. Of these, the 12 off-diagonal combinations are not fixed by the full Weyl group $\mathcal{W}(\mathrm{SU}(2) \times \mathrm{SU}(2)) = S_2 \times S_2$. They can be organized into six distinct orbits under the action of the Weyl group, reproducing the discrete family of solutions studied in \cite{Amariti:2026pen}.
    \item $h(x_1,x_2) = 0$. When this condition holds the system \eqref{eq:baeneckpol} degenerates. This branch describes a one-dimensional set of solutions.
    To have a proper description of the curve we must remember to include the Weierstrass equations. The full system is the following:
    \begin{align}
    \label{eq:curveneck}
        &h(x_1,x_2) = 0 \nonumber \\
        &y^2_1 - 4x_1^3+g_2 x_1 + g_3 = 0 \nonumber \\
        &y^2_2 - 4x_2^3+g_2 x_2 + g_3 = 0
    \end{align}
    The curve described by $h(x_1,x_2) = 0$ is a quadric in the plane $(x_1,x_2)$. As a consequence, it admits a rational parametrization $\iota: \mathbb C \dashrightarrow \mathbb C^2$ which expresses $x_1,x_2$ in terms of $t \in \mathbb C$.\footnote{This is nothing but the standard Veronese embedding of $\mathbb P^1$ into $\mathbb P^2$. Indeed, all smooth degree two curves of $\mathbb P^2$ can be parametrized using $\mathbb P^1$ by first putting the curve in the form $a b = c^2$, with $[a:b:c] \in \mathbb P^2$, and then expressing $a= x_1^2, b = x_2^2, c = x_1 x_2$, with $[x_1:x_2] \in \mathbb P^1$. 
    } 
    First, we put the curve $h = 0$, which is a conic in $\mathbb P^2$, in the standard form defining\footnote{We note that such variables make evident the $\mathbb Z_2$ symmetry of the quiver \Cref{fig:quiverC2Z2}, reflecting it with respect to the vertical axis.} 
    $x_1 \equiv \xi + \zeta,\quad x_2 \equiv \xi - \zeta, \quad \mu \equiv m_1 + m_2,\quad \nu \equiv m_1 - m_2$
\begin{equation}
  h(\xi,\zeta) = 4\mu\left[\left(\xi - x_\Delta + \frac{2y_\Delta}{\mu}\right)^2 - \zeta^2 - c^2\right],
\end{equation}
with 
\begin{equation}
   c^2 \equiv 3x_\Delta^2 - \frac{g_2}{4} - \frac{y_\Delta}{8\mu}\left(48\,x_\Delta + \mu^2 - \nu^2\right) + \frac{4y_\Delta^2}{\mu^2},
\end{equation}
Then, the conic is parametrized by the coordinate $t\in \mathbb P^1$
\begin{equation}
\label{eq:paramc2z2}
   \xi = x_\Delta - \frac{2y_\Delta}{\mu} + c\,\frac{1+t^2}{1-t^2},
\qquad
\zeta = c\,\frac{2t}{1-t^2},
\end{equation}
and the remaining equations \eqref{eq:curveneck} become
\begin{align}
\label{eq:weiwei}
y_1^2
&= 4\left(x_\Delta-\frac{2y_\Delta}{\mu}+c\,\frac{1+t}{1-t}\right)^3
   - g_2\left(x_\Delta-\frac{2y_\Delta}{\mu}+c\,\frac{1+t}{1-t}\right) - g_3,
   \nonumber \\
y_2^2
&= 4\left(x_\Delta-\frac{2y_\Delta}{\mu}+c\,\frac{1-t}{1+t}\right)^3
   - g_2\left(x_\Delta-\frac{2y_\Delta}{\mu}+c\,\frac{1-t}{1+t}\right) - g_3.
\end{align}
\end{itemize}
\paragraph{Analysis of the curve:}
For generic $t\in\mathbb P^1$ there are four distinct possible pairs of points. Defining $P_1=(x_1,y_1), P_2=(x_2,y_2)$, the four points at a given $t$ are simply associated with the possible roots $\pm y_i$, and are the pairs $\{(P_1,P_2),(P_1,\bar{P}_2), (\bar{P}_1,P_2),(\bar P_1,\bar{P}_2)\}$, with $\bar{P}_i = (x_i,-y_i)$. Then, the curve can be described as a degree four cover of $\mathbb P^1$. One can easily compute the ramification points and, via the Riemann--Hurwitz theorem, the genus: indeed, branch points occur at values of $t$ for which $y_i=-y_i$, giving generically three solutions for each $i$, or at $t=\pm1$, corresponding to the poles of $x_1(t)$ and $x_2(t)$, respectively, and hence to the identity points of the corresponding elliptic curves. Then, we have eight branching points, and consequently 16 ramification points. Over each of these eight branch points, the four sheets collide pairwise, giving two ramification points of index two. For instance, at a zero $t^*$ of the right-hand side of the first equation in \eqref{eq:weiwei}, we have
\begin{equation}
    \{(\left(x_1,\pm y_1),(x_2,\pm y_2)\right)\} \rightarrow \{\left((x_1,0),(x_2,\pm y_2)\right)\}.
\end{equation}

By the Riemann--Hurwitz formula, with degree $d=4$, base genus $g'=0$ and ramification indices $r_\ell=2$, we get
\begin{equation}
    2g - 2 = d(2g'-2) + \sum_{\ell = 1}^{16} (r_\ell-1)  \implies g = 5. 
\end{equation}
From \eqref{eq:paramc2z2} we see that the two generators of the Weyl group $\mathcal{W}=S_2 \times S_2$, which acts by exchanging $P_1,\, P_2$ as $P_1 \leftrightarrow P_2$ or $P_1 \leftrightarrow \bar P_2$ respectively, each send $t\to -t$ individually.   The stabilizer of  $t \in \mathbb P^1$, the coordinate over which we are fibering the curve, is then the combined action of the two which sends $(P_1,P_2)\to (\bar P_1,\bar P_2)$, while $t$ is fixed. The four pairs organize into \textit{two} distinct orbits under $\mathrm{Stab}_\mathcal{W}(t)$ $\{(P_1,P_2),(\bar P_1, \bar P_2)\}$ and $\{(P_1,\bar P_2),(\bar P_1, P_2)\}$, hinting at two potential distinct continuous solutions. However, for generic parameters this turns out not to be the case. The irreducible components are classified by the monodromy orbits as discussed in \ref{sec:symBAE}. We can easily show that for generic parameters there is a single monodromy orbit connecting the two distinct Weyl orbits. Indeed, we have two classes of branching points: the ones arising from the first equation in \eqref{eq:weiwei}, $B_1=\{1,b_1,b_2,b_3\}$ with $b_i$ the three zeros of the cubic, and those arising from the second, which are simply $B_2=-B_1$. A loop around a point in $B_1\setminus B_2$ (respectively, in $B_2\setminus B_1$) swaps $y_1\leftrightarrow -y_1$ (respectively, $y_2\leftrightarrow -y_2$). If $B_1\neq B_2$, both sets are non-empty, and the corresponding loops connect the two Weyl orbits into a single monodromy orbit. For instance, starting from $(P_1,P_2)$, we get 
\begin{equation}
\label{eq:loopc2modz2}
    (P_1,P_2) \xrightarrow{B_1} (\bar P_1,P_2)  \xrightarrow{B_2} (\bar P_1, \bar P_2) \xrightarrow{B_1}(P_1, \bar P_2)\xrightarrow{B_2}( P_1, P_2).
\end{equation}
The reason is that in this  case the symmetry $u \leftrightarrow v$ mixes with the Weyl symmetry in the monodromy group, giving a single irreducible component.
There are, however, special values of the parameters for which the curve factorizes into two distinct components. This happens by requiring $B_1 = B_2$: then a loop around a branching point simultaneously exchanges $y_{i=1,2}\leftrightarrow -y_{i=1,2}$, preserving the two distinct Weyl orbits. The condition $B_1 = B_2=-B_1$ can be satisfied in three different ways.  Since $B_1$ always contains $t=1$, then one of the three $b_i$ must be equal to $-1$. The remaining two must be opposite, namely the set $B_1$ must be of the form $B_1 = \{1,-1,b_i,-b_i\}$.  In this case, the analogue of the loop \eqref{eq:loopc2modz2} becomes 
\begin{equation}
      (P_1,P_2) \xrightarrow{B_1\circ B_2} (\bar P_1,\bar P_2)   \xrightarrow{B_1 \circ B_2}(P_1, P_2).
\end{equation}
and the orbits of the points $(P_1,P_2)$ and $(P_1,\bar P_2)$ are disjoint, signalling two irreducible components.

In principle, we should also perform the analysis for the cases $x_1=x_\Delta \implies w=\pm \Delta$. The case $x_2=x_\Delta$ is equivalent and can be obtained via Weyl symmetry. However, it is easy to see that the solutions in this case simply describe points which lie on the (closure of the) curve, which was originally defined only in the open subset $x_1 \neq x_\Delta$, and can be obtained by studying the equation $h(x_\Delta,x_2) = 0$.

\subsubsection{Relation with spin Calogero--Moser systems}
We summarize the results of our analysis. We found two classes of solutions: six isolated vacua and two distinct Weyl orbits of continuous solutions. For special values of the parameters the two orbits genuinely describe two distinct curves, while for generic parameters the two components recombine into a single curve. We now want to relate our findings with the vacua of the integrable systems known as spin Calogero--Moser systems \cite{Gibbons1984}, which are associated with the elliptic models through the Seiberg--Witten description of such theories \cite{Dorey:2001qj}. In \cite{Amariti:2026pen}, it was already observed how the isolated vacua of general necklace models are in precise correspondence with the isolated extrema of the potential of such models. The extrema of such systems describe the vacua of the massive $\mathcal{N} =1^*$ deformation of the original theory obtained by turning on masses for all the bifundamental and adjoint matter fields of the theory. From the semiclassical analysis, F-flatness modulo the $\mathrm{SL}(N, \mathbb C)^{k}$ action transforms the classification problem of the vacua of the models into a combinatorial problem, as shown in \cite{Dorey:2001qj}. The vacua are classified in terms of partitions of an ordered set of $kN$ elements:
\begin{equation}
    \begin{aligned}
        &\{1,2,...,k,1,2,...,k,......,1,...,k\} \;\longmapsto \; \{\mathcal{A}_1,...\mathcal{A}_n\}\,,
        \\
        \mathcal{A}_j &= \{i_{j-1}+1,...,i_j\}
        \,, \qquad
        \dim\mathcal{A}_j = \ell_j
        \,, \qquad 
        \sum_{j=1}^n \ell_j = k N
    \end{aligned}
\end{equation}
where each $\ell_j$ is associated with the embedding of an $\ell_j$-dimensional representation of $\mathrm{SU}(2)$ block within $\mathrm{SU}(N)^k$. The allowed partitions must satisfy the condition
\begin{equation}
\{i_1,...i_n\} \supset \{1,2,...,k\}.
\label{eq:partconst}
\end{equation}
Additionally, permutations of the subsets $\mathcal{A}_j$ produce an equivalent vacuum.

Then, the vacua can be classified as follows:
\begin{itemize}
    \item Generic partitions may leave unbroken abelian factors in the gauge group. In such a case they are associated with  massless Coulomb vacua, associated with $d\geq1$-dimensional solutions of the integrable system. 
     \item Additionally, for each divisor of $N = p q$ we can construct the partition of the form 
    \begin{equation*}
        \left\{
        \mathcal{A}_1,\dots,\mathcal{A}_1,
        \mathcal{A}_2,\dots,\mathcal{A}_2,
        \dots\dots,
        \mathcal{A}_K,\dots,\mathcal{A}_K
        \right\},
    \end{equation*}
    where each subset repeats $p$ times. The associated partition is a Higgs vacuum for a $\mathrm{SU}(q)^k$ gauge group and leaves an unbroken $\mathrm{SU}(p)^k$ gauge group. After integrating out the massive matter fields, the low-energy theory is a pure $\mathcal{N}=1$ SYM with $\mathrm{SU}(p)^k$ gauge group, which confines in $p^k$ confining vacua.  
\end{itemize}
One can show that the total number of massive vacua is $N^{k-1} \sigma_1(N)$, where $\sigma_1(N)$ is the sum-of-divisors function.

In our case $(N=2,k=2)$ we have the following partitions: $\{\{1\},\{2,1,2\}\}$, $\{\{1,2,1\},\{2\}\}$, associated with two distinct Higgs vacua, $\{\{1\},\{2\},\{1\},\{2\}\}$, associated with four confining vacua, and finally $\{\{1\},\{2\},\{1,2\}\}$, $\{\{1\},\{2,1\},\{2\}\}$ which describe two massless vacua.

Our analysis proves that the Bethe equations possess the very same structure of solutions, thus drawing a precise correspondence between Bethe equations and the corresponding integrable system arising from the Seiberg--Witten curve. We also observe that, while the continuous solutions may split into multiple irreducible components or recombine as the deformation parameters vary, the number of Weyl orbits in a generic fibre appears to be preserved. In the example at hand, this number matches the number of massless vacua of the corresponding spin Calogero--Moser system. We conjecture that this must hold in general, and that the correspondence between Bethe and spin Calogero--Moser also holds at higher rank but we leave a detailed analysis of this last fact to future work.

\subsubsection{The \texorpdfstring{$\mathrm{SU}(2) \times \mathrm{SU}(2)$}{} Conifold}
\label{sec:conifold}
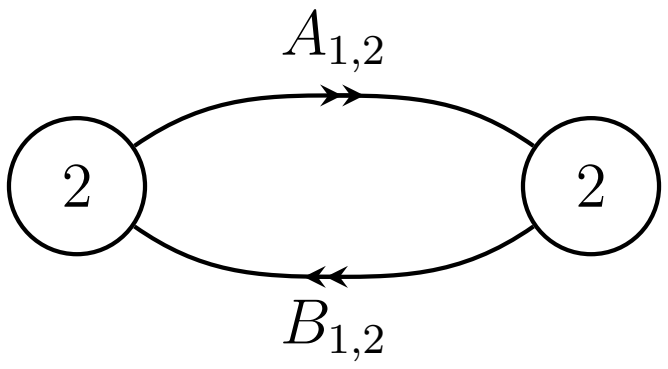
\begin{figure}[ht]
\centering
\begin{tikzpicture}[thick,>=stealth]
  \node[circle,draw,minimum size=9mm] (n1) at (0,0)   {$2$};
  \node[circle,draw,minimum size=9mm] (n2) at (3.4,0) {$2$};
  \draw[->>] (n1) to[out=35,in=180] (1.9,0.6);
  \draw      (1.7,0.6) to[out=0,in=145] (n2);
  \node[above] at (1.7,0.6) {$A_{1,2}$};
  \draw[->>] (n2) to[out=-145,in=0] (1.5,-0.6);
  \draw      (1.7,-0.6) to[out=180,in=-35] (n1);
  \node[below] at (1.7,-0.6) {$B_{1,2}$};
\end{tikzpicture}
\caption{Quiver of the conifold theory with gauge group $\mathrm{SU}(2)\times \mathrm{SU}(2)$.}
\label{fig:quiverconifold}
\end{figure}

As an aside, it is interesting to investigate with our polynomial approach the fate of the Bethe equations and their solutions upon deforming the original theory via a superpotential deformation that leads to  a new SCFT. Starting from $\mathbb C^2 / \mathbb Z_2 \times \mathbb C$ we can add the Klebanov-Witten deformation
\begin{equation}
    \label{eq:kleb}
    W = \mathrm{Tr}\, m(\Phi_1^2-\Phi_2^2)
\end{equation}
and land on the Klebanov-Witten theory \cite{Klebanov:1998hh} describing the world-volume theory of a stack of D3-branes at the tip of the conifold singularity. 

The quiver is shown in Figure~\ref{fig:quiverconifold}. After integrating out the adjoints via \eqref{eq:kleb}, the field content consists of two pairs of bifundamentals $A_{1,2}\in(\mathbf{2},\overline{\mathbf{2}})$ and $B_{1,2}\in(\overline{\mathbf{2}},\mathbf{2})$. The superpotential is
\begin{equation*}
    W=\epsilon^{ij}\epsilon^{kl}\operatorname{Tr}A_iB_kA_jB_l,
\end{equation*}
which imposes the following constraint on the chemical potentials associated with the matter fields: 
\begin{equation}
\Delta_{A_1}+\Delta_{A_2}+\Delta_{B_1}+\Delta_{B_2}=2\tau\,.
\end{equation}

Starting from \eqref{eq:baeneckfin} and integrating out the adjoints, the Bethe equations for the conifold can be written as 
\begin{align}
\label{eq:baeconiffin}
 \mathcal{Q}_1 \equiv \sqrt{Q_1 Q_2} =  \prod_{\delta} \frac{\theta(-w + \delta)}{\theta(w + \delta)} = 1, \qquad 
 \mathcal{Q}_2\equiv \sqrt{\frac{Q_1}{Q_2}}=  \prod_{\delta} \frac{\theta(z + \delta)}{\theta(-z + \delta)} =1,
\end{align}
with $(\delta_1,\delta_2,\delta_3,\delta_4)=(\Delta_{A_1},\Delta_{A_2},\Delta_{B_1},-\Delta_{A_1}-\Delta_{A_2}-\Delta_{B_1})$ and $\delta$ running over these four parameters, and where again we choose the branch $(+,+)$ of equations after taking the square roots by the same argument as in the previous section. We can readily obtain a rational description for these BAEs by introducing two extra parameters $\delta_{5,6} = \pm(\Delta_{A_1}+\Delta_{B_1})$ such that 
\begin{equation}
    \delta_1 + \delta_3+\delta_6 = 0, \quad \delta_2+\delta_4+\delta_5 = 0.
\end{equation}
Analogously to the previous section, we define the lines $\ell_1 = y-m_1 x + q_1$, $\ell_2 = y-m_2 x + q_2$, with $q_1=m_1\wp(\delta_6)-\wp'(\delta_6)$, $q_2=m_2\wp(\delta_5)-\wp'(\delta_5)$ and 
\begin{equation}
    m_1 = \frac{\wp'(\delta_6)-\wp'(\delta_1)}{\wp(\delta_6)-\wp(\delta_1)}, \qquad m_2 = \frac{\wp'(\delta_5)-\wp'(\delta_4)}{\wp(\delta_5)-\wp(\delta_4)}.
\end{equation}
Then, we can employ the standard identity obtained for $\mathcal{N} = 4$ SYM, by multiplying and dividing by the appropriate ratio of $\theta$ functions so as to introduce these two terms in the BAEs, and we obtain the final equations
\begin{equation}
    y_1 = 0 , \quad y_2 = 0,
\end{equation}
to which we must add the points at infinity, which in the $w,z$ language are simply $w,z=0$. Then, we see that the massive deformation neatly "lifted" the continuous branch, leaving only the six isolated "massive" solutions of the original necklace model. This result is in perfect agreement with the results of \cite{Amariti:2025vjd}, and has the advantage of avoiding the introduction of spurious branches of non-contributing solutions.

\subsection{\texorpdfstring{$\mathcal{N} = 2$ $\mathrm{SU}(2)$ SQCD with $N_f=4$}{}}
\label{sec:sqcd}

\begin{figure}[ht]
\centering
\begin{tikzpicture}
  \node[gauge]  (g) at (0,0)   {$2$};
  \node[flavor] (f) at (3.4,0) {$4$};
  \draw[field] (g) to[bend left=25] node[above] {$q_f$} (f);
  \draw[field] (f) to[bend left=25] node[below] {$\tilde q_f$} (g);
  \draw[field] (g) to[out=145, in=215, looseness=7] node[left] {$\Phi$} (g);
\end{tikzpicture}
\caption{Quiver of $\mathcal{N}=2$ $\mathrm{SU}(2)$ with $N_f=4$, in $\mathcal{N}=1$ notation. The square node denotes the $U(4)$ flavour symmetry manifest in this description, which is enhanced to $SO(8)$.}
\label{fig:quiverSU2Nf4}
\end{figure}
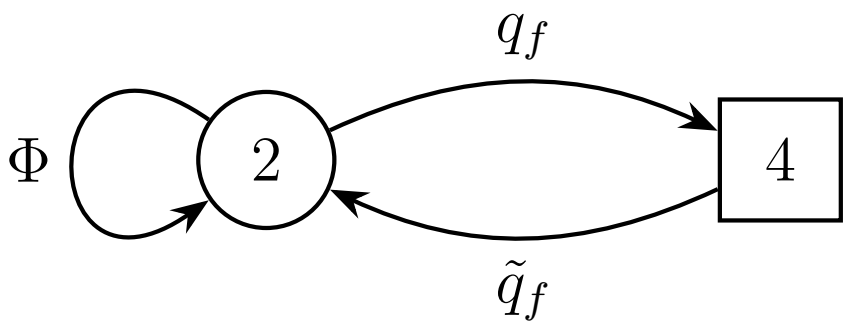
In this section, we consider 4d $\mathcal{N} = 2$ SQCD with four flavors and gauge group $\mathrm{SU}(2)$, described by the quiver in \cref{fig:quiverSU2Nf4}. In $\mathcal{N} = 1$ language the matter content consists of one adjoint field $\Phi$ from the $\mathcal{N} = 2$ vector multiplet, and eight $\mathrm{SU}(2)$ fundamentals arising from the four hypermultiplets $\Xi_i=(q_i,\tilde q_i)$,  interacting via the $\mathcal{N} = 2$ superpotential
\begin{equation}
    W = \sum_{i=1}^{4} \mathrm{Tr}\,\tilde q_i \Phi q_i .
\end{equation}
The manifest global symmetry group of the theory is $\mathrm{U}(4) \times \mathrm{SU}(2) \times \mathrm{U}(1)_r$, which is actually enhanced to $\mathrm{SO}(8)\times \mathrm{SU}(2) \times \mathrm{U}(1)_r$.

We parameterize the global symmetries by turning on a chemical potential for each field, subject to the following superpotential constraints 
\begin{equation}
\label{eq:constrsqcd}
    \Delta_\Phi + \Delta_{q_i}+\Delta_{\tilde{q}_i} = 2\tau \qquad i=1,...,\,4.
\end{equation}
The Bethe equation of the theory is 
\begin{equation}
Q_1=\left[\frac{P(2u+\Delta_\Phi)}{P(-2u+\Delta_\Phi)}\right]^2\prod_{i=1}^{4}\frac{P(u+\Delta_{q_i})\,P(u+\Delta_{\tilde q_i})}{P(-u+\Delta_{q_i})\,P(-u+\Delta_{\tilde q_i})}=1\,,
\end{equation}
with $u$ the holonomy for the $\mathrm{SU}(2)$ gauge group. By employing the constraint \eqref{eq:constrsqcd} and the quasi-periodicity of the theta functions we get
\begin{equation}
\left[
\frac{\theta(-2u+\Delta_\Phi)}
     {\theta(2u+\Delta_\Phi)}
\right]^2
\prod_{i=1}^{4}
\frac{
\theta(-u+\Delta_{q_i})\,
\theta(-u+\Delta_{\tilde q_i})
}{
\theta(u+\Delta_{q_i})\,
\theta(u + \Delta_{\tilde{q}_i})
}
=1,
\label{eq:bethesqcdsu2}
\end{equation}
where we also redefined $\Delta_{\tilde{q}_i} \equiv -\Delta_\Phi - \Delta_{q_i}$.
We can now recast our elliptic BAO in \eqref{eq:bethesqcdsu2} in terms of a rational function of $(x,y) = (\wp(u),\wp'(u))$.
Following the procedure of \cref{sec:generalrewriting}, the zeros and poles of \eqref{eq:bethesqcdsu2} are
\begin{itemize}
    \item $\Phi$: zeros of order two at $u =  \tfrac{\Delta_\Phi}{2} + e$, with $e=\{0,\tfrac{1}{2},\tfrac{\tau}{2},\tfrac{1+\tau}{2}\}$. Poles of order two at  $u =  -\tfrac{\Delta_\Phi}{2} + e$.
     \item flavors: simple zeros at $u =  \Delta_{q_i},\,  \Delta_{\tilde q_i} $. Simple poles at  $u = - \Delta_{q_i},\,  - \Delta_{\tilde q_i}$.
\end{itemize}
Then, we can construct the following elliptic function
\begin{equation}
\label{eq:betheellsqcd}
   f(u)\equiv c \,\frac{\wp'\left(-u+\tfrac{\Delta_\Phi}{2}\right)^2}{\wp'\left(u+\tfrac{\Delta_\Phi}{2}\right)^2}\prod_{i=1}^4\frac{\wp\left(u+\tfrac{\Delta_\Phi}{2}\right)-\wp\left(\Delta_{q_i}+\tfrac{\Delta_\Phi}{2}\right)}{\wp\left(-u+\tfrac{\Delta_\Phi}{2}\right)-\wp\left(\Delta_{q_i}+\tfrac{\Delta_\Phi}{2}\right)},
\end{equation}
with $c$ a constant, satisfying all the requirements. In particular, notice that the shift $\frac{\Delta_\Phi}{2}$ in the argument of $\wp(u\pm \tfrac{\Delta_\Phi}{2})$ is determined automatically, by requiring a zero of order two in $u = \tfrac{\Delta_\Phi}{2}$, so as to cancel the sixth-order pole arising from $\wp'(u-\tfrac{\Delta_\Phi}{2})^2$. By observing that $Q_1(u=0)=1$ and $f(0)=c$, we fix $c=1$. Defining
\begin{equation}
    m_i \equiv \wp\left(\Delta_{q_i}+\tfrac{\Delta_\Phi} {2}\right),
\end{equation}
and defining
\begin{equation}
    \mathcal{F}(X)= \prod_{i=1}^4\left(X -m_i\right), 
\end{equation}
the Bethe equation becomes, outside of the zero locus of the denominator,
\begin{equation}
\label{eq:polsqcd1}
   Y_-^2\mathcal{F}(X_{+}) - Y_+^2\mathcal{F}(X_{-}) = 0,
\end{equation}
with $X_{\pm}\equiv \wp( u\pm \tfrac{\Delta_{\Phi}}{2}),Y_{\pm} = \wp'( u\pm \tfrac{\Delta_{\Phi}}{2})$.
Employing the Weierstrass equation \eqref{eq:wei} to express $Y_{\pm}^2$ in terms of $X_{\pm}$, we find that \eqref{eq:polsqcd1} is a degree-seven polynomial in $X_{+},\, X_{-}$. Due to the antisymmetry under $X_{+} \leftrightarrow X_{-}$ we can factor out $X_{+}-X_{-}$ and obtain 
\begin{equation}
    (X_{+}-X_{-})\, \mathcal{Q}(X_{+},X_{-}) = 0,
\end{equation}
with $\mathcal{Q}(X_{+},X_{-})$ now a symmetric polynomial of degree six in $X_{+}, X_{-}$, thus it is a function only of the invariants $X_{+}X_{-}$ and $X_{+}+X_{-}$. Employing the addition formulas for the Weierstrass functions \eqref{eq:xadditionformula} and \eqref{eq:yadditionformula} we obtain, with $x=\wp(u)$, $x_{\Phi}=\wp\left(\frac{\Delta_\Phi}{2}\right)$
\begin{equation}
X_+ + X_-=\frac{S(x)}{h(x)},
\qquad
X_+X_-=\frac{T(x)}{h(x)},
\end{equation}
where
\begin{align}
h(x)&=(x-x_{\Phi})^2, \qquad S(x)=2x_{\Phi}x(x+x_{\Phi})-\frac{g_2}{2}(x+x_{\Phi})-g_3,\\
T(x)&=\left(x_{\Phi}x+\frac{g_2}{4}\right)^2+g_3(x+x_{\Phi}).
\end{align}

We obtain
\begin{equation}
\begin{aligned}
\label{eq:bethesqcdpol2}
\mathcal Q(x)&=4T^3-g_2T(S^2-hT)-g_3S(S^2-2hT)-a_1h\left(g_2ST+g_3(S^2-hT)\right)-\\
&a_2h\left(4T^2+g_2hT+g_3hS\right)-a_3h\left(4ST+g_3h^2\right)+a_4h\left(g_2h^2-4(S^2-hT)\right),
\end{aligned}
\end{equation}
where the coefficients $a_i$ are just functions of the parameters $m_i$, such that
\begin{equation}
    \mathcal{F}(X) = X^4 + a_1 X^3 + a_2 X^2 + a_3 X + a_4.  
\end{equation}
\paragraph{Solutions:}
\begin{itemize}
    \item The factor $X_{+}-X_{-} = 0$ implies either $\Delta_{\Phi}=0 \;\; \mathrm{mod} \mathbb Z + \tau \,\mathbb Z$ or $2u=0\;\;  \mathrm{mod} \mathbb Z + \tau \,\mathbb Z$. The first possibility is excluded for generic values of $\Delta_{\Phi}$, while the second case just gives the Weyl-fixed 2-torsion solutions $u\in\left\{0, \tfrac{1}{2}, \tfrac{\tau}{2}, \tfrac{\tau+1}{2}\right\}$.
    \item The only \emph{physical} vacua are then described by $\mathcal{Q}(x) = 0$. For generic parameters this is a sextic polynomial in $x$, with six distinct isolated solutions depending on all the parameters. 

    Then, for each solution $x^*$ of \eqref{eq:bethesqcdpol2},  we obtain two distinct solutions $\pm y(x)$ from the Weierstrass equation \eqref{eq:wei}, associated to the $\mathbb Z_2$ Weyl symmetry of the index and of the Bethe equations. In the holonomy language such solutions are simply $u^*,\, -u^*$. Hence, we have generically 12 solutions coming in equivalent pairs $\{u^*,-u^*\}$, under the Weyl group, giving identical contributions to the index. Quotienting by this Weyl action we have thus 6 \emph{physical} distinct Bethe vacua, described by our equations.
\end{itemize} 

\begin{table}[h]
\centering
\begin{tabular}{|c|c|c|}
\hline
Vacuum & $x$ & $u$ \\
\hline
1 & $6.965284757-56.232264750i$ & $0.086973651+0.073243824\tau$  \\
2 & $8.413059474-47.598019708i$ & $0.096931674+0.076944908\tau$ \\
3 & $53.467408704+18.916251123i$ & $0.134173945+0.981192485\tau$  \\
4 & $-3.374606531-0.008783025i$ & $0.234158927+0.497955480\tau$  \\
5 & $9.112375318+11.693934532i$ & $0.247146066+0.902465465\tau$  \\
6 & $4.289581019+0.833851839i$ & $0.492275572+0.857686759\tau$ \\
\hline
\end{tabular}
\caption{Bethe vacua obtained from the sextic \eqref{eq:bethesqcdpol2} and the corresponding value of the holonomies $u$ in the fundamental parallelogram generated by $1$ and $\tau$, for $\tau=0.17+1.20i$, $\Delta_\Phi=0.21+0.18i$, and $\Delta_{q_1}=1/31$, $\Delta_{q_2}=3/31$, $\Delta_{q_3}=5/31$, $\Delta_{q_4}=8/31$.}
\label{tab:sqcd-sextic-holonomies}
\end{table}

\subsubsection{\texorpdfstring{Relation with mass-deformed $\mathcal{N} = 2$ SQCD and the  $BC_1$ Inozemtsev system}{}}
In this section, we compare our results to the integrable system associated with the $\mathrm{SU}(N)$ $\mathcal{N} = 2$ SQCD with $2N$ flavors via the Seiberg--Witten analysis of the theory \cite{Seiberg:1994aj, Argyres:1996eh}. The Seiberg--Witten curve for the $N=2$ case is a branched double cover of the sphere $\mathbb P^1$, with four punctures. In \cite{Argyres:2021iws} it is shown that such curve coincides with the spectral curve of the twisted Inozemtsev $BC_1$ integrable system \cite{Inozemtsev1989}. This in turn admits an equivalent description in terms of the rational Gaudin model with four punctures, which provides a Hitchin system description of the same theory.
The latter can be formulated as an $\mathfrak{sl}(2)$
Hitchin system on a sphere with four punctures, placed
at $z=0,1,\lambda,\infty$. We want to investigate the relation between the Bethe equations and the ones governing the vacua of the massive theory, obtained from the extremization of the Inozemtsev potential in the associated integrable system. 

Starting from $\mathcal{N} = 2$ SQCD with massive quarks, we softly break supersymmetry to $\mathcal{N} = 1$ by giving mass to the adjoint field $\Phi$ via the superpotential $\delta W = \frac{\mu}{2}\Phi^2$. By studying the F-term equations, the massive vacua of the theory for a given $N$ are, semiclassically,
\begin{equation}
    \sum_{j = 0}^{N-1} (N - j)\binom{2N}{j}.
\end{equation}
We first note that massive $\mathrm{SU}(2)$ SQCD has six massive vacua. This precisely matches the isolated Bethe vacua we found, strengthening the connection between isolated solutions to the Bethe equations and massive vacua of the associated integrable system. However, we would like to make the correspondence more explicit by studying the connection between the Bethe equation \eqref{eq:bethesqcdpol2} and the extrema of the $BC_1$ system.

The twisted elliptic $BC_N$ Inozemtsev integrable system is described by the following Hamiltonian for $N$ one-dimensional particles on the elliptic curve of modular parameter $\tau$
\begin{equation}
    H = \frac{1}{2}\sum_{j=1}^{N} p_j^2 + g^2\sum_{i>j}^{N}(\wp(u_i-u_j)+\wp(u_i+u_j)) +\sum_{j=1}^N\sum_{\alpha = 0}^3 \nu_\alpha^2\, \wp(u_j + \omega_\alpha),
\end{equation}
with $\omega_{\alpha} = \{0,\tfrac{1}{2},\tfrac{\tau}{2},\tfrac{\tau+1}{2}\}$ half-periods.

The potential in the $N=1$ case is simply
\begin{equation}
\label{eq:potinoz}
    V(u) = \sum_{\alpha = 0}^3 \nu_\alpha^2\, \wp(u + \omega_\alpha).
\end{equation}

The potential \eqref{eq:potinoz} is an elliptic function with four double poles at $u = \omega_\alpha$. Recall now the Bethe operator is equivalent to \eqref{eq:betheellsqcd}, $c=1$, and defining 
\begin{equation}
    \mathscr{P}(x) = \frac{\mathcal{F}(\wp(x))}{\wp'(x)^2}
\end{equation}
the Bethe equation takes the form of a finite difference equation for $\mathscr{P}$
\begin{equation}
\label{eq:betheinosqcd}
    \mathscr{P}\left(u+\frac{\Delta_\Phi}{2}\right)-\mathscr{P}\left(u-\frac{\Delta_\Phi}{2}\right) = 0
\end{equation}
Observe that $\mathscr{P}(x)$ is even and has four double poles at the half-periods $\omega_\alpha$. By tuning $\nu_\alpha^2$ so as to match the local behavior of the expansion around each pole, we ensure that $\mathscr{P}-V$ is holomorphic on the torus, so the two functions differ only by an additive constant. In other words, $\mathscr{P}(x)$ has precisely the form of a $BC_1$ Inozemtsev potential, with coupling constants fixed by the coefficients of the poles. 

Then, dividing the finite difference equation \eqref{eq:betheinosqcd} by $\Delta_\Phi$ before taking the limit $\Delta_\Phi \to 0$, we obtain at leading order
\begin{equation}
    \mathscr{P}'(u) = 0 \iff V'(u) = 0.
\end{equation}

We would like to draw the explicit dictionary between our remaining parameters $m_i$ and the four parameters of the integrable systems associated with the masses of the hypers. To do so, it is more convenient to connect our sextic equation \eqref{eq:bethesqcdpol2} in the limit $\Delta_\Phi\to 0$ to the Hitchin Gaudin model description of the same theory.

Indeed, from the Gaudin model perspective the six vacua are controlled by the following sextic equation in $\alpha$ \cite{Bourget:2017goy}:
\begin{equation}
\begin{aligned}
&\alpha^2\Bigl[
\lambda(\alpha-1)^2
\bigl( \mathfrak{m}_\infty^2(\alpha\lambda-1)^2
+\mathfrak{m}_1^2 (\lambda-1) 
\bigr)-\mathfrak{m}_\lambda^2(\lambda-1) 
(\alpha\lambda-1)^2
\Bigr] \\
&- \mathfrak{m}_0^2(\alpha-1)^2(\alpha\lambda-1)^2=0,
\end{aligned}
\label{eq:gaudin-sextic}
\end{equation}

with $\mathfrak{m}_0,\mathfrak{m}_1,\mathfrak{m}_\lambda,\mathfrak{m}_\infty$ mass parameters related to the location of the four punctures on the sphere and associated with the masses of the four hypermultiplets, while $\lambda$ is associated with the gauge coupling of the theory.

We take the limit $\Delta_\Phi \to 0$ with $m_i$ fixed. Then, $\eqref{eq:bethesqcdpol2}$ is equivalent to
\begin{equation}
\label{eq:godoo}
\mathscr{P}'(u)=0 \iff \mathcal{F}'(x) \wp'(u)^2 -  \mathcal{F}(x) (\wp'(u)^2)' = 0,
\end{equation}
with $\wp'(u)^2 = 4x^3-g_2 x -g_3 =  4\prod_{\alpha=1}^3(x-e_\alpha)$, where $e_\alpha = \wp(\omega_\alpha)$, $\alpha=1,2,3$, are the three roots of the Weierstrass equation.

In this limit the model must reduce to the $BC_1$ model, then the sextic must also be equivalent to the sextic of a Gaudin model. The degree-six contribution in \eqref{eq:gaudin-sextic} arises from
\begin{equation}
    \lambda \mathfrak{m}_\infty^2\,
       \alpha^2(\alpha-1)^2(\lambda\alpha-1)^2,
\end{equation}
while in \eqref{eq:godoo} it arises from \footnote{We thank ChatGPT for noticing this fact.}
\begin{equation}
    4(x-e_1)^2(x-e_2)^2(x-e_3)^2.
\end{equation}
By comparing the two expressions, with $\alpha = a x + b$ and choosing, without loss of generality, $x = e_1 \iff \alpha =0$ and $x=e_2 \iff \alpha = 1$ we get
\begin{equation}
    \alpha = \frac{x-e_1}{e_2-e_1}.
\end{equation}
Lastly, from $\lambda \alpha - 1$ and $x-e_3$ we get the usual cross ratio, which depends only on $\tau$
\begin{equation}
    \lambda = \frac{e_2-e_1}{e_3-e_1}.
\end{equation}

Substituting these identities in \eqref{eq:godoo} and evaluating \eqref{eq:gaudin-sextic} at $\alpha = 0,1,\lambda^{-1}$, we get
\begin{equation}
  \frac{\mathfrak{m}_0^2}{\mathfrak{m}_\infty^2}=\frac{\mathcal F(e_1)}{r_1^2},
  \qquad
  \frac{\mathfrak{m}_\lambda^2}{\mathfrak{m}_\infty^2}=\frac{\mathcal F(e_2)}{r_2^2},
  \qquad
  \frac{\mathfrak{m}_1^2}{\mathfrak{m}_\infty^2}=\frac{\mathcal F(e_3)}{r_3^2},
  \label{eq:sqcd-gaudin-mass-dictionary}
\end{equation}
with $r_i = \prod_{j\ne i}(e_i-e_j)$.

\section{Conclusions}
\label{sec:conclusions}
In this work, we introduced a new framework to study Bethe vacua of 4d $\mathcal N = 1$ SCFTs. We have obtained the following two $N$-independent results for the $\mathcal N = 4$ case: 
\begin{enumerate}
    \item In the limit $\Delta_a \to 0$, the BAEs become exactly the CM equations. This confirms the result of \cite{Fazzi:2026wkb} for any gauge algebra $\mathfrak{g}$. Additionally, our polynomial reformulation provides a natural perspective on this limit: the BAEs can be regarded as a two-parameter nonlinear deformation of the CM equations, which emerge at a distinguished limiting locus in their parameter space. We furthermore notice that our results suggest that the conjecture of \cite{Fazzi:2026wkb} on the isolated extrema can be extended, in the case of $\mathrm{SU}(4)$, to the continuous sector of solutions.

    \item The Bethe equations can be interpreted as configurations of lines intersecting an elliptic curve $\mathbb E$. This allows us to geometrically understand the degeneration of the BAEs in the $\mathrm{SU}(3)$ case \cite{Benini:2021ano}, to visualize the degeneration of the BAEs for $\mathrm{SU}(4)$, and suggests a further rewriting of the BAEs which leverages auxiliary variables. 
\end{enumerate}

We first considered explicit examples, benchmarking our method by recovering the known results for $\mathcal N = 4$ with $\mathfrak{g} = \mathfrak{su}(2), \mathfrak{su}(3), \mathfrak{usp}(4)$.
We then analysed new examples, beyond the reach of existing techniques: 
\begin{enumerate}
    \item For the $\mathcal N =4$ $\mathrm{SU}(4)$ case, we showed, under the mild assumptions listed below \eqref{diag:Bhat}, the presence of three irreducible one-dimensional components of the space of Bethe vacua.

    \item For $\mathrm{SU}(5)$, we analytically showed the existence of a one-dimensional (possibly reducible) branch of solutions.

    \item For the $\mathbb C^2/\mathbb Z_2$ necklace quiver, with $\mathrm{SU}(2)$ gauge nodes, we recovered the known discrete solutions and analytically established the existence of an irreducible one-dimensional branch of solutions, which splits into two irreducible components at special loci in the parameter space, matching the two expected continuous branches of the corresponding spin CM integrable system. We also analysed the mass deformation of this theory leading to the conifold case and recovered the discrete Bethe vacua discovered in \cite{Amariti:2025vjd}. 

    \item We studied the Bethe vacua of the $\mathrm{SU}(2) + 4F$ $\mathcal N = 2$ theory, obtaining six Bethe vacua. This matches the six vacua of the associated SW integrable system. 

    \item Crucially, we observed that the Bethe equations for $\mathrm{SU}(2) + 4F$ SQCD can also be regarded as a deformation of the equations governing the extrema of the corresponding SW integrable system. The latter equations are recovered, as in the $\mathcal{N}=4$ case, by sending the adjoint chemical potential to zero. We strongly believe this connection between BAEs and SW systems to be a general fact, and it would be interesting to verify this in full generality, starting from the case of the necklace models.
\end{enumerate}

Let us now discuss some promising future directions arising from our results. 

First, the Bethe approach can also be exploited for non-conformal SQFTs in 4d, and it would be interesting to check whether a relation with integrable systems emerges also in this case. Indeed, at least for $\mathcal N = 2$ models, one can again associate an integrable system with such non-conformal 4d theories by exploiting the standard SW construction. 

The BAEs also govern the computation of supersymmetric indices of lower-dimensional SQFTs. It would be interesting to apply our algebro-geometric techniques to 3d SQFTs, such as the ABJM theory (see also \cite{Peng:2026udd} for recent results on the Bethe approach to the problem). In this context, it would be interesting to use our method to explicitly access the Bethe vacua, investigate whether connections with integrable systems also emerge in these cases, and explore possible relations between the geometry of the Bethe vacua and the counting of fortuitous states, recently analysed in \cite{Belin:2025hsg, Belin:2026glc}. 

Another promising direction is the study of the realization of S-duality at the level of the Bethe vacua of $\mathcal N = 4$ theories with gauge algebras $B_N$ and $C_N$, by explicitly mapping the vacua on both sides. Equivalently, it should be possible to exploit the modular properties of the Weierstrass functions to show that the corresponding Bethe equations are mapped into one another under S-duality.

Finally, it would be interesting to understand the origin of this correspondence from an M-theory perspective, as well as directly at the level of the Seiberg--Witten curve.

\section*{Acknowledgments}
We would like to thank Riccardo Argurio and Cyril Closset for  discussions. We also thank the authors of \cite{Eghrari:2026hhq} for
informing us of their work, which discusses a related polynomial approach to the resolution of Bethe Ansatz equations, and for coordinating the release of our preprints. 
The research of MDM is funded through an ARC advanced project, and further supported by IISN-Belgium (convention 4.4503.15). The work of A.Z. has been supported by ``Fondazione Angelo Della Riccia”. MDM thanks Valeria Magri for happy and insightful discussions.

\appendix

\section{Explicit solution to the BAE equations}

In this appendix we provide further details on explicit solutions to the BAE in the $\mathfrak{su}(3)$ and $\mathfrak{su}(4)$ cases. Specifically, in \Cref{subapp:A} we analyze the $\mathfrak{su}(3)$ case by giving explicit equations for its curve of solutions, recovering its genus via classical algebro-geometric arguments, and discussing the Calogero--Moser limit in this setting. Then, in  \Cref{subapp:C} we provide a detailed list of steps leading to the explicit solution of the $\mathfrak{su}(4)$ case.

\subsection{\texorpdfstring{$\mathfrak{su}(3)$}{}} \label{subapp:A}
 
 In this section, we revisit the analysis of the geometry of the solution space of the BAE in the $\mathfrak{su}(3)$ case given in \Cref{sec:su3}.  This section also serves as a proof of concept showing that our algebraic approach yields rich geometric information on the solutions and is well suited to be combined with classical algebro-geometric tools such as adjunction and the Riemann--Hurwitz formula.  Within this framework, the system of equations is much more tractable, allowing us to write out explicit equations for the space of solutions. Let us fix an elliptic curve $E \subset \mathbb{P}^2$ in Weierstrass form; that is,
\[
E = V(y^2z - 4x^3 + g_2xz^2 + g_3z^3)
\]
for a generic choice of $g_2, g_3 \in \mathbb{C}$. We denote by $\mathscr{C}$ the locus of solutions of the BAE for a generic choice of the parameters $m$ and $q$. As shown in \Cref{sec:su3}, over the open subset $U \subset \mathbb{P}^2_{x_{12}, y_{12}, z_{12}} \times \mathbb{P}^2_{x_{13}, y_{13}, z_{13}}$ where $x_{12} \neq x_{13}$, the curve $\mathscr{C}$ is defined as the vanishing locus
\[
\mathscr{C} \cap U = V\bigl(F_{m,q}|_{U},\, W_{12}|_{U},\, W_{13}|_{U}\bigr) \subset U,
\]
where $W_{ij} = y_{ij}^2z_{ij} - 4x_{ij}^3 + g_2 x_{ij}z_{ij}^2 + g_3z_{ij}^3$ is a Weierstrass equation for the point $p_{ij} = [x_{ij} : y_{ij} : z_{ij}] \in E$ and $F_{m,q}$ is given by
\[
F_{m,q} = (qz_{12} + mx_{12})y_{13} + (qz_{13} + mx_{13})y_{12}.
\]
For this reason, this system of equations may cut out an exceeding component $\mathscr{D}$ supported on the diagonal $\Delta = \{x_{12} = x_{13}\}$. A direct computation shows that this is indeed the case. More precisely, we have
\[
V\bigl(F_{m,q}, W_{12}, W_{13}\bigr) = \mathscr{C} \cup \mathscr{D} \subset \mathbb{P}^2 \times \mathbb{P}^2,
\]
where the curve $\mathscr{D}$ is isomorphic to $E$ and is contained in $\Delta$. On the other hand, on the open subset $U_z = \{z_{12} \neq 0 \neq z_{13}\} \subset \mathbb{P}^2 \times \mathbb{P}^2$, the curve $\mathscr{C}$ is defined as the vanishing locus
\begin{align*}
\mathscr{C} \cap U_z = V \bigl(&
 F_{m,q}|_{U_z},\; W_{13}|_{U_z},\; \\[2pt]
 & m(y_{12} y_{13} + g_3) - q g_2 + 4\bigl[m x_{12} x_{13}(x_{12} + x_{13}) + q\bigl(x_{12}^2 + x_{12} x_{13} + x_{13}^2\bigr)\bigr]
\bigr).
\end{align*} 

This explicit description immediately yields three additional properties: the curve $\mathscr{C}$ is smooth (via the Jacobian criterion together with an analysis of the points at infinity),  the intersection $\mathscr{C}\cap \mathscr{D}$ consists of six distinct points (by direct computation) at which the two curves meet transversely (by local analysis). As a consequence, denoting by $g_a(\mathscr{C}\cup\mathscr{D})$ the arithmetic genus of $\mathscr{C}\cup\mathscr{D}$ and by $g(\mathscr{C})$ the geometric genus of $\mathscr{C}$, we have
\[
g(\mathscr{C}) = g_a(\mathscr{C}\cup\mathscr{D}) - 6.
\]
Indeed, since $\mathscr{D} \cong E$ is an elliptic curve (so $g(\mathscr{D}) = 1$), the arithmetic genus of the nodal union $\mathscr{C}\cup\mathscr{D}$ satisfies $g_a(\mathscr{C}\cup\mathscr{D}) = g(\mathscr{C}) + g(\mathscr{D}) + |\mathscr{C}\cap\mathscr{D}| - 1 = g(\mathscr{C}) + 6$. Finally, $g_a(\mathscr{C}\cup\mathscr{D})$ can be computed via the adjunction formula
\begin{equation}\label{eq:genus}
    g_a(C) = 1 + \frac{1}{2}(C^2 + C \cdot K_S),
\end{equation} 
where $S$ is a smooth projective surface, $K_S$ is a canonical divisor of $S$, $C \subset S$ is an effective divisor, and the dot denotes the intersection pairing (see \cite{BEAUVILLE} for details). In our setting, $S = E \times E$ is an abelian surface, so $K_S = 0$, and computing $g_a(\mathscr{C}\cup\mathscr{D})$ reduces to computing the self-intersection $(\mathscr{C}\cup\mathscr{D})^2$.

By construction, the surface $S$ is embedded in $(\mathbb{P}^2)^{\times 2}$ via the line bundle $\mathscr{L} = (\mathscr{O}_{E}(3p))^{\boxtimes 2}$ for some flex  $p \in E$. Moreover, the curve $\mathscr{C}\cup\mathscr{D}$ is cut out on $S$ by a section of $\mathscr{O}_{(\mathbb{P}^2)^{\times 2}}(1,1)$ (so its divisor class lies in $|\mathscr{O}_S(1,1)|$). Notice that the linear system $|\mathscr{O}_S(1,1)|$ contains reducible members of the form $3F_1 + 3F_2$, where $F_i$ is a fiber of the canonical projection $p_i : S \to E$ for $i = 1,2$. Since $F_1^2 = F_2^2 = 0$ and $F_1 \cdot F_2 = 1$, we obtain
\[
(3F_1 + 3F_2)^2 = 9(F_1 + F_2)^2 = 18.
\]
Consequently, the adjunction formula (with $K_S = 0$) gives
\[
g_a(\mathscr{C}\cup\mathscr{D}) = 1 + \frac{1}{2}(3F_1 + 3F_2)^2 = 10,
\]
which yields $g(\mathscr{C}) = 4$. This completes the geometric study of the solution locus for generic BAE parameters.

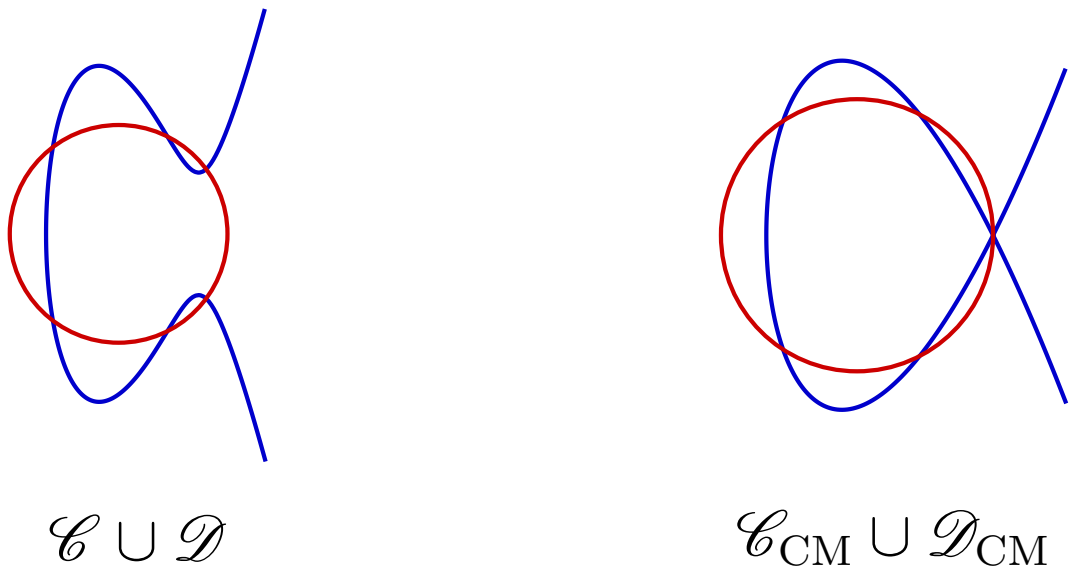
\begin{figure}
    \centering
  \begin{tikzpicture}
      \node at (0,0) {\begin{tikzpicture}[scale =1.5]
\draw[thick, blue!80!black, smooth, samples=120, domain=-1.15:1.15]
    plot ({(\x*\x - 1)}, {2*\x*(\x*\x - 1)});
  \draw[thick, red!80!black] (-0.6, 0) circle (0.6);
\end{tikzpicture}};
\node at (-5,0) {
\begin{tikzpicture}[scale = 1.2]
  \draw[thick, blue!80!black, smooth, samples=160, domain=-1.1:1.1]
    plot ({(\x*\x - 1)}, {3*\x*sqrt((\x*\x - 0.85)*(\x*\x - 0.85) + 0.015)});

  \draw[thick, red!80!black] (-0.6, 0) circle (0.6);
\end{tikzpicture}
};
  \node at (-5,-2) {$\mathscr C\cup\mathscr{ D}$};
  \node at (0,-2) {$\mathscr C_{\mathrm{CM}}\cup\mathscr{ D}_{\mathrm{CM}}$};
  \end{tikzpicture}
    \caption{Degeneration to the Calogero--Moser system. In blue the curves $\mathscr  C$ and $\mathscr{ C}_{\mathrm{CM}} $, and in red the curves $\mathscr  D$ and $\mathscr{ D}_{\mathrm{CM}}$.}
    \label{fig:DEGENTOCM}
\end{figure}

We conclude by summarizing the geometry of the solution locus $\mathscr{C}_{\mathrm{CM}}$ in the Calogero--Moser limit of the BAE. The analysis parallels the generic case, but exhibits a few notable differences. There is still an exceeding curve $\mathscr{D}_{\mathrm{CM}} \cong E$ contained in the diagonal $\Delta$; however, $\mathscr{C}_{\mathrm{CM}}$ acquires a node at a point $p \in \mathscr{C}_{\mathrm{CM}}$, and the intersection $\mathscr{C}_{\mathrm{CM}} \cap \mathscr{D}_{\mathrm{CM}}$ consists of five points, one of which is $p$. Specifically, the two curves meet transversely at the four smooth intersection points and form an ordinary triple point at $p$ (see \Cref{fig:DEGENTOCM} for a pictorial illustration of this degeneration).

\subsection{Elimination theoretical approach to the BAE problem}  \label{subapp:C}
 
We now present a detailed, exact procedure leading to the solution of the BAE system discussed in \Cref{subapp:B}. Remarkably, this approach provides in principle a starting point to systematically study the $\mathfrak{su}(k)$ cases for $k \ge 5$. All the steps can be implemented in a computer algebra system such as \emph{Mathematica} to obtain the explicit expressions of the polynomials involved, which we omit here for the sake of readability.

\paragraph{Solution of the BAE in \Cref{subapp:B}}.

\begin{itemize} 
    \item[\textbf{Step 0}] We work in the affine chart $U=\{z\neq 0\}\cong\mathbb A^2_{x,y}$.
    \item[\textbf{Step 1}] Condition ($\boldsymbol{A}_{123}$) uniquely determines $p_{23}$ as a function of $p_{12}=(x_{12},y_{12})$ and $p_{13}=(x_{13},y_{13})$. In practice, we express $x_{23},y_{23}$ using \eqref{eq:xadditionformula}, \eqref{eq:yadditionformula}, eliminating $p_{23}$ and reducing the dimension of the ambient space by one.
    \item[\textbf{Step 2}]From condition ($\boldsymbol{B}_{4}$), we deduce that 
    \[
    p_{41}=\lambda_{14}\cdot p_{24}\ast p_{34}
    \]
    for some $\lambda_{14}\in \mathbb C$. We now observe that $\lambda_{14}$ is uniquely determined by the choice of $p_{12}$ and $p_{13}$. Let us explain this in detail. First, the point $p_{24}$ is uniquely determined by $p_{12}$ and $p_{14}$ via ($\boldsymbol{A}_{124}$), which imposes the corresponding \eqref{eq:xadditionformula}, \eqref{eq:yadditionformula}. Consequently, the parameter $\lambda_{14}$ is subject to two conditions:
    \begin{itemize}
        \item[\textit{(a)}] $p_{14}\in E$,
        \item[\textit{(b)}] ($\boldsymbol{B}_{2}$).
    \end{itemize}
    In practice, conditions \textit{(a)} and \textit{(b)} translate into two equations, $F_a$ and $F_b$, which we view as polynomials of respective degrees $3$ and $4$ in the variable $\lambda_{14}$ whose coefficients are rational functions of $p_{12}$ and $p_{13}$, i.e., elements of the P.I.D.\footnote{The acronym P.I.D. stands for principal ideal domain. The advantage of working over such a ring is that polynomial division with remainder is well-defined.} $F_a,F_b\in\mathbb C(x_{12},y_{12},x_{13},y_{13})[\lambda_{14}]$.
    As an example, the explicit expression of $\boldsymbol{B}_2$ is 
    \begin{multline}
\mathcal P = \big(x_{12}^2-y_{12}^2\big)\Big[
\mathcal K\Big[-\big(4x_{12}^3-y_{12}^2\big)-2y_{12}\,\mathcal B\,\lambda_{14}
+\big(\mathcal B^2+12\,x_{12}\mathcal A^2\big)\lambda_{14}^2-8\mathcal A^3\lambda_{14}^3\Big]\\
+\mathcal U\,\mathcal B\,\lambda_{14}\Big[8x_{12}^3-y_{12}^2
+2\big(y_{12}\mathcal B-6x_{12}^2\mathcal A\big)\lambda_{14}
-\mathcal B^2\lambda_{14}^2+4\mathcal A^3\lambda_{14}^3\Big]\Big]\,,
\end{multline}
where $(\mathcal A,\mathcal B)\equiv p_{12}*p_{13}=(x_{12}x_{13}+y_{12}y_{13},\,x_{12}y_{13}+x_{13}y_{12})$ and
\begin{equation}
\begin{aligned}
\mathcal U&=4(x_{12}-x_{13})^2(x_{12}+2x_{13})-(y_{12}+y_{13})^2\,,\\
\mathcal K&=4(x_{12}-x_{13})^2\big[y_{12}(x_{12}+2x_{13})+y_{13}(2x_{12}+x_{13})\big]-(y_{12}+y_{13})^3\,.
\end{aligned}
\end{equation}
 
 One could try to solve both $F_a$ and $F_b$ by radicals. However, this turns out to be the wrong approach, as the dependence of the parameter stops being algebraic in a clean way. Instead,   we can lower the degree of the system iteratively by polynomial division with respect to $\lambda_{14}$. Indeed, writing
    \[
    F_a = F_b Q_1 + R_1,
    \]
    with quotient $Q_1$ and remainder $R_1$, the common zero locus $\{F_a = 0,\, F_b = 0\}$ coincides with $\{F_b = 0,\, R_1 = 0\}$. Continuing this Euclidean reduction—dividing $F_b$ by $R_1$ to get a remainder $R_2$, and repeating until the remainder becomes linear in $\lambda_{14}$—reduces the system to a condition that is linear in $\lambda_{14}$.\footnote{The expressions for the final equations are long, and are available upon request. However,  the full procedure can be reproduced with Mathematica in few minutes.} In particular, when the ideal generated by $F_a$ and $F_b$ is generated by $F_b$ (i.e., the division of $F_a$ by $F_b$ has zero remainder), or more generally once we solve the reduced linear condition for $\lambda_{14}$, we obtain an explicit rational expression for $\lambda_{14}$ in terms of the coordinates of $p_{12}$ and $p_{13}$. Note also that we still need to impose that $\lambda_{14}$ solves $F_b$ (and satisfies the remaining reduced equations). This yields an expression for $y_{12}$ in terms of $x_{12}$ and $p_{13}$ (or equivalently for $y_{13}$ in terms of $x_{13}$ and $p_{12}$). Finally, condition ($\boldsymbol{A}_{234}$) uniquely determines $p_{34}$ in terms of $p_{23}$ and $p_{24}$, imposing the respective \eqref{eq:xadditionformula}, \eqref{eq:yadditionformula}.  

    Summing up, for every choice of $(x_{12},p_{13})\in \mathbb A^1\times E$, the points
    \[
    p_{12},p_{14},p_{24},p_{34}
    \]
    are uniquely determined. Therefore, after compactification, our ambient space is now $\mathbb P^1\times E$.

    \item[\textbf{Step 3}] Substituting the expression for $y_{12}$ (in terms of $x_{12}$ and $p_{13}$) into the Weierstrass equation $W_{12} = 0$ for $p_{12} \in E$, we obtain a polynomial in $x_{12}$ and the coordinates of $p_{13}$ which, by direct computation, factors as a product of $7$ irreducible factors with respective multiplicities $1,1,1,2,3,4,15$. Note that this polynomial actually depends only on $x_{12}$ and $x_{13}$, since the entire construction is  equivariant under the involution $p_{ij}\mapsto p_{ji}$ (i.e., $y_{ij}\mapsto -y_{ij}$). Finally, imposing the remaining conditions ($\boldsymbol{A}_\bullet$) and ($\boldsymbol{B}_\bullet$) not yet used, only a single factor $F(x_{12},x_{13})$ of multiplicity one survives, as all the other factors do not satisfy the remaining equations and the hypothesis that the various points are non-coincident. This polynomial cuts out the curve $C$ discussed in \Cref{subapp:B}. Indeed, $F$ has degree $12$ in both variables $x_{12}$ and $x_{13}$, and hence it naturally compactifies to an effective divisor of bidegree $(12,12)$ in $\mathbb P^1_{x_{12},z_{12}}\times \mathbb{P}^1_{x_{13},z_{13}}$. Restricting the canonical projection onto the second factor to the compactification of the zero locus of $F$ yields the morphism $\pi$, and by construction the solutions are obtained via base change along the double cover $ \begin{tikzcd}
        E\arrow[r,"\varphi"] & \mathbb{P}^1_{x_{13},z_{13}}
    \end{tikzcd}  $.
    
    \item[\textbf{Step 4}]Now we want to understand the cover $\begin{tikzcd} C\arrow[r,"\pi"]&\mathbb P^1 \end{tikzcd}$. The vanishing locus of the discriminant\footnote{In short, this is the determinant of the Sylvester matrix associated with $F$ and $\partial_{x_{12}}F$, whose entries are univariate polynomials.} 
\[
\Disc_{x_{12}}F \in \mathbb C[x_{13}],
\]
is associated either with branching points, or with singular points of the curve (see \cite[Sec II.14.1.]{EISENBUD} for more details). Computing this discriminant, we obtain the following factorization:
\[
\Disc_{x_{12}} F = \Bigl( 2^{50} g_3^3 \Delta^4 A B^2 (y_{13}^2-W_{13})^3 (y_{13}^2- x_{13}^2-W_{13} )^6 F_3 F_{6a} F_{6b} F_{9a}^2 F_{9b} F_{60} \Bigr)^2,
\]
where $A,B$ are constants depending only on $g_2,g_3$, $\Delta = g_2^3 - 27g_3^2$ is the discriminant of $W_{13}$, and $F_3, F_{6a}, F_{6b}, F_{9a}, F_{9b}, F_{60}$ are irreducible polynomials of respective degrees $3, 6, 6, 9, 9, 60$.

This allows us to carry out the local analysis that yields part of the ramification data displayed in \Cref{fig:ramifipoints}. Specifically, we recover $99$ out of the $106$ branch points mentioned in \Cref{subapp:B}. Moreover, the fibers over any two branch points corresponding to roots of the same factor of $\Disc_{x_{12}}F$ belong to the same ramification class among those listed in \Cref{fig:ramifipoints}. We summarize this correspondence in \Cref{tab:fattdisc}.
\begin{table}[H]
    \centering
    \begin{tabular}{c|cccccccc}
       Factor  & $y_{13}^2-W_{13}$ & $y_{13}^2- x_{13}^2-W_{13}$  & $F_3$ & $F_{6a } $ & $F_{6b}$ & $F_{9a}$ & $F_{9b}$ & $F_{60}$   \\ \hline
       Type  &\textit{(i)}&\textit{(iii)}&\textit{(ii)}&\textit{(v)}&\textit{(ii)}&\textit{(iv)}& \textit{(ii)}& \textit{(v)}
    \end{tabular}
    \caption{Fibers over the branch points of $\pi$ lying in the affine chart $\{z_{13}\neq 0\}$.}
    \label{tab:fattdisc}
\end{table}

As a final remark for this step, we observe that the factor $y_{13}^2 - W_{13}$ vanishes precisely at the affine branch points of the double cover $\begin{tikzcd} E \arrow[r,"\varphi"] & \mathbb P^1 \end{tikzcd}$. In the next step, we show that the fourth branch point (namely, the point at infinity) is also common to both covers.
     
    \item[\textbf{Step 5}] If we compactify our curve in $\mathbb P^2$, it is immediate to see that it has two singularities of multiplicity $12$ at $[1:0:0]$ and $[0:1:0]$, which locally look like the transverse intersection of six double lines. Consequently, by standard arguments in birational geometry, passing to the compactification in $\mathbb P^1\times \mathbb P^1$ yields seven new branch points: six of them are of type \textit{(v)}, while the remaining one, of type \textit{(vi)}, is a branch point shared with $\varphi$ (see \Cref{fig:ramifipoints}). 
     
    \item[\textbf{Step 6}]The computation of the irreducible components is quite delicate, and the resulting explicit expressions are cumbersome; we therefore omit them for the sake of readability. We only stress that using the symmetry from swapping $x_{12}$ and $x_{13}$, one can pass (via a double cover) to the coordinates $(s,t)=(x_{12}+x_{13},\, x_{12}x_{13})$, given by the elementary symmetric polynomials in two variables. This change of coordinates makes the computations much more tractable and allows one to write the factors of the polynomial $F$ in terms of the roots of a cubic polynomial in one variable, which are computable by radicals via Cardano's formulas.
    
    \item[\textbf{Step 7}] In this last step we explain how to perform the geometric analysis of the solution of the BAE by studying the Cartesian diagram 
    \[ 
\begin{tikzcd}
   V_i \arrow[d,"g"'] \arrow[r,"f"] & D_i \arrow[d,"\pi|_{D_i}"]\\
   E \arrow[r,"\varphi"'] & \mathbb{P}^1,
\end{tikzcd}
    \]
where, for $i=1,2,3$, the curves $D_i$ and $V_i$ are the irreducible components of the curve $C$ and the curve $\mathscr B$, see \Cref{subapp:B}. The only non-trivial part of this computation is the contribution to the branching of $g$ coming from the ramification points of $\varphi$. This is tricky because the branch points of $\varphi$ are also branch points of $\pi|_{D_i}$. By Abhyankar's lemma \cite[Theorem~3.9.1]{Stichtenoth}, these points do not contribute to the computation of the ramification. As an example, the Cartesian product 
\[
\begin{tikzpicture}
  \node at (0,0)  {$\mathbb A^1$};
  \node at (2,0)  {$\mathbb A^1$};
  \node at (0,1.5)  {$X$};
  \node at (2,1.5)  {$\mathbb A^1$};

  \draw[->] (2,1.2)--(2,0.3);
  \draw[->] (0,1.2)--(0,0.2);
  \draw[->] (0.3,0)--(1.7,0); 
  \draw[->] (0.3,1.5)--(1.7,1.5);

  \draw[|->] (0.3,-0.5)--(1.7,-0.5);
  \node at (0,-0.5)  {$x$};
  \node at (2,-0.5)  {$x^2$};

  \draw[|->] (2.5,1.2)--(2.5,0.3);
  \node at (2.5,1.5)  {$t$};
  \node at (2.5,0)  {$t^2$};
\end{tikzpicture} 
\]
produces a nodal singularity $X=V(x^2-t^2)\subset\mathbb A^2$ whose normalization yields a topological cover of degree $2$ of $\mathbb{A}^1$, i.e. a cover without ramification.
\end{itemize}

\subsection{Curve of $\mathrm{SU}(4)$ for $g_2=3,\, g_3 =2$ and $m=1,q=0$.}  
We collect in this appendix the explicit expression for the bidegree 12 symmetric polynomial in $(x_{12},x_{13})$, describing the reducible 1-dimensional components of the solutions of $\mathrm{SU}(4)$.
\begin{equation}
\scalebox{0.8}{$\displaystyle
\begin{aligned}
\label{eq:polsu4}
    &\mathscr{C} = 272507618304 + 1012329757440 x_{12} + 1285989373620 x_{12}^2 - 141356377584 x_{12}^3 - 1398443239836 x_{12}^4 - 710568967104 x_{12}^5 \\
    & - 59025415392 x_{12}^6 - 762049244160 x_{12}^7 - 214423837632 x_{12}^8 + 496539279360 x_{12}^9 + 207090680832 x_{12}^{10} + 154220101632 x_{12}^{11} \\
    & + 110075314176 x_{12}^{12} + 1012329757440 x_{13} + 3666583094760 x_{12} x_{13} + 5901618808908 x_{12}^2 x_{13} + 4390239551004 x_{12}^3 x_{13} \\
    & + 1232636412204 x_{12}^4 x_{13} - 4341849268752 x_{12}^5 x_{13} - 9583526495520 x_{12}^6 x_{13} - 7929197604288 x_{12}^7 x_{13} + 835315353792 x_{12}^8 x_{13} \\
    & + 1714967251200 x_{12}^9 x_{13} + 1768118326272 x_{12}^{10} x_{13} + 2487874093056 x_{12}^{11} x_{13} + 660451885056 x_{12}^{12} x_{13} + 1285989373620 x_{13}^2 \\
    & + 5901618808908 x_{12} x_{13}^2 + 15815859689349 x_{12}^2 x_{13}^2 + 24349710258252 x_{12}^3 x_{13}^2 + 16517264388705 x_{12}^4 x_{13}^2 \\
    & - 14753489111280 x_{12}^5 x_{13}^2 - 34703787779640 x_{12}^6 x_{13}^2 - 25532712763776 x_{12}^7 x_{13}^2 - 7126116869232 x_{12}^8 x_{13}^2 \\
    & - 588031322112 x_{12}^9 x_{13}^2 + 13693659358464 x_{12}^{10} x_{13}^2 + 9960027328512 x_{12}^{11} x_{13}^2 + 1342689509376 x_{12}^{12} x_{13}^2 - 141356377584 x_{13}^3 \\
    & + 4390239551004 x_{12} x_{13}^3 + 24349710258252 x_{12}^2 x_{13}^3 + 49412424455145 x_{12}^3 x_{13}^3 + 38193662359152 x_{12}^4 x_{13}^3 \\
    & - 13484446444908 x_{12}^5 x_{13}^3 - 51653766855456 x_{12}^6 x_{13}^3 - 60315418205136 x_{12}^7 x_{13}^3 - 43199285700096 x_{12}^8 x_{13}^3 \\
    & + 6491327242176 x_{12}^9 x_{13}^3 + 42802229703168 x_{12}^{10} x_{13}^3 + 14493200431104 x_{12}^{11} x_{13}^3 - 41278242816 x_{12}^{12} x_{13}^3 - 1398443239836 x_{13}^4 \\
    & + 1232636412204 x_{12} x_{13}^4 + 16517264388705 x_{12}^2 x_{13}^4 + 38193662359152 x_{12}^3 x_{13}^4 + 39165586918344 x_{12}^4 x_{13}^4 \\
    & + 16780391158464 x_{12}^5 x_{13}^4 - 42658421342832 x_{12}^6 x_{13}^4 - 98059050925056 x_{12}^7 x_{13}^4 - 57419630085888 x_{12}^8 x_{13}^4 \\
    & + 54986298909696 x_{12}^9 x_{13}^4 + 52145662906368 x_{12}^{10} x_{13}^4 - 5856219316224 x_{12}^{11} x_{13}^4 - 4285552914432 x_{12}^{12} x_{13}^4 - 710568967104 x_{13}^5 \\
    & - 4341849268752 x_{12} x_{13}^5 - 14753489111280 x_{12}^2 x_{13}^5 - 13484446444908 x_{12}^3 x_{13}^5 + 16780391158464 x_{12}^4 x_{13}^5 \\
    & + 25821577999008 x_{12}^5 x_{13}^5 - 46946790331776 x_{12}^6 x_{13}^5 - 57550794658560 x_{12}^7 x_{13}^5 + 59329924360704 x_{12}^8 x_{13}^5 \\
    & + 100317892953600 x_{12}^9 x_{13}^5 - 21643240642560 x_{12}^{10} x_{13}^5 - 42128269599744 x_{12}^{11} x_{13}^5 - 5290727694336 x_{12}^{12} x_{13}^5 - 59025415392 x_{13}^6 \\
    & - 9583526495520 x_{12} x_{13}^6 - 34703787779640 x_{12}^2 x_{13}^6 - 51653766855456 x_{12}^3 x_{13}^6 - 42658421342832 x_{12}^4 x_{13}^6 \\
    & - 46946790331776 x_{12}^5 x_{13}^6 - 10513516507776 x_{12}^6 x_{13}^6 + 135375547276800 x_{12}^7 x_{13}^6 + 190599127405056 x_{12}^8 x_{13}^6 \\
    & + 2703830906880 x_{12}^9 x_{13}^6 - 117579077038080 x_{12}^{10} x_{13}^6 - 36023758995456 x_{12}^{11} x_{13}^6 + 2461767634944 x_{12}^{12} x_{13}^6 - 762049244160 x_{13}^7 \\
    & - 7929197604288 x_{12} x_{13}^7 - 25532712763776 x_{12}^2 x_{13}^7 - 60315418205136 x_{12}^3 x_{13}^7 - 98059050925056 x_{12}^4 x_{13}^7 \\
    & - 57550794658560 x_{12}^5 x_{13}^7 + 135375547276800 x_{12}^6 x_{13}^7 + 250199094827520 x_{12}^7 x_{13}^7 + 62200490747904 x_{12}^8 x_{13}^7 \\
    & - 161953116401664 x_{12}^9 x_{13}^7 - 83667098492928 x_{12}^{10} x_{13}^7 + 23281941196800 x_{12}^{11} x_{13}^7 + 9514133323776 x_{12}^{12} x_{13}^7 - 214423837632 x_{13}^8 \\
    & + 835315353792 x_{12} x_{13}^8 - 7126116869232 x_{12}^2 x_{13}^8 - 43199285700096 x_{12}^3 x_{13}^8 - 57419630085888 x_{12}^4 x_{13}^8 \\
    & + 59329924360704 x_{12}^5 x_{13}^8 + 190599127405056 x_{12}^6 x_{13}^8 + 62200490747904 x_{12}^7 x_{13}^8 - 175213069608960 x_{12}^8 x_{13}^8 \\
    & - 130253513121792 x_{12}^9 x_{13}^8 + 49005852954624 x_{12}^{10} x_{13}^8 + 49304161714176 x_{12}^{11} x_{13}^8 + 3689457942528 x_{12}^{12} x_{13}^8 + 496539279360 x_{13}^9 \\
    & + 1714967251200 x_{12} x_{13}^9 - 588031322112 x_{12}^2 x_{13}^9 + 6491327242176 x_{12}^3 x_{13}^9 + 54986298909696 x_{12}^4 x_{13}^9 \\
    & + 100317892953600 x_{12}^5 x_{13}^9 + 2703830906880 x_{12}^6 x_{13}^9 - 161953116401664 x_{12}^7 x_{13}^9 - 130253513121792 x_{12}^8 x_{13}^9 \\
    & + 52171763392512 x_{12}^9 x_{13}^9 + 80141159006208 x_{12}^{10} x_{13}^9 + 9581389627392 x_{12}^{11} x_{13}^9 - 6154184687616 x_{12}^{12} x_{13}^9 + 207090680832 x_{13}^{10} \\
    & + 1768118326272 x_{12} x_{13}^{10} + 13693659358464 x_{12}^2 x_{13}^{10} + 42802229703168 x_{12}^3 x_{13}^{10} + 52145662906368 x_{12}^4 x_{13}^{10} \\
    & - 21643240642560 x_{12}^5 x_{13}^{10} - 117579077038080 x_{12}^6 x_{13}^{10} - 83667098492928 x_{12}^7 x_{13}^{10} + 49005852954624 x_{12}^8 x_{13}^{10} \\
    & + 80141159006208 x_{12}^9 x_{13}^{10} + 12453249318912 x_{12}^{10} x_{13}^{10} - 19546776797184 x_{12}^{11} x_{13}^{10} - 5016787550208 x_{12}^{12} x_{13}^{10} + 154220101632 x_{13}^{11} \\
    & + 2487874093056 x_{12} x_{13}^{11} + 9960027328512 x_{12}^2 x_{13}^{11} + 14493200431104 x_{12}^3 x_{13}^{11} - 5856219316224 x_{12}^4 x_{13}^{11} \\
    & - 42128269599744 x_{12}^5 x_{13}^{11} - 36023758995456 x_{12}^6 x_{13}^{11} + 23281941196800 x_{12}^7 x_{13}^{11} + 49304161714176 x_{12}^8 x_{13}^{11} \\
    & + 9581389627392 x_{12}^9 x_{13}^{11} - 19546776797184 x_{12}^{10} x_{13}^{11} - 7170518089728 x_{12}^{11} x_{13}^{11} + 1179869773824 x_{12}^{12} x_{13}^{11} + 110075314176 x_{13}^{12} \\
    & + 660451885056 x_{12} x_{13}^{12} + 1342689509376 x_{12}^2 x_{13}^{12} - 41278242816 x_{12}^3 x_{13}^{12} - 4285552914432 x_{12}^4 x_{13}^{12} - 5290727694336 x_{12}^5 x_{13}^{12} \\
    & + 2461767634944 x_{12}^6 x_{13}^{12} + 9514133323776 x_{12}^7 x_{13}^{12} + 3689457942528 x_{12}^8 x_{13}^{12} - 6154184687616 x_{12}^9 x_{13}^{12} - 5016787550208 x_{12}^{10} x_{13}^{12} \\
    & + 1179869773824 x_{12}^{11} x_{13}^{12} + 1835352981504 x_{12}^{12} x_{13}^{12}
\end{aligned}
$}
\end{equation}

\subsection{Expression for the three irreducible factors of $\mathcal N = 4$ $SU(4)$}
\label{sec:coeffappend}

In this appendix, we collect the expressions for the coefficients $A_{ij}(z)$ appearing in \eqref{eq:quarticfactors}.

\begingroup
\linespread{1}\fontsize{8}{9.4}\selectfont
\setlength{\jot}{0pt}
\thinmuskip=2mu
\medmuskip=2mu
\thickmuskip=3mu
\par\addvspace{3pt}\noindent$\begin{aligned}[t]
A_{40}(z)&={}-g_3^{2}(16g_2^{7}-g_2^{6}-864g_2^{4}g_3^{2}-81g_2^{3}g_3^{2}+11664g_2g_3^{4}+2916g_3^{4}) \\
&{}+g_3 z(16g_2^{7}+192g_2^{6}g_3-g_2^{6}-108g_2^{5}g_3-864g_2^{4}g_3^{2}-10368g_2^{3}g_3^{3}+243g_2^{3}g_3^{2}+2916g_2^{2}g_3^{3}+11664g_2g_3^{4}+139968g_3^{5}-5832g_3^{4}) \\
&{}+\frac{z^{2}}{4}(256g_2^{8}-32g_2^{7}-512g_2^{6}g_3+g_2^{6}-13824g_2^{5}g_3^{2}+288g_2^{5}g_3-2592g_2^{4}g_3^{2}+27648g_2^{3}g_3^{3}-648g_2^{3}g_3^{2}+186624g_2^{2}g_3^{4}-7776g_2^{2}g_3^{3} \\
&\quad {}+93312g_2g_3^{4}-373248g_3^{5}+34992g_3^{4})
\end{aligned}$\par
\par\addvspace{3pt}\noindent$\begin{aligned}[t]
A_{31}(z)&=2 g_3^{2}(16g_2^{6}+3g_2^{5}-72g_2^{4}g_3-864g_2^{3}g_3^{2}-81g_2^{2}g_3^{2}+1944g_2g_3^{3}+11664g_3^{4}) \\
&{}+2 g_3 z(128g_2^{7}-88g_2^{6}-3g_2^{5}-6912g_2^{4}g_3^{2}+288g_2^{4}g_3+2808g_2^{3}g_3^{2}+81g_2^{2}g_3^{2}+93312g_2g_3^{4}-7776g_2g_3^{3}-11664g_3^{4}) \\
&{}-\frac{z^{2}}{2}(256g_2^{7}-3072g_2^{6}g_3+32g_2^{6}+1536g_2^{5}g_3-3g_2^{5}-13824g_2^{4}g_3^{2}-468g_2^{4}g_3+165888g_2^{3}g_3^{3}-7776g_2^{3}g_3^{2}-41472g_2^{2}g_3^{3} \\
&\quad {}+1296g_2^{2}g_3^{2}+186624g_2g_3^{4}+7776g_2g_3^{3}-2239488g_3^{5}+186624g_3^{4})
\end{aligned}$\par
\par\addvspace{3pt}\noindent$\begin{aligned}[t]
A_{22}(z)&=g_3(16g_2^{7}+576g_2^{6}g_3-9g_2^{6}-372g_2^{5}g_3-864g_2^{4}g_3^{2}+36g_2^{4}g_3-31104g_2^{3}g_3^{3}+1323g_2^{3}g_3^{2}+10044g_2^{2}g_3^{3}+11664g_2g_3^{4}-972g_2g_3^{3} \\
&\quad {}+419904g_3^{5}-29160g_3^{4}) \\
&{}+\frac{z}{2}(256g_2^{8}-160g_2^{7}-384g_2^{6}g_3+9g_2^{6}-13824g_2^{5}g_3^{2}+744g_2^{5}g_3+4032g_2^{4}g_3^{2}-45g_2^{4}g_3+20736g_2^{3}g_3^{3}-702g_2^{3}g_3^{2}+186624g_2^{2}g_3^{4} \\
&\quad {}-20088g_2^{2}g_3^{3}+7776g_2g_3^{4}-279936g_3^{5}+23328g_3^{4}) \\
&{}-\frac{3 z^{2}}{4}(256g_2^{6}-224g_2^{5}-3g_2^{4}-18432g_2^{3}g_3^{2}+1152g_2^{3}g_3+6912g_2^{2}g_3^{2}-1296g_2g_3^{2}+311040g_3^{4}-23328g_3^{3})
\end{aligned}$\par
\par\addvspace{3pt}\noindent$\begin{aligned}[t]
A_{13}(z)&=16 g_2 g_3(16g_2^{6}-9g_2^{5}-864g_2^{3}g_3^{2}+27g_2^{3}g_3+243g_2^{2}g_3^{2}+11664g_3^{4}-729g_3^{3}) \\
&{}+6 g_3 z(256g_2^{6}-224g_2^{5}+45g_2^{4}-13824g_2^{3}g_3^{2}+432g_2^{3}g_3+6048g_2^{2}g_3^{2}-135g_2^{2}g_3+186624g_3^{4}-11664g_3^{3}) \\
&{}+2 z^{2}(256g_2^{6}-96g_2^{5}-1152g_2^{4}g_3-27g_2^{4}-13824g_2^{3}g_3^{2}+1080g_2^{3}g_3+2592g_2^{2}g_3^{2}+81g_2^{2}g_3+31104g_2g_3^{3}-1944g_2g_3^{2} \\
&\quad {}+186624g_3^{4}-11664g_3^{3})
\end{aligned}$\par
\par\addvspace{3pt}\noindent$\begin{aligned}[t]
A_{30}(z)&=\frac{g_3^{2}}{4}(48g_2^{7}-192g_2^{6}g_3-11g_2^{6}+60g_2^{5}g_3-2592g_2^{4}g_3^{2}+36g_2^{4}g_3+10368g_2^{3}g_3^{3}-135g_2^{3}g_3^{2}-1620g_2^{2}g_3^{3}+34992g_2g_3^{4}-972g_2g_3^{3} \\
&\quad {}-139968g_3^{5}+11664g_3^{4}) \\
&{}+\frac{g_3 z}{8}(256g_2^{8}-224g_2^{7}-128g_2^{6}g_3+13g_2^{6}-13824g_2^{5}g_3^{2}+600g_2^{5}g_3+7488g_2^{4}g_3^{2}-45g_2^{4}g_3+6912g_2^{3}g_3^{3}+54g_2^{3}g_3^{2}+186624g_2^{2}g_3^{4} \\
&\quad {}-16200g_2^{2}g_3^{3}-38880g_2g_3^{4}-93312g_3^{5}) \\
&{}-\frac{z^{2}}{16}(512g_2^{8}-4096g_2^{7}g_3-64g_2^{7}+2304g_2^{6}g_3+2g_2^{6}-27648g_2^{5}g_3^{2}-240g_2^{5}g_3+221184g_2^{4}g_3^{3}-12096g_2^{4}g_3^{2}-9g_2^{4}g_3 \\
&\quad {}-41472g_2^{3}g_3^{3}+2592g_2^{3}g_3^{2}+373248g_2^{2}g_3^{4}-10368g_2^{2}g_3^{3}-2985984g_2g_3^{5}+373248g_2g_3^{4}-3888g_2g_3^{3}-559872g_3^{5}+46656g_3^{4})
\end{aligned}$\par
\par\addvspace{3pt}\noindent$\begin{aligned}[t]
A_{21}(z)&=\frac{g_2 g_3}{4}(16g_2^{7}+192g_2^{6}g_3-9g_2^{6}-124g_2^{5}g_3-864g_2^{4}g_3^{2}+30g_2^{4}g_3-10368g_2^{3}g_3^{3}+603g_2^{3}g_3^{2}+3348g_2^{2}g_3^{3}+11664g_2g_3^{4}-810g_2g_3^{3} \\
&\quad {}+139968g_3^{5}-9720g_3^{4}) \\
&{}+\frac{g_2 z}{8}(256g_2^{8}-160g_2^{7}-128g_2^{6}g_3+9g_2^{6}-13824g_2^{5}g_3^{2}+536g_2^{5}g_3+3072g_2^{4}g_3^{2}-33g_2^{4}g_3+6912g_2^{3}g_3^{3}+414g_2^{3}g_3^{2}+186624g_2^{2}g_3^{4} \\
&\quad {}-14472g_2^{2}g_3^{3}+33696g_2g_3^{4}-1944g_2g_3^{3}-93312g_3^{5}+7776g_3^{4}) \\
&{}+\frac{g_2 z^{2}}{16}(2048g_2^{7}-2560g_2^{6}+872g_2^{5}-110592g_2^{4}g_3^{2}+6912g_2^{4}g_3+3g_2^{4}+80640g_2^{3}g_3^{2}-5040g_2^{3}g_3-6912g_2^{2}g_3^{2}+1492992g_2g_3^{4} \\
&\quad {}-186624g_2g_3^{3}+7128g_2g_3^{2}-311040g_3^{4}+23328g_3^{3})
\end{aligned}$\par
\par\addvspace{3pt}\noindent$\begin{aligned}[t]
A_{12}(z)&=2 g_3(32g_2^{8}-18g_2^{7}-48g_2^{6}g_3-1728g_2^{5}g_3^{2}+69g_2^{5}g_3+558g_2^{4}g_3^{2}+2592g_2^{3}g_3^{3}-54g_2^{3}g_3^{2}+23328g_2^{2}g_3^{4}-1863g_2^{2}g_3^{3}-1944g_2g_3^{4} \\
&\quad {}-34992g_3^{5}+1458g_3^{4}) \\
&{}+\frac{g_3 z}{2}(768g_2^{7}-512g_2^{6}+93g_2^{5}-41472g_2^{4}g_3^{2}+1008g_2^{4}g_3+5184g_2^{3}g_3^{2}-243g_2^{3}g_3+3564g_2^{2}g_3^{2}+559872g_2g_3^{4}-27216g_2g_3^{3} \\
&\quad {}+233280g_3^{4}-11664g_3^{3}) \\
&{}+\frac{z^{2}}{2}(768g_2^{7}-224g_2^{6}-3072g_2^{5}g_3-21g_2^{5}-41472g_2^{4}g_3^{2}+2016g_2^{4}g_3+7776g_2^{3}g_3^{2}+54g_2^{3}g_3+82944g_2^{2}g_3^{3}-5508g_2^{2}g_3^{2} \\
&\quad {}+559872g_2g_3^{4}-15552g_2g_3^{3}-46656g_3^{4}+5832g_3^{3})
\end{aligned}$\par
\par\addvspace{3pt}\noindent$\begin{aligned}[t]
A_{03}(z)&=g_3(16g_2^{7}+192g_2^{6}g_3-9g_2^{6}-60g_2^{5}g_3-864g_2^{4}g_3^{2}+18g_2^{4}g_3-10368g_2^{3}g_3^{3}+459g_2^{3}g_3^{2}+1620g_2^{2}g_3^{3}+11664g_2g_3^{4}-486g_2g_3^{3} \\
&\quad {}+139968g_3^{5}-5832g_3^{4}) \\
&{}+\frac{z}{2}(256g_2^{8}-160g_2^{7}-640g_2^{6}g_3+9g_2^{6}-13824g_2^{5}g_3^{2}+696g_2^{5}g_3+1152g_2^{4}g_3^{2}-9g_2^{4}g_3+34560g_2^{3}g_3^{3}+918g_2^{3}g_3^{2}+186624g_2^{2}g_3^{4} \\
&\quad {}-18792g_2^{2}g_3^{3}+85536g_2g_3^{4}-5832g_2g_3^{3}-466560g_3^{5}+23328g_3^{4}) \\
&{}+\frac{z^{2}}{4}(2048g_2^{7}-3584g_2^{6}+1128g_2^{5}-110592g_2^{4}g_3^{2}+13824g_2^{4}g_3-9g_2^{4}+89856g_2^{3}g_3^{2}-7776g_2^{3}g_3+5184g_2^{2}g_3^{2}+1492992g_2g_3^{4} \\
&\quad {}-373248g_2g_3^{3}+13608g_2g_3^{2}+186624g_3^{4}-23328g_3^{3})
\end{aligned}$\par
\par\addvspace{3pt}\noindent$\begin{aligned}[t]
A_{20}(z)&=\frac{g_3^{2}}{16}(128g_2^{8}-24g_2^{7}+576g_2^{6}g_3+g_2^{6}-6912g_2^{5}g_3^{2}-228g_2^{5}g_3-360g_2^{4}g_3^{2}-31104g_2^{3}g_3^{3}+837g_2^{3}g_3^{2}+93312g_2^{2}g_3^{4}+6156g_2^{2}g_3^{3} \\
&\quad {}+27216g_2g_3^{4}+419904g_3^{5}-23328g_3^{4}) \\
&{}-\frac{g_3 z}{16}(128g_2^{8}-24g_2^{7}+224g_2^{6}g_3+g_2^{6}-6912g_2^{5}g_3^{2}-30g_2^{5}g_3-360g_2^{4}g_3^{2}-7776g_2^{3}g_3^{3}+243g_2^{3}g_3^{2}+93312g_2^{2}g_3^{4}-1620g_2^{2}g_3^{3} \\
&\quad {}+27216g_2g_3^{4}+46656g_3^{5}) \\
&{}-\frac{z^{2}}{64}(2048g_2^{9}-512g_2^{8}+40g_2^{7}-147456g_2^{6}g_3^{2}+1792g_2^{6}g_3-g_2^{6}+19200g_2^{5}g_3^{2}-240g_2^{5}g_3-6768g_2^{4}g_3^{2}+3483648g_2^{3}g_3^{4} \\
&\quad {}-172800g_2^{3}g_3^{3}+432g_2^{3}g_3^{2}-145152g_2^{2}g_3^{4}+49248g_2^{2}g_3^{3}+155520g_2g_3^{4}-26873856g_3^{6}+3359232g_3^{5}-93312g_3^{4})
\end{aligned}$\par
\par\addvspace{3pt}\noindent$\begin{aligned}[t]
A_{11}(z)&={}-\frac{g_3^{2}}{4}(16g_2^{7}-1728g_2^{6}g_3+63g_2^{6}+780g_2^{5}g_3-864g_2^{4}g_3^{2}-180g_2^{4}g_3+93312g_2^{3}g_3^{3}-5157g_2^{3}g_3^{2}-21060g_2^{2}g_3^{3}+11664g_2g_3^{4} \\
&\quad {}+4860g_2g_3^{3}-1259712g_3^{5}+93312g_3^{4}) \\
&{}-\frac{g_3 z}{8}(256g_2^{8}-256g_2^{7}+384g_2^{6}g_3-81g_2^{6}-13824g_2^{5}g_3^{2}+600g_2^{5}g_3+13536g_2^{4}g_3^{2}+225g_2^{4}g_3-20736g_2^{3}g_3^{3}+1890g_2^{3}g_3^{2} \\
&\quad {}+186624g_2^{2}g_3^{4}-16200g_2^{2}g_3^{3}-178848g_2g_3^{4}+279936g_3^{5}-46656g_3^{4}) \\
&{}+\frac{3 z^{2}}{16}(512g_2^{8}-4096g_2^{7}g_3+64g_2^{7}+512g_2^{6}g_3-6g_2^{6}-27648g_2^{5}g_3^{2}+256g_2^{5}g_3+221184g_2^{4}g_3^{3}-12096g_2^{4}g_3^{2}+15g_2^{4}g_3 \\
&\quad {}+29952g_2^{3}g_3^{3}-3384g_2^{3}g_3^{2}+373248g_2^{2}g_3^{4}-11232g_2^{2}g_3^{3}-2985984g_2g_3^{5}+279936g_2g_3^{4}+6480g_2g_3^{3}-1181952g_3^{5}+93312g_3^{4})
\end{aligned}$\par
\par\addvspace{3pt}\noindent$\begin{aligned}[t]
A_{02}(z)&={}-\frac{g_3}{4}(16g_2^{8}-576g_2^{7}g_3-9g_2^{7}+196g_2^{6}g_3-864g_2^{5}g_3^{2}+33g_2^{5}g_3+31104g_2^{4}g_3^{3}-333g_2^{4}g_3^{2}-3996g_2^{3}g_3^{3}+11664g_2^{2}g_3^{4}-891g_2^{2}g_3^{3} \\
&\quad {}-419904g_2g_3^{5}+15552g_2g_3^{4}-34992g_3^{5}) \\
&{}-\frac{z}{8}(256g_2^{9}-160g_2^{8}+128g_2^{7}g_3+9g_2^{7}-18432g_2^{6}g_3^{2}+616g_2^{6}g_3+9024g_2^{5}g_3^{2}-39g_2^{5}g_3-6912g_2^{4}g_3^{3}-1764g_2^{4}g_3^{2}+435456g_2^{3}g_3^{4} \\
&\quad {}-27000g_2^{3}g_3^{3}-127008g_2^{2}g_3^{4}+3888g_2^{2}g_3^{3}+93312g_2g_3^{5}+15552g_2g_3^{4}-3359232g_3^{6}+279936g_3^{5}) \\
&{}-\frac{z^{2}}{8}(2048g_2^{8}-1024g_2^{7}-6144g_2^{6}g_3+392g_2^{6}-110592g_2^{5}g_3^{2}+4608g_2^{5}g_3+3g_2^{5}+32256g_2^{4}g_3^{2}-1800g_2^{4}g_3+331776g_2^{3}g_3^{3} \\
&\quad {}-23760g_2^{3}g_3^{2}+1492992g_2^{2}g_3^{4}-124416g_2^{2}g_3^{3}+1782g_2^{2}g_3^{2}-124416g_2g_3^{4}+46656g_2g_3^{3}-4478976g_3^{5}+349920g_3^{4})
\end{aligned}$\par
\par\addvspace{3pt}\noindent$\begin{aligned}[t]
A_{10}(z)&={}-\frac{g_3^{2}}{16}(48g_2^{8}-448g_2^{7}g_3-11g_2^{7}+172g_2^{6}g_3-2592g_2^{5}g_3^{2}+30g_2^{5}g_3+24192g_2^{4}g_3^{3}-423g_2^{4}g_3^{2}-3780g_2^{3}g_3^{3}+34992g_2^{2}g_3^{4}-810g_2^{2}g_3^{3} \\
&\quad {}-326592g_2g_3^{5}+19440g_2g_3^{4}-23328g_3^{5}) \\
&{}-\frac{g_3 z}{32}(256g_2^{9}-224g_2^{8}-640g_2^{7}g_3+13g_2^{7}-16896g_2^{6}g_3^{2}+952g_2^{6}g_3+10176g_2^{5}g_3^{2}-33g_2^{5}g_3+34560g_2^{4}g_3^{3}-1638g_2^{4}g_3^{2} \\
&\quad {}+352512g_2^{3}g_3^{4}-32616g_2^{3}g_3^{3}-111456g_2^{2}g_3^{4}+1296g_2^{2}g_3^{3}-466560g_2g_3^{5}+31104g_2g_3^{4}-2239488g_3^{6}+186624g_3^{5}) \\
&{}+\frac{z^{2}}{64}(512g_2^{9}-4096g_2^{8}g_3-64g_2^{8}+1792g_2^{7}g_3+2g_2^{7}-19456g_2^{6}g_3^{2}-304g_2^{6}g_3+221184g_2^{5}g_3^{3}-15936g_2^{5}g_3^{2}-3g_2^{5}g_3 \\
&\quad {}-23040g_2^{4}g_3^{3}+3312g_2^{4}g_3^{2}-69120g_2^{3}g_3^{4}+13824g_2^{3}g_3^{3}-2985984g_2^{2}g_3^{5}+476928g_2^{2}g_3^{4}-5832g_2^{2}g_3^{3}-684288g_2g_3^{5} \\
&\quad {}+15552g_2g_3^{4}+5971968g_3^{6}-466560g_3^{5})
\end{aligned}$\par
\par\addvspace{3pt}\noindent$\begin{aligned}[t]
A_{01}(z)&={}-\frac{g_3}{16}(16g_2^{9}-320g_2^{8}g_3-9g_2^{8}+68g_2^{7}g_3+32g_2^{6}g_3^{2}+28g_2^{6}g_3+17280g_2^{5}g_3^{3}-525g_2^{5}g_3^{2}+180g_2^{4}g_3^{3}-36720g_2^{3}g_3^{4}+972g_2^{3}g_3^{3} \\
&\quad {}-233280g_2^{2}g_3^{5}+20736g_2^{2}g_3^{4}-54432g_2g_3^{5}+653184g_3^{6}-46656g_3^{5}) \\
&{}-\frac{z}{32}(256g_2^{10}-160g_2^{9}-640g_2^{8}g_3+9g_2^{8}-17920g_2^{7}g_3^{2}+1016g_2^{7}g_3+7552g_2^{6}g_3^{2}-29g_2^{6}g_3+34560g_2^{5}g_3^{3}-2154g_2^{5}g_3^{2} \\
&\quad {}+407808g_2^{4}g_3^{4}-38376g_2^{4}g_3^{3}-94176g_2^{3}g_3^{4}+1188g_2^{3}g_3^{3}-466560g_2^{2}g_3^{5}+47952g_2^{2}g_3^{4}-2985984g_2g_3^{6}+295488g_2g_3^{5} \\
&\quad {}+186624g_3^{6}) \\
&{}-\frac{z^{2}}{64}(2048g_2^{9}-1024g_2^{8}-16384g_2^{7}g_3+808g_2^{7}-86016g_2^{6}g_3^{2}+11776g_2^{6}g_3+g_2^{6}+3840g_2^{5}g_3^{2}-4512g_2^{5}g_3+884736g_2^{4}g_3^{3} \\
&\quad {}-53280g_2^{4}g_3^{2}+165888g_2^{3}g_3^{4}-179712g_2^{3}g_3^{3}+6264g_2^{3}g_3^{2}+642816g_2^{2}g_3^{4}+12960g_2^{2}g_3^{3}-11943936g_2g_3^{5}+1057536g_2g_3^{4} \\
&\quad {}+17915904g_3^{6}-3732480g_3^{5}+186624g_3^{4})
\end{aligned}$\par
\par\addvspace{3pt}\noindent$\begin{aligned}[t]
A_{00}(z)&={}-\frac{g_3^{2}}{16}(16g_2^{9}-g_2^{8}+96g_2^{7}g_3-1632g_2^{6}g_3^{2}+2g_2^{6}g_3+207g_2^{5}g_3^{2}-5184g_2^{4}g_3^{3}+53136g_2^{3}g_3^{4}-1782g_2^{3}g_3^{3}-4860g_2^{2}g_3^{4}+69984g_2g_3^{5} \\
&\quad {}-559872g_3^{6}+46656g_3^{5}) \\
&{}+\frac{g_3 z}{16}(16g_2^{9}-64g_2^{8}g_3-g_2^{8}+132g_2^{7}g_3-608g_2^{6}g_3^{2}+2g_2^{6}g_3+3456g_2^{5}g_3^{3}-477g_2^{5}g_3^{2}-6156g_2^{4}g_3^{3}-2160g_2^{3}g_3^{4}-54g_2^{3}g_3^{3} \\
&\quad {}-46656g_2^{2}g_3^{5}+13608g_2^{2}g_3^{4}+69984g_2g_3^{5}+186624g_3^{6}) \\
&{}+\frac{z^{2}}{64}(256g_2^{10}-32g_2^{9}+1024g_2^{8}g_3+g_2^{8}-24064g_2^{7}g_3^{2}+224g_2^{7}g_3+992g_2^{6}g_3^{2}-2g_2^{6}g_3-55296g_2^{5}g_3^{3}-576g_2^{5}g_3^{2}+739584g_2^{4}g_3^{4} \\
&\quad {}-40608g_2^{4}g_3^{3}+79488g_2^{3}g_3^{4}+432g_2^{3}g_3^{3}+746496g_2^{2}g_3^{5}+3888g_2^{2}g_3^{4}-7464960g_2g_3^{6}+933120g_2g_3^{5}-2239488g_3^{6}+186624g_3^{5})
\end{aligned}$\par
\endgroup

{\small
\bibliographystyle{JHEP}
\bibliography{bib.bib}
}

\end{document}